\documentclass[acmsmall,screen,nonacm]{acmart}

\acmJournal{TOPLAS}
\setcopyright{none}
\usepackage{mathtools}
\usepackage{stmaryrd}
\usepackage{array}
\usepackage{enumitem}
\usepackage{tikz}
\usetikzlibrary{arrows.meta,positioning,calc,fit,backgrounds}
\AtEndPreamble{%
  \theoremstyle{acmdefinition}
  \newtheorem{remark}[theorem]{Remark}
}

\newcommand{\Val}{\mathsf{Val}}
\newcommand{\Mem}{\mathsf{Mem}}
\newcommand{\Addr}{\mathsf{Addr}}
\newcommand{\Bank}{\mathsf{Bank}}
\newcommand{\Var}{\mathsf{Var}}
\newcommand{\Id}{\mathsf{Id}}
\newcommand{\Port}{\mathsf{Port}}

\newcommand{\ins}[1]{\ensuremath{\mathsf{#1}}}
\newcommand{\need}{\mathsf{need}}
\newcommand{\src}{\mathsf{src}}
\newcommand{\last}{\mathsf{last}}

\newcommand{\nil}{\mathsf{nil}}
\newcommand{\Loop}{\mathsf{loop}}
\newcommand{\If}{\mathsf{if}}
\newcommand{\own}{\mathsf{own}}
\newcommand{\vis}{\mathsf{vis}}
\newcommand{\bnd}{\mathsf{bnd}}
\newcommand{\inp}{\mathsf{in}}

\newcommand{\out}{\mathsf{out}}
\newcommand{\start}{\mathsf{start}}
\newcommand{\den}[1]{\llbracket #1 \rrbracket}
\newcommand{\tden}[1]{{\llbracket #1 \rrbracket^{\mathsf{tr}}}}
\newcommand{\WS}{\mathsf{WS}}
\newcommand{\InitOk}{\mathsf{InitOk}}
\newcommand{\Done}{\mathsf{Done}}
\newcommand{\lfp}{\operatorname{lfp}}
\newcommand{\Dom}{\mathcal{D}}
\newcommand{\LoopOp}{\mathsf{LoopOp}}
\newcommand{\IfOp}{\mathsf{IfOp}}
\newcommand{\step}{\mathsf{step}}

\newcommand{\NoBack}{\mathsf{NoBack}}

\newcommand{\Zeroed}{\mathsf{Zeroed}}
\newcommand{\Frontier}{\mathsf{Frontier}}

\newcommand{\hide}{\mathsf{hide}}
\newcommand{\rval}{\mathsf{rval}}
\newcommand{\fe}{\mathsf{fe}}

\newcommand{\Seg}{\mathsf{Seg}}
\newcommand{\AG}{\mathcal{A}}

\newcommand{\seqc}[1]{\mathbin{;_{#1}}}

\newcommand{\Dser}{\Downarrow_{\mathsf{ser}}}
\newcommand{\tser}{\rightarrow_{\mathsf{ser}}}
\newcommand{\cstep}{\mathsf{cstep}}
\newcommand{\Table}{\mathsf{Table}}
\newcommand{\tcode}[1]{{\small\nolinkurl{#1}}}

\definecolor{palBlue}{HTML}{2B5B84}
\definecolor{palBlueFill}{HTML}{EFF5FA}
\definecolor{palBlueBg}{HTML}{DFECF6}
\definecolor{palTeal}{HTML}{246A62}
\definecolor{palTealFill}{HTML}{EEF7F5}
\definecolor{palTealBg}{HTML}{DCF0EC}
\definecolor{palAmber}{HTML}{9A5B13}
\definecolor{palAmberFill}{HTML}{FDF5EB}
\definecolor{palAmberBg}{HTML}{F8EBD9}
\definecolor{palSlate}{HTML}{4A5568}
\definecolor{palSlateFill}{HTML}{F4F6F8}
\definecolor{palSlateLight}{HTML}{98A4B3}

\begin{document}

\title{Compositional Semantics and Verified Compilation for Finite-Buffer Dynamic Dataflow Hardware}

\author{Yi Huang}
\authornote{Both authors contributed equally to this research.}
\affiliation{%
  \institution{Tsinghua University}
  \city{Beijing}
  \country{China}}
\email{yihuang@ustc.edu}

\author{Xiangyu Kong}
\authornotemark[\value{footnote}]
\affiliation{%
  \institution{Tsinghua University}
  \city{Beijing}
  \country{China}}
\email{kxy21@outlook.com}

\author{Min Zhou}
\affiliation{%
  \institution{Tsinghua University}
  \city{Beijing}
  \country{China}}
\email{mzhou@tsinghua.edu.cn}

\author{Yangdong Deng}
\affiliation{%
  \institution{Tsinghua University}
  \city{Beijing}
  \country{China}}
\email{dengyd@tsinghua.edu.cn}

\author{Jianfeng Zhu}
\affiliation{%
  \institution{Tsinghua University}
  \city{Beijing}
  \country{China}}
\email{jfzhu@tsinghua.edu.cn}

\author{Aoyang Zhang}
\authornote{Corresponding author.}
\affiliation{%
  \institution{Tsinghua University}
  \city{Beijing}
  \country{China}}
\email{aoyang@tsinghua.edu.cn}

\author{Leibo Liu}
\affiliation{%
  \institution{Tsinghua University}
  \city{Beijing}
  \country{China}}
\email{liulb@tsinghua.edu.cn}

\renewcommand{\shortauthors}{Huang et al.}

\begin{abstract}
Accelerators built via dynamically scheduled high-level synthesis (HLS) and reconfigurable
dataflow arrays execute control- and memory-intensive kernels efficiently by triggering
processing elements (PEs) asynchronously once operands arrive.
Translating sequential C programs to these targets relies on multi-pass graph transformations,
where any faulty rewrite can introduce wrong results, memory races, or deadlocks.
Modularly verifying each pass without repeating whole-graph proofs demands isolated subcircuit
semantics, yet finite-FIFO back-pressure, stateful control gates, and shared banked memory
tie every subcircuit to external buffer occupancy and global firing sequences.
Consequently, operational simulations cannot replace subcircuits locally, while classical Kahn
stream models assume unbounded queues and omit blocking writes, gate state, and shared memory.
Encoding these hardware mechanisms together with concurrent interleavings in a single
denotation would again make subcircuit meanings depend on global queues and schedules.
Observing that dataflow accelerators run each kernel invocation from empty buffers to a clean
reset that drains all queues and restores control gates, we reason about functional behavior
along a structured serial schedule and prove equivalence with all asynchronous firing orders
separately.
When FIFO capacity is at least two, our denotational model drops both queues and internal PE
control states while maintaining exact bidirectional adequacy with finite-FIFO serial
execution, interpreting each subcircuit as a partial function over boundary ports and memory
that supports local substitution.
Beyond compiler-generated graphs, clean-reset token conservation under finite buffer capacity
rules out cyclic dependencies among loops, ensuring that any connected, normally wired
unscheduled graph admits a covering structured schedule if and only if it avoids three local
controller-wiring anomalies.
Building on this theory, we mechanize a four-pass optimizing C-to-dataflow compiler in
Rocq~9.1 with no admitted proofs and no custom axioms.
Over the queue-free model, relational transport across port renamings together with an
executed memory-access log under computed addresses verifies multi-bank lowering, copy
elimination, and immediate constant folding, while trace projection on the asynchronous
machine verifies schedule-free dead-PE pruning.
For every terminating source execution whose accesses hit their declared banks, the compiled
hardware finishes without deadlock or races and preserves final memory and outputs under every
asynchronous firing order.
Evaluated on 13 C kernels across FPGA synthesis and a cycle-accurate dataflow simulator, our
verified optimizations remove 49.3\% of lowered PEs and average within 4\% of the FPGA LUT
area of an unverified LLVM-based compiler.
\end{abstract}



\maketitle

\section{Introduction}
\label{sec:intro}

Field-programmable gate arrays (FPGAs) and spatial dataflow architectures, including
coarse-grained reconfigurable arrays (CGRAs) and reconfigurable dataflow architectures (RDAs),
provide high energy efficiency and hardware programmability for compute- and control-intensive
workloads such as machine learning, graph analytics, database query processing, and
genomics~\cite{Gobieski22,Kong25,Ariadne26,Reagen14}.
High-level synthesis (HLS) tools~\cite{Herklotz21,Josipovic18} and dataflow compilers
and mappers~\cite{Gobieski22,Huang26,Nowatzki14} target these architectures by compiling
imperative programs such as C into directed graphs of operators, called processing elements
(PEs).
Statically scheduled HLS~\cite{Herklotz21} and static dataflow
models~\cite{Bourke17,LeeMesserschmitt1987} execute PEs according to a fixed compile-time
schedule or fixed token rates.
Dynamically scheduled HLS~\cite{Josipovic18} and dynamic dataflow
systems~\cite{Gobieski22,Huang26,Kong25,Ariadne26} handle data-dependent branches, variable-trip
loops, and variable memory latency by removing the central schedule: at runtime, each PE fires
asynchronously once all of its required input operands have arrived and its downstream output PEs
have buffer space to accept the result.
Compiling sequential C to such hardware requires inserting control PEs for branches and loops,
threading explicit ordering tokens through memory PEs, and running post-lowering graph
optimizations to eliminate redundant copy, constant, and unused loop-exit
PEs~\cite{ElakhrasEtAl2025,Huang26,Josipovic18,LinEtAl2026}.
Because execution order and termination rely entirely on local queue availability rather than a
central controller, an error in lowering or in any graph optimization can allow concurrent memory
accesses to race or create a cyclic buffer dependency that deadlocks the
circuit~\cite{Lin24,LinEtAl2026}.
Mechanically verified compilers exist for sequential processors (CompCert~\cite{Leroy09}),
synchronous dataflow (V\'elus~\cite{Bourke17}), and statically scheduled finite-state-machine
(FSM) HLS (Vericert~\cite{Herklotz21}), but verified optimizing compilation for bounded-buffer
dynamic dataflow circuits remains open.

\looseness=-1
CompCert~\cite{Leroy09} and Vericert~\cite{Herklotz21} verify passes by operational
simulation, relying on a program counter or central FSM to isolate code blocks.
On bounded-buffer dynamic dataflow circuits (Figure~\ref{fig:overview}(a)), operational states
provide no such locality.
PEs communicate over bounded first-in-first-out (FIFO) queues of capacity $\kappa$ and pause
under \emph{back-pressure} when an output queue is full~\cite{CarloniEtAl2001,CortadellaEtAl2006}.
Firing inside a subcircuit therefore depends on free space in external queues: deleting even a
copy PE removes its queue and alters the enabled asynchronous firing sequences.
Recent operational work on dynamic dataflow accordingly focuses on per-circuit validation or
model checking~\cite{ElakhrasEtAl2025,Lin24}, circuit-level trace refinement of graph
rewrites~\cite{HerklotzEtAl2026}, or lowering over unbounded
channels~\cite{LawDemangeBlazy2025,LinEtAl2026}.
Verifying both source lowering and multi-pass optimizations modularly over bounded queues
without re-proving whole-circuit invariants on each pass motivates a compositional denotational
semantics.

\looseness=-1
Denotational semantics enables local subcircuit substitution by giving each subcircuit an
input-output meaning independent of execution interleavings.
Classical Kahn networks~\cite{Kahn74,KahnMacQueen1977} and stream
algebras~\cite{DiLavore22,Stark92,Stefanescu00} assume unbounded token channels without
blocking writes or shared addressable memory.
Bounded-buffer dynamic dataflow hardware departs from this stream model in three ways.
First, back-pressure makes emission depend on downstream buffer space rather than input values
alone.
Second, control PEs~\cite{OttensteinBallanceMaccabe1990,TuPadua1995} are stateful and selective:
loop-header PEs switch an internal phase bit across iterations, while branch PEs consume tokens
only on the taken arm.
Third, memory PEs update shared banks in parallel, using a \emph{permission token} per bank to
keep same-bank accesses in order.
To prevent data races across banks when addresses are computed at runtime, verification must also
track which addresses and banks are accessed during execution, not just the final memory state.
Modeling bounded queues, phase bits, and parallel interleavings jointly inside a single
denotation would make subcircuit meanings depend on global queue states and schedules again.

\paragraph{Our approach}
Instead of building a monolithic concurrent denotation, we split verification into two
layers (Figure~\ref{fig:overview}(b)) under the \emph{single-activation} execution model of modern
dataflow accelerators~\cite{Gobieski22,Kong25,Ariadne26,LinEtAl2026}, in which each kernel starts
from empty queues and terminates in a clean reset with all queues empty and all loop-header PEs
restored to phase~$0$.
At the \emph{functional layer}, we pair a circuit with a \emph{structured serial schedule} of
sequences, conditionals, and loops, used only for reasoning while hardware fires PEs
asynchronously.
Even in serial order, direct feedback between loop-header PEs ($\phi_a \to \phi_b$ in
Figure~\ref{fig:overview}(a)) can momentarily place two unread tokens in one queue, and outer loops
re-execute their bodies over stale values on untaken branch arms and inner loop-header PEs whose
phase bits changed in earlier iterations.
Under capacity $\kappa \ge 2$, a simultaneous pre-group \emph{snapshot} matches the exact FIFO
heads on feedback edges without tracking queues, while well-structured wiring ensures stale
untaken-arm values are overwritten before being read and terminating inner loops reset their
phase bits to~$0$.
Queues and phase bits are thus eliminated from the semantic domain: each subcircuit denotes a
partial function on boundary wire values and memory with least-fixed-point loops, supporting
local subcircuit substitution and bidirectional equivalence against bounded-FIFO serial
execution.
At the \emph{concurrency layer}, we prove once that any terminating serial run whose memory
accesses target their assigned banks and follow per-bank permission tokens executes without
deadlock and produces the identical memory and outputs under every asynchronous firing order on
$\kappa \ge 2$ queues.

Indexing the denotation by a structured schedule does not restrict it to compiler-generated
graphs.
Consider any connected, single-source unscheduled circuit that resets cleanly under a fixed
finite queue bound across all branch choices and positive loop counts.
Token conservation across clean-reset runs forces control regions into a nested tree, and finite
queue capacity itself excludes cyclic dependencies among loops.
A covering structured schedule therefore exists \emph{if and only if} the circuit avoids
three local controller-wiring obstructions.

Using this two-layer framework, we verify a four-pass optimizing compiler from structured
multi-bank C, allowing arbitrary computed addresses within each bank: C-to-dataflow lowering
(\tcode{Lower}), copy elimination (\tcode{CopyElim}), immediate constant folding
(\tcode{ImmFold}), and global dead-PE elimination (\tcode{DeadElim}).
Standard subcircuit substitution requires old and new subcircuits to share the same port names
and agree on all inputs.
However, \tcode{Lower} maps C variables to circuit ports, \tcode{CopyElim} renames ports across
regions, and \tcode{ImmFold} relies on constant PEs holding known values.
We therefore extend substitution with \emph{relational transport} across state
correspondences to verify functional equivalence of the first three passes purely on the
queue-free semantics.
To provide the per-bank access-legality guarantee required for parallel lifting, we enrich this
transport relation with an auxiliary \emph{memory-access log} recording every executed access,
lifting serial correctness directly to deadlock-free parallel execution under $\kappa \ge 2$.
Finally, \tcode{DeadElim} prunes the unscheduled circuit and may delete non-terminating dead
loops (preserving terminating runs rather than non-termination), so we verify it directly on the
asynchronous machine via trace projection.

\paragraph{Contributions}
All formal definitions, theorems, and compiler proofs are mechanized in Rocq~9.1 with no
admitted proofs and no custom axioms.
\begin{enumerate}
  \item \emph{Queue-free single-activation semantics and bidirectional adequacy}
    (Sections~\ref{sec:semantics} and~\ref{sec:adequacy}).
    We model structured regions without queues as partial functions (single-valued relations) on
    boundary ports and memory using least fixed points and a $\kappa \ge 2$ loop-header snapshot
    rule.
    We prove local composition and subcircuit substitution laws over arbitrary inputs
    (Theorems~\ref{thm:seq-if}, \ref{thm:loop}, \ref{thm:cont}, and~\ref{thm:laws}) and
    bidirectional adequacy against bounded-FIFO serial execution (Theorem~\ref{thm:serial}).
  \item \emph{Exact expressiveness on unscheduled resetting circuits}
    (Section~\ref{sec:expressiveness}).
    We prove that finite queue capacity excludes cyclic dependencies among loops
    (Lemma~\ref{lem:no-loop-knot}).
    Any connected, single-source circuit resetting cleanly under a uniform finite queue bound
    admits a covering structured schedule \emph{if and only if} it avoids three local
    controller-wiring obstructions (Theorems~\ref{thm:covering-schedule} and~\ref{thm:cover-iff}).
  \item \emph{Compositional multi-pass compiler verification to parallel bounded-queue hardware}
    (Section~\ref{sec:compiler}).
    Combining relational transport (Proposition~\ref{prop:transport}) with an ordered
    memory-access log via monoid-writer lifting (Theorems~\ref{thm:erasure}
    and~\ref{thm:table-corr}), we verify \tcode{Lower}, \tcode{CopyElim}, and \tcode{ImmFold} on
    the queue-free semantics.
    We lift terminating bank-legal runs to deadlock-free execution across all asynchronous firing
    orders under $\kappa \ge 2$ (Theorems~\ref{thm:e2e-compiler} and~\ref{thm:wavelet}), and
    verify schedule-free \tcode{DeadElim} via trace projection
    (Theorems~\ref{thm:dead-proj} and~\ref{thm:dead-e2e}).
  \item \emph{Rocq mechanization and hardware evaluation}
    (Sections~\ref{sec:mech} and~\ref{sec:eval}).
    Our 151{,}801-line Rocq~9.1 mechanization (163 modules, checked by \tcode{coqchk}) extracts
    to OCaml.
    Across 13 C benchmarks on Vivado FPGA synthesis and a $6 \times 6$ temporal RDA
    simulator~\cite{Ariadne26}, our passes reduce lowered PEs by 49.3\% and wires by 42.4\%,
    match GCC~\tcode{-O2} outputs, and average within 4\% of the FPGA lookup-table (LUT) area of
    an unverified LLVM-based baseline~\cite{Huang26}.
    Artifacts are available at
    \url{https://github.com/SoftwareDefinedChipTHU/TheAriadneProject}.
\end{enumerate}

\paragraph{Paper organization}
Section~\ref{sec:overview} illustrates the framework on a running example,
Section~\ref{sec:machine} defines the bounded-FIFO machine and schedule contracts,
Sections~\ref{sec:semantics} to~\ref{sec:eval} present the contributions above,
Section~\ref{sec:related} discusses related work, and Section~\ref{sec:concl} concludes.

\section{Overview by Example}
\label{sec:overview}

Before introducing the formal definitions, we walk through one loop kernel to illustrate the
three core contributions of this paper: a queue-free compositional semantics over bounded
FIFO queues, an exact schedule-recovery theorem for unscheduled resetting circuits, and a
two-layer verification architecture for a four-pass optimizing compiler.
The example uses the control and memory primitives of modern dynamic dataflow
fabrics~\cite{Gobieski22,Kong25,Ariadne26}.

\begin{figure}[t]
\centering
\resizebox{\textwidth}{!}{%
\begin{tikzpicture}[
  pe/.style={draw, line width=0.65pt, font=\small, minimum width=10.8mm, minimum height=7.2mm, inner sep=2pt, align=center},
  mpe/.style={draw, line width=0.55pt, font=\scriptsize, minimum width=4.6mm, minimum height=3.4mm, inner sep=1pt, align=center},
  hdr/.style={pe, draw=palTeal, fill=palTealFill},
  mem/.style={pe, draw=palBlue, fill=palBlueFill},
  cmp/.style={pe, draw=palSlate, fill=palSlateFill},
  ext/.style={pe, draw=palAmber, fill=palAmberFill},
  mhdr/.style={mpe, draw=palTeal, fill=palTealFill},
  mmem/.style={mpe, draw=palBlue, fill=palBlueFill},
  mcmp/.style={mpe, draw=palSlate, fill=palSlateFill},
  mext/.style={mpe, draw=palAmber, fill=palAmberFill},
  w/.style={-{Latex[length=1.7mm,width=1.15mm]}, line width=0.6pt, draw=palSlate},
  bk/.style={w, dashed},
  pm/.style={w, draw=palAmber, line width=0.75pt},
  lbla/.style={font=\footnotesize, text=black!85},
  lbl/.style={font=\scriptsize, text=black!85},
  box/.style={draw=palSlate!85, fill=white, line width=0.65pt, align=center, font=\scriptsize, minimum width=55mm, minimum height=6.5mm, inner sep=2.4pt},
  layer/.style={draw, dashed, line width=0.55pt}
]
\begin{scope}[yshift=0.74cm]
\node[hdr] (pa) at (0,3.06) {$\phi_a$};
\node[hdr] (pb) at (0,1.68) {$\phi_b$};
\node[hdr] (pi) at (0,0.46) {$\phi_i$};
\node[hdr] (p0) at (0,-0.68) {$\phi_0$};
\node[cmp] (inc) at (2.40,0.46) {$\mathit{inc}$\\[-1pt]{\footnotesize $i{+}1$}};
\node[mem] (ld)  at (2.40,-0.68) {$\mathit{ld}$\\[-1pt]{\footnotesize $M[i]$}};
\node[cmp] (c)   at (2.40,1.68) {$c$\\[-1pt]{\footnotesize ${<}\,N$}};
\node[cmp] (add) at (4.75,1.68) {$\mathit{add}$\\[-1pt]{\footnotesize $b{+}x$}};
\node[ext] (loa) at (6.75,1.68) {$\mathit{lo}_a$};
\node[ext] (lo0) at (6.75,-0.68) {$\mathit{lo}_0$};

\foreach \n in {pa,pb,pi,p0} { \draw[w] ($(\n.west)+(-0.45,0)$) -- (\n.west); }
\node[lbla, anchor=south west] at ($(pa.north west)+(-0.50,0.06)$) {port 0 (entry)};

\draw[w] (pb.east) .. controls (1.32,2.34) and (3.45,2.34) .. (add.north west);
\draw[w] (pi) to[bend left=14] (inc);
\draw[bk] (inc) to[bend left=14] node[lbla, below=-1pt, pos=0.25] {1} (pi);
\draw[w] (pi.south east) -- (ld.north west);
\draw[pm] (p0) to[bend left=14] (ld);
\draw[pm, dashed] (ld) to[bend left=14] node[lbla, below=-1pt] {1} (p0);
\draw[w] (inc) -- (c);
\draw[w] (c.east) -- ++(0.38,0) node[lbl, right=-1pt, text=palSlate] {$\mathit{cond}$};
\draw[w] (ld.east) -- (4.75,-0.68) -- (add.south);
\draw[pm] (4.75,-0.68) -- (lo0.west);
\fill[palAmber] (4.75,-0.68) circle (1.2pt);
\draw[w] (add) -- (loa);
\draw[bk] (add.north) |- node[lbla, above=-1pt, pos=0.75] {1} (pa.east);
\draw[bk, draw=palTeal, line width=0.95pt] (pa.south) -- node[lbla, left=1.5pt, pos=0.72] {1} (pb.north);

\draw[draw=palTeal, fill=white, line width=0.55pt] (0.50,2.24) rectangle (1.30,2.56);
\draw[draw=palTeal, line width=0.5pt] (0.90,2.24) -- (0.90,2.56);
\node[font=\scriptsize, text=palTeal] at (0.70,2.40) {$a'$};
\node[font=\scriptsize, text=palTeal] at (1.10,2.40) {$a$};
\node[font=\scriptsize, text=palTeal, anchor=west] at (1.34,2.40) {$(\phi_b,1)$ FIFO};
\draw[draw=palTeal, line width=0.45pt, densely dotted] (0.50,2.40) -- (0.04,2.40);

\draw[w] (loa.east) -- ++(0.35,0);
\draw[pm] (lo0.east) -- ++(0.35,0);
\node[lbla, align=center] at (6.25,3.02) {$\mathit{cond}$ feeds port~2\\of every $\phi$ and\\port~1 of every $\mathit{lo}$};
\end{scope}

\draw[draw=palSlate!35, fill=palSlateFill!55, line width=0.45pt]
  (-0.92,-3.12) rectangle (8.38,-0.96);

\node[mhdr] at (-0.54,-1.25) {$\phi$};
\node[lbl, anchor=west] at (-0.22,-1.25) {\ins{Philoop} PE (0: entry, 1: back, 2: cond)};
\node[mmem] at (4.42,-1.25) {$\mathit{ld}$};
\node[lbl, anchor=west] at (4.74,-1.25) {\ins{Predload} PE (0: addr, 1: perm)};

\node[mext] at (-0.54,-1.65) {$\mathit{lo}$};
\node[lbl, anchor=west] at (-0.22,-1.65) {\ins{Loopout} PE (0: val, 1: cond)};
\node[mcmp] at (4.42,-1.65) {\scriptsize op};
\node[lbl, anchor=west] at (4.74,-1.65) {\ins{Compute} PE (ALU / cond)};

\node[lbl, anchor=west, text=black!75] at (-0.76,-2.00) {Each $\phi$ has phase bit $\lambda{\in}\{0,1\}$. All edges buffer in capacity-$\kappa$ FIFOs (drawn at $(\phi_b,1)$).};

\draw[palSlate!25, line width=0.4pt] (-0.78,-2.22) -- (8.24,-2.22);

\draw[w] (-0.76,-2.48) -- (-0.18,-2.48);
\node[lbl, anchor=west] at (-0.10,-2.48) {data wire ($\kappa \ge 2$)};
\draw[bk] (3.80,-2.48) -- (4.38,-2.48);
\node[lbl, anchor=west] at (4.46,-2.48) {feedback wire (to port 1)};

\draw[pm] (-0.76,-2.84) -- (-0.18,-2.84);
\node[lbl, anchor=west] at (-0.10,-2.84) {bank-0 permission wire};
\draw[bk, draw=palTeal, line width=0.95pt] (3.80,-2.84) -- (4.38,-2.84);
\node[lbl, anchor=west] at (4.46,-2.84) {peer-header feedback wire};

\node[font=\small] at (3.73,-3.54) {(a) Optimized dataflow graph (DFG) and PE circuit};

\begin{scope}[xshift=13.90cm, yshift=0.04cm]
\node[box] (src)    at (0, 3.55) {\textbf{Source C unit}\\[-1pt]small-step $\Downarrow \iff \mathcal{S}\den{U}$ (Thm.~\ref{thm:source-denote-exact})};
\node[box] (den)    at (0, 2.45) {\textbf{Activation denotation} $\den{S}_O \in \Dom$\\[-1pt]($\seqc{O}$, $\IfOp_O$, $\LoopOp_O$)};
\node[box] (tden)   at (0, 1.35) {\textbf{Monoid-writer lifting} $\tden{S}_O^{\xi}$\\[-1pt](ordered access log $\ell$)};
\node[box] (ser)    at (0, 0.25) {\textbf{Serial circuit machine}\\[-1pt]$P \Dser^O (w, M')$ \& $\Table(P, m)$};
\node[box] (async)  at (0,-1.35) {\textbf{Parallel async circuit}\\[-1pt](deadlock-free to $(w, M')$, $\kappa \ge 2$)};
\node[box] (pruned) at (0,-2.45) {\textbf{Pruned async circuit} (\tcode{DeadElim})\\[-1pt](final mem, result \& step bound)};

\draw[<->, line width=0.65pt, draw=palSlate] (src) -- node[lbl, right=2pt] {Thms.~\ref{thm:lowering}, \ref{thm:c1elim}, \ref{thm:immfold}} (den);
\draw[<->, line width=0.65pt, draw=palBlue] (den.west) to[out=180, in=180, looseness=0.62] node[lbl, left=2pt, align=right] (adeqlbl) {Thm.~\ref{thm:serial}\\(adequacy)} (ser.west);
\draw[<->, line width=0.65pt, dashed, draw=palSlate] (den) -- node[lbl, right=2pt] {Thm.~\ref{thm:erasure} (erasure)} (tden);
\draw[->,  line width=0.65pt, dashed, draw=palSlate] (tden) -- node[lbl, right=2pt] {Thm.~\ref{thm:table-corr} (table)} (ser);
\draw[->,  line width=0.75pt, draw=black!85] (ser) -- node[lbl, right=3pt, align=left, pos=0.50] {Thm.~\ref{thm:wavelet}\\[-1.5pt](serial-to-parallel)} (async);
\draw[->,  line width=0.65pt, draw=palSlate] (async) -- node[lbl, right=2pt] (projlbl) {Thms.~\ref{thm:dead-proj}, \ref{thm:dead-e2e} (proj.)} (pruned);

\begin{pgfonlayer}{background}
  \node[layer, draw=palBlue!55, fill=palBlueFill!65, fit=(src) (ser) (adeqlbl) (projlbl |- src.north), inner xsep=6pt, inner ysep=5.5pt] (flayer) {};
  \node[font=\scriptsize\bfseries, text=palBlue, anchor=south west] at ($(flayer.north west)+(0.04,0.03)$) {Functional layer {\normalfont(queue-free \& serial)}};
  \coordinate (cl_left) at (flayer.west |- async.north);
  \coordinate (cl_right) at (flayer.east |- pruned.south);
  \node[layer, draw=palSlate!55, fill=palSlateFill!85, fit=(async) (pruned) (cl_left) (cl_right), inner xsep=0pt, inner ysep=5.5pt] (clayer) {};
  \node[font=\scriptsize\bfseries, text=palSlate, align=left, anchor=west] at ($(clayer.west)+(0.16,-0.02)$) {Concurrency\\layer\\{\normalfont(async, $\kappa \ge 2$)}};
\end{pgfonlayer}

\node[font=\small] at ($(clayer.south |- 0,-3.58)$) {(b) Two-layer verification architecture};
\end{scope}
\end{tikzpicture}%
}
\caption{Running example and verification overview. (a)~Optimized dataflow graph (DFG) and PE circuit for $(a, b) \coloneqq (b + M[i], a)$, $i \coloneqq i + 1$ while $i < N$ (constant~$N$), where each DFG node is a PE and every edge buffers tokens in a capacity-$\kappa$ FIFO (shown explicitly on $(\phi_b, 1)$). Headers $\phi_a, \phi_b, \phi_i$ carry the loop variables, $\phi_0$ carries the bank-0 ordering token, and $\mathit{ld}$'s output supplies both $x = M[i]$ to $\mathit{add}$ and the completion token to $\phi_0$ and $\mathit{lo}_0$. (b)~Two-layer verification architecture. The functional layer composes exact equivalences ($\leftrightarrow$) and an auxiliary access-log enrichment (dashed) into end-to-end serial correctness (Thm.~\ref{thm:e2e-compiler}), while the concurrency layer lifts bank-legal serial runs to all parallel interleavings ($\to$) followed by schedule-free dead-PE pruning.}
\Description{Two-part diagram showing (a) the final optimized dataflow graph and PE circuit with a unified legend explaining PE types, port indices, phase bits, and bounded-FIFO wires, and (b) the two-layer verification architecture separating the Functional layer (Source C, Activation denotation, Monoid-writer lifting, Serial circuit machine) from the Concurrency layer (Parallel async circuit with serial-to-parallel lifting and Pruned async circuit after DeadElim via trace projection).}
\label{fig:overview}
\end{figure}

\paragraph{A running example}
\looseness=-1
Consider the imperative loop kernel
\[
  \mathsf{do}\;\{\, x \coloneqq \mathsf{load}_0(i);\; t \coloneqq b + x;\; b \coloneqq a;\; a \coloneqq t;\; i \coloneqq i + 1 \,\}\;\mathsf{while}\;(i < N),
\]
which accumulates elements from memory bank~$0$ while shifting the previous value of $a$ into
$b$, with a fixed constant bound $N$, where only $a$ and the bank-$0$ permission remain live
downstream after exit (e.g., for a trailing store, while $b$ and $i$ are unused).
Figure~\ref{fig:overview}(a) shows the optimized bounded-FIFO circuit ($\kappa \ge 2$) produced by
our compiler.
For functional reasoning, we pair the circuit with a structured serial schedule tree $S$ (a
tree of sequences, conditionals, and loops, which for Figure~\ref{fig:overview}(a) is a single
loop over the headers, body, condition $c$, and exits), while the hardware itself fires all
PEs asynchronously through local handshakes across bounded queues.
One dynamic behavior not visible from the static diagram drives the semantics: every
\ins{Philoop} header (formally defined in Table~\ref{tab:pe-rules}) maintains a 1-bit local
phase $\lambda \in \{0,1\}$.
On loop entry it consumes port~$0$ and switches to $\lambda = 1$.
At the end of each iteration, it forwards port~$1$ when condition $c$ on port~$2$ is nonzero, and
when $c = 0$ it emits no token and resets to $\lambda = 0$ while each \ins{Loopout} gate
releases the final loop value downstream.

\paragraph{Eliminating bounded queues via header snapshots}
To avoid tracking FIFO queues in the semantic state, we want a single partial valuation
$v : \Port \rightharpoonup \Val$ recording the latest value emitted on each output port.
On straight-line code and conditionals, this single-value model is exact because every wire
holds at most one unread token during a serial activation along $S$.
Loops break it even under purely serial execution.
In Figure~\ref{fig:overview}(a), copy elimination has fused $b \coloneqq a$ into the thick
header-to-header back edge from $\phi_a$ to port~$1$ of $\phi_b$.
Because $\phi_a$ emitted $a$ at the start of the iteration, that token is already waiting in
the input queue of $(\phi_b, 1)$ as the back-edge value for the next iteration.
At the end of a continuing iteration ($\lambda = 1, c \neq 0$), firing the headers
$[\phi_a, \phi_b, \phi_i, \phi_0]$ from left to right pushes the new value $a' = b + M[i]$
behind $a$, creating a momentary two-token frontier:
\begin{center}
\small
\begin{tabular}{@{}lll@{}}
\toprule
Continuing iteration ($\lambda = 1, c \neq 0$) & Hardware FIFO at $(\phi_b, 1)$ & Naive valuation at $(\phi_a, 0)$ \\
\midrule
Before headers fire & $[a]$ (from start of iteration) & $a$ \\
After $\phi_a$ fires & $[a, a']$ (length~$2$) & $a'$ \\
Value read by $\phi_b$ & $a$ (queue head) & $a'$ (wrong) \\
\bottomrule
\end{tabular}
\end{center}
With $\kappa = 1$, ready-bit back-pressure would deadlock $\phi_a$.
Reordering headers cannot avoid this phenomenon in general, because parallel hardware fires
ready headers in arbitrary order and mutual swaps such as $(a, b) \coloneqq (b, a)$ form
cycles among headers with no acyclic order.
Rather than reintroducing queues into the semantic domain, Section~\ref{sec:act-group}
evaluates each header group with one \emph{snapshot rule}: port-$1$ back edges read from a
frozen pre-group copy of $v$, while entry and condition ports read from the live valuation.
Lemma~\ref{lem:heads} proves that this snapshot coincides with hardware FIFO heads on every
serial trace under $\kappa \ge 2$, removing bounded queues completely and enabling
bidirectional computational adequacy against the serial hardware machine
(Theorem~\ref{thm:serial}).

\paragraph{Compositional loops under arbitrary inputs and stale PE state}
Queue elimination alone is not enough for compositional compiler proofs.
To justify replacing a loop body $B$ with an interface-equivalent optimized body $B'$ inside an
enclosing loop $L$, without re-establishing whole-program reachability invariants, we need a
compositional loop law
\[
  \den{L}_O = \LoopOp_O\bigl(\den{B}_{X_B}\bigr)
\]
that holds over \emph{arbitrary} boundary inputs.
Intuitively, this equation computes the loop's meaning $\den{L}_O$ on observed output ports $O$ via a fixed-point operator $\LoopOp_O$ solely from the body's meaning $\den{B}_{X_B}$ on body-exported ports $X_B$, hiding $B$'s internal ports and PE phases.
Although Figure~\ref{fig:overview}(a) has a flat body, a general loop body $B$ may contain nested
conditionals and inner loops.
On iteration $r > 1$, the machine therefore re-executes $B$ over whatever internal state
iterations $1, \dots, r-1$ left behind: untaken branch arms retain stale values from earlier
iterations and inner loop headers mutate their local phase bits across iterations.
In contrast, $\den{B}_{X_B}$ evaluates $B$ from a fresh initial frame, so a direct state-by-state
equivalence fails.
Section~\ref{sec:loop} resolves this by separating data visibility from control reset.
First, \emph{stale-value invariance} (Lemma~\ref{lem:frontier}) proves from static
well-structuredness ($\WS$) alone that every firing PE reads only fresh boundary inputs or
ports written earlier in the current iteration, so stale untaken-arm values are never observed
before being overwritten.
Second, \emph{control-state restoration} (Lemma~\ref{lem:seed}) proves that every terminating
inner loop resets all of its headers back to $\lambda = 0$ on exit.
Together they collapse loop execution to a purely boundary-indexed Scott least fixed point
(Theorem~\ref{thm:loop}) and yield local subcircuit congruence for compiler optimizations
(Theorem~\ref{thm:laws}).

\paragraph{Expressiveness: recovering schedules from unscheduled circuits}
Indexing the denotation by a schedule tree $S$ raises a natural question: does our
semantics cover only compiler-generated circuits, or general resetting dynamic dataflow
hardware?
Section~\ref{sec:expressiveness} shows that it covers the latter.
Discard $S$ from Figure~\ref{fig:overview}(a) and keep only the unscheduled wiring graph
(treating memory PEs and permission wires as ordinary nodes and edges).
Suppose the graph resets cleanly (draining all queues and restoring every header to
$\lambda = 0$) across arbitrary branch choices and positive loop counts under one fixed finite
queue bound $\kappa_{\max}$.
We partition ports statically from the graph topology: each ordinary PE places all its ports in
one rate slot, each control gate splits its ports across its controller boundary (placing
\ins{Philoop} entry port~$0$ and \ins{Loopout} output on the outer side, and their remaining
ports on the inner loop side), and directed wires merge connected ports into static
\emph{rate cells}.
In Figure~\ref{fig:overview}(a), this separates the outer boundary into the root cell and groups
$\{\mathit{ld}, \mathit{add}, \mathit{inc}, c\}$ into one child cell.
Because cells are formed from static wiring rather than dynamic firing counts, two separate
loops own distinct controllers, connect only through their outer gates in the parent cell, and
remain distinct child cells even when they execute the same number of iterations.

Clean reset and finite capacity then force this static quotient into a valid schedule tree via
two arguments.
First, empty initial and final queues enforce exact token conservation on every wire, so all
ports in one cell share a single firing count in each run.
Probing distinct controllers with independent branch decisions or iteration counts (such as two
iterations versus one) rules out cross-loop shortcuts, rate cycles, and multi-entry merges,
because any such merge would force one cell to satisfy two unequal firing counts.
The rate quotient must therefore be a finite rooted tree (Lemma~\ref{lem:clock-tree}).
Second, finite FIFO capacity $\kappa_{\max}$ rules out cyclic dependencies among loops (loop knots)
automatically by a pigeonhole argument: if a group of loops mutually wait on one another's
\ins{Loopout} tokens to enter, running every loop for $\kappa_{\max} + 2$ iterations forces the first
controller exceeding $\kappa_{\max}$ firings to pile $\kappa_{\max} + 1$ unread tokens into the selector queue of a
still-idle ($\lambda = 0$) header, overflowing capacity $\kappa_{\max}$ (Lemma~\ref{lem:no-loop-knot}).
Topologically ordering operations within each cell then renders a covering schedule $S$
recursively on the tree.
Consequently, on any normally wired resetting circuit, a covering structured schedule exists
\emph{if and only if} the wiring avoids three local controller-wiring obstructions:
controller-to-data fan-out, mixed loop/branch gate roles, and local branch-stage cycles
(Theorem~\ref{thm:cover-iff}).
Figure~\ref{fig:overview}(a) avoids all three because $c$ is a pure loop controller driving only
selector ports of its own loop gates.

\paragraph{Two-layer compiler verification on the running example}
Instead of reproving global queue and handshake invariants across every compiler pass,
Figure~\ref{fig:overview}(b) factors verification along the boundary between schedule-preserving
equivalence and schedule-breaking global pruning.
On our kernel, \tcode{Lower} initially translates structured multi-bank C into a scheduled
circuit containing forwarding \ins{Copy} PEs (such as for $b \coloneqq a$), exits for all four
headers, and triggered constant generators (\ins{Predconst}, PEs that emit an immediate
constant once per incoming trigger token) supplying constants~$1$ and~$N$ to $\mathit{inc}$
and $c$.
Next, \tcode{CopyElim} removes the \ins{Copy} PEs and rewires $(\phi_b, 1)$ directly to
$(\phi_a, 0)$, producing the header-to-header edge in Figure~\ref{fig:overview}(a), while
\tcode{ImmFold} folds~$1$ and~$N$ into inline immediate operands of $\mathit{inc}$ and $c$ and
leaves the \ins{Predconst} nodes with no consumers.
Although these three passes change the state representation, rename ports, or inline known
constants, extending subcircuit substitution with relational transport
(Proposition~\ref{prop:transport}) lets us verify all three by local structural induction on
$S$ without reasoning about queues.
To connect to parallel execution without polluting the base denotation with concurrency, an
orthogonal monoid-writer lifting tracks the ordered bank-$0$ access log of $\mathit{ld}$ and
preserves the static machine contract across all three passes (Section~\ref{sec:compiler}).

In the concurrency layer, static bank legality and a bounded-queue adaptation of
Wavelet~\cite{LinEtAl2026} lift every terminating, bank-legal serial run to strong
normalization across all parallel asynchronous interleavings under $\kappa \ge 2$,
guaranteeing the exact serial memory, result, and step count (Theorem~\ref{thm:wavelet}).
Finally, \tcode{DeadElim} prunes the unused \ins{Predconst} nodes and unused loop exits
($\mathit{lo}_b, \mathit{lo}_i$) to yield Figure~\ref{fig:overview}(a).
Because global dead-PE elimination drops the schedule tree and may delete side-effect-free
dead infinite loops (turning non-terminating runs into terminating ones), we verify it
operationally on the unscheduled asynchronous circuit via trace projection
(Section~\ref{sec:deadelim}).

\section{Bounded-Buffer Dynamic Dataflow Machine}
\label{sec:machine}

This section formalizes the bounded-buffer dynamic dataflow machine abstracted from
RipTide~\cite{Gobieski22}, Raccoon~\cite{Kong25}, and Ariadne~\cite{Ariadne26}.
We first define the processing elements, bounded FIFO queues, and schedule-free single-PE execution
(Section~\ref{sec:pes}), then introduce structured serial schedules and serial reference execution
(Section~\ref{sec:schedules}), and finally state the static contracts ensuring that a circuit
matches its serial schedule (Section~\ref{sec:ws}).

\subsection{Processing Elements, Bounded Queues, and Single-PE Execution}
\label{sec:pes}

Formally, $\Val = \mathbb{N}$ encodes untyped 64-bit machine words (with $0$ representing false
and any nonzero word representing true), and $\Addr = \mathbb{N}$ indexes memory words.
A memory is a total map $M : \Addr \to \Val$ ($M \in \Mem$, also written $M[i]$ for $M(i)$),
and a \emph{bank layout} $\beta_{\mathsf{addr}} : \Addr \to \Bank$ partitions addresses into
disjoint memory banks.

A \emph{dynamic dataflow system} $G = (\mathcal{P}, E, M_0, \beta)$ consists of a finite set
$\mathcal{P}$ of processing elements (PEs) with distinct identifiers $p \in \Id$,
a set $E$ of directed wires $((s,j),(q,r))$ connecting output port $j$ of PE $s$ to input port
$r$ of PE $q$, an initial memory $M_0$,
and a PE bank map $\beta$ assigning a bank $\beta(p) \in \Bank$ to each memory PE $p$
(paired with $\beta_{\mathsf{addr}}$).
Ports are pairs in $\Port = \Id \times \mathbb{N}$.
Every input port $(q,r)$ has at most one incoming wire.
We write $\src(q,r) = (s,j)$ (or $\src_G(q, r)$ when disambiguating systems) if $((s,j),(q,r)) \in E$ (so $(q,r)$ is a \emph{downstream}
port of $(s,j)$), and $\src(q,r) = \bot$ otherwise.
We also refer to $G$ as a \emph{dataflow circuit} or \emph{dataflow graph}.

\paragraph{Bounded FIFO queues}
Each input port holds a FIFO queue $Q = (d, \kappa, h^{\mathsf{in}}, h^{\mathsf{out}})$
recording its current buffer list $d \in \Val^*$, its capacity $\kappa \in \mathbb{N}$,
and the ghost histories $h^{\mathsf{in}}, h^{\mathsf{out}} \in \Val^*$ of all values pushed
into and popped from the queue.
Pushing appends a value to both $d$ and $h^{\mathsf{in}}$, and
popping removes the head of $d$ and appends it to $h^{\mathsf{out}}$.
Every reachable machine state therefore satisfies
\begin{equation}
\label{eq:fifo}
  h^{\mathsf{in}} = h^{\mathsf{out}} \cdot d
  \qquad\text{and}\qquad
  |d| \le \kappa .
\end{equation}
Intuitively, all pushed tokens equal the popped tokens followed by the buffered tokens within capacity $\kappa$ (FIFO token conservation).

\paragraph{Processing elements and local state}
\looseness=-1
Each PE carries an instruction $\iota$, input queues, output ports,
a ready bit, and a local control state comprising four fields:
the loop phase $\lambda \in \{0,1\}$ of a \ins{Philoop} ($0$ before loop entry, $1$ inside
the loop),
the one-shot trigger bit $\tau \in \{0,1\}$ of a \ins{Start},
and an optional immediate operand $\mathsf{imm}(p) \in \Val \cup \{\bot\}$ together with its operand position $\mathsf{imm\_pos}(p) \in \mathbb{N}$.
Table~\ref{tab:pe-rules} gives all PE firing rules: data/memory PEs (top) and five control
gates (bottom).
Above, \ins{Compute} evaluates a $k$-ary function $f$ on its $k$ inputs (or $k{-}1$ inputs
plus an immediate), \ins{Predload}/\ins{Predstoreout} access memory under a bank permission token and
emit a completion token, \ins{Copy} forwards its input, and \ins{Start}/\ins{Predconst} emit
an immediate.
Below, the five gates realize the gated-SSA control
basis~\cite{OttensteinBallanceMaccabe1990,TuPadua1995}: conditional switches (\ins{Steer},
\ins{Steerrev}), branch join (\ins{Phibranch}, gated-SSA $\gamma$), loop header (\ins{Philoop},
$\mu$), and loop exit (\ins{Loopout}, $\eta$).

\begin{table}[t]
\centering
\caption{\looseness=-1 PE firing rules. Here $x_r$ is the head of input queue $r$, and $\chi$ is the head of port~$2$ of a \ins{Phibranch}. Output $\bot$ denotes no emitted token. Abbreviations: address (addr), value (val), condition (cond), permission token (perm). Control PEs have one output, and \ins{Compute} PEs may replicate their output across multiple ports.}
\label{tab:pe-rules}
\footnotesize
\renewcommand{\arraystretch}{1.06}
\resizebox{\textwidth}{!}{%
\begin{tabular}{@{}l l l l@{}}
\toprule
\textbf{Instruction} & \textbf{Consumed ports} $\need$ & \textbf{Output} & \textbf{State and memory effect} \\
\midrule
\ins{Compute} ($f$, arity $k$) & $\{0,\dots,k{-}1\}$ & $f(x_0,\dots,x_{k-1})$ & none \\
\ins{Predload} & $\{0\}$ addr, $\{1\}$ perm & $M(x_0)$ & none \\
\ins{Predstoreout} & $\{0\}$ addr, $\{1\}$ val, $\{2\}$ perm & $1$ (perm) & $M \coloneqq M[x_0 \mapsto x_1]$ \\
\ins{Copy} & $\{0\}$ & $x_0$ & none \\
\ins{Start} / \ins{Predconst} & $\emptyset$ ($\tau = 0$) / $\{0\}$ & immediate & $\tau \coloneqq 1$ / none \\
\midrule
\ins{Steer} & $\{0\}$ val, $\{1\}$ cond & $x_0$ if $x_1 \neq 0$, else $\bot$ & none \\
\ins{Steerrev}, \ins{Loopout} & $\{0\}$ val, $\{1\}$ cond & $x_0$ if $x_1 = 0$, else $\bot$ & none \\
\ins{Phibranch} & $\{0,2\}$ ($\chi \neq 0$), $\{1,2\}$ ($\chi = 0$) & $x_0$ ($\chi \neq 0$), $x_1$ ($\chi = 0$) & none \\
\ins{Philoop}, $\lambda = 0$ & $\{0\}$ entry & $x_0$ & $\lambda \coloneqq 1$ \\
\ins{Philoop}, $\lambda \neq 0$ & $\{1\}$ back, $\{2\}$ cond & $x_1$ if $x_2 \neq 0$, else $\bot$ & $\lambda \coloneqq 0$ if $x_2 = 0$ \\
\bottomrule
\end{tabular}%
}
\end{table}

Writing $\need(\iota, \lambda, \chi)$ for the consumed port set in Table~\ref{tab:pe-rules},
a PE is \emph{enabled} when its ready bit is set, its instruction guard holds ($\tau = 0$
for \ins{Start}, and port~$2$ non-empty for \ins{Phibranch}), and every port in $\need$ is
non-empty.
Firing pops all ports in $\need$, updates local state and memory,
and pushes each non-$\bot$ output onto every connected downstream queue.
For each output port $(p,j)$ the machine records the history $D_H(p,j)$ of all emitted tokens, and
single-source wiring maintains
\begin{equation}
\label{eq:hist}
  h^{\mathsf{in}}_{q,r} = D_H(s,j)
  \qquad\text{whenever } \src(q,r) = (s,j),
\end{equation}
meaning each wire delivers all tokens emitted by its source port without loss or reordering.
After each firing, a valid/ready handshake recomputes ready bits so that a PE is ready
iff every downstream queue it writes to has a free slot.
We write $G \xrightarrow{p} G'$ when PE $p$ is enabled in $G$ and firing $p$ according to
Table~\ref{tab:pe-rules} yields $G'$, and write $G \xrightarrow{w}^* G'$ for a finite
PE sequence $w \in \Id^*$ of enabled firings.
This single-PE transition models asynchronous data-driven execution
(Sections~\ref{sec:expressiveness} and~\ref{sec:deadelim}).
We next define a serial reference execution on the same machine.

\begin{example}[Back-pressure and permission-token cycling]
\label{ex:pe-firing}
Consider two control-and-memory interactions in Figure~\ref{fig:overview}(a):
\begin{itemize}
  \item \emph{Ready-bit back-pressure at $\phi_a$.}
    The valid/ready handshake keeps $\phi_a$ ready while its downstream queue $(\phi_b, 1)$
    has a free slot.
    With $\kappa = 2$, $\phi_a$ can fire onto a one-token queue, filling $(\phi_b, 1)$ and
    clearing $\phi_a$'s ready bit until $\phi_b$ pops the head.
  \item \emph{Permission handoff and phase reset at $\phi_0$ and $\mathit{ld}$.}
    On loop entry ($\lambda = 0$), header $\phi_0$ consumes the initial bank-$0$ permission
    token on port~$0$, forwards it to $\mathit{ld}$, and switches to $\lambda = 1$.
    In each iteration, $\mathit{ld}$ (\ins{Predload}) consumes address~$i$ and that permission
    token, emitting $x = M[i]$ on port~$0$ (which feeds $\mathit{add}$ and also serves as the
    completion permission token routed to $(\phi_0, 1)$ and $(\mathit{lo}_0, 0)$). When $c$
    finally emits~$0$, $\mathit{lo}_0$ exports the token downstream while $\phi_0$ pops
    $(\phi_0, 1)$ and resets $\lambda \coloneqq 0$ without emitting.
\end{itemize}
\end{example}

\subsection{Serial Schedules and Serial Execution}
\label{sec:schedules}

To specify a deterministic serial reference execution for a dataflow system $G$, we pair $G$
with a \emph{bootstrap} \ins{Start} PE $p_0$ and a
\emph{serial schedule} (or skeleton) $S$ into a \emph{closed program} $P = (G, p_0, S)$:
\begin{align*}
  S \Coloneqq{}& \nil
  \;\mid\; p \,;\, S
  \;\mid\; \Loop(\vec\phi, B, c, \vec{\mathit{lo}}) \,;\, S
  \;\mid\; \If(c, \vec{\mathit{st}}, \vec{\mathit{rv}}, S_{\mathsf{t}}, S_{\mathsf{f}}, \vec\psi) \,;\, S .
\end{align*}
\looseness=-1
Here $\nil$ is empty and $p\,; S$ fires one PE $p$ before $S$, writing $\vec p\,; S$ for prefixing a PE list $\vec p$ (Section~\ref{sec:ws} restricts scheduled straight-line PEs to non-control PEs).
In a loop, $\vec\phi$ lists the \ins{Philoop} headers, $B$ is the body schedule,
$c$ is the condition PE, and $\vec{\mathit{lo}}$ lists the \ins{Loopout} exits.
In a conditional, $c$ computes the branch condition,
routers $\vec{\mathit{st}}$ (\ins{Steer}) and $\vec{\mathit{rv}}$ (\ins{Steerrev}) route
values into the then-arm $S_{\mathsf{t}}$ and else-arm $S_{\mathsf{f}}$,
and $\vec\psi$ (\ins{Phibranch}) join the arm outputs.
Each list $\vec\phi, \vec{\mathit{lo}}, \vec{\mathit{st}}, \vec{\mathit{rv}}, \vec\psi$ holds
data gates plus one permission gate per accessed bank to thread each bank's memory chain
across control boundaries.
The bootstrap PE $p_0$ initiates execution from the host start signal to the circuit.
Unlike earlier spatial architectures that repeatedly invoked acyclic blocks from the
host~\cite{Nowatzki14}, modern dataflow fabrics keep nested loops on chip via \ins{Philoop} and
\ins{Loopout}~\cite{Gobieski22,Kong25,Ariadne26}, running an entire kernel as one activation
from $p_0$ to a \emph{quiescent} reset (empty queues, loop phases reset to $\lambda = 0$ with $p_0$ latched at $\tau = 1$, and no enabled PE) as in
Wavelet~\cite{LinEtAl2026}.
Repeated host launches over streaming inputs are modeled by an enclosing loop.

\looseness=-1
We write $\own(S)$ for the set of PEs occurring in $S$,
and $S_1 \cdot S_2$ for replacing the trailing $\nil$ of $S_1$ by $S_2$.
The set $\vis(S)$ of \emph{visible} PEs whose outputs remain exposed after $S$ completes is
defined recursively (a completed loop exposes only its exits $\vec{\mathit{lo}}$, and a conditional exposes only $c$ and its joins $\vec\psi$, hiding body- and arm-internal ports):
\begin{align*}
  &\vis(\nil) = \emptyset, \qquad \vis(p\,;S) = \{p\} \cup \vis(S),\\
  &\vis(\Loop(\vec\phi,B,c,\vec{\mathit{lo}})\,;S) = \vec{\mathit{lo}} \cup \vis(S),\\
  &\vis(\If(c,\vec{\mathit{st}},\vec{\mathit{rv}},S_{\mathsf{t}},S_{\mathsf{f}},\vec\psi)\,;S) = \{c\} \cup \vec\psi \cup \vis(S).
\end{align*}

\paragraph{Serial reference machine}
A \emph{serial configuration} $C$ pairs $G$ with a continuation stack of
sequential, loop, and branch frames, starting at $[p_0\,; S]$ and ending at $\Done$.
The serial machine executes $P$ deterministically by firing one PE at a time in schedule
order.
After firing $p_0$:
\begin{itemize}
  \item For $p\,;S$, it fires $p$ and proceeds to $S$.
  \item For $\Loop(\vec\phi,B,c,\vec{\mathit{lo}})\,;S$, it fires all headers $\vec\phi$ (in
    phase~$0$, consuming entry ports) and pushes a loop frame holding
    $(B, c, \vec{\mathit{lo}}, \vec\phi, S)$.
    Each iteration executes $B$, fires $c$ to obtain decision $d$, fires $\vec{\mathit{lo}}$,
    and fires $\vec\phi$ again (in phase~$1$).
    If $d \neq 0$ it begins the next iteration,
    and if $d = 0$ it pops the loop frame and continues with $S$.
  \item For $\If(c,\vec{\mathit{st}},\vec{\mathit{rv}},S_{\mathsf{t}},S_{\mathsf{f}},\vec\psi)\,;S$,
    it fires $c$ to obtain decision $d$, then fires $\vec{\mathit{st}}$ and $\vec{\mathit{rv}}$,
    pushes a branch frame holding the selected arm ($S_{\mathsf{t}}$ if $d \neq 0$,
    $S_{\mathsf{f}}$ if $d = 0$), $\vec\psi$, and $S$,
    fires $\vec\psi$ on return, and continues with $S$.
\end{itemize}
We write $C \tser C'$ for a single step of the serial machine (with reflexive-transitive closure $\tser^*$),
and $P \Dser^O (w, M')$ if serial execution from the initial configuration reaches $\Done$
with memory $M'$ and exported port valuation $w : O \to \Val$ with
$w(p,j) = \last(D_H(p,j))$ (the final element of non-empty history $D_H(p,j)$) on every observed port $(p,j) \in O$,
where observed port sets $O$ range over valid output ports of $\{p_0\} \cup \vis(S)$.

\subsection{Static Well-Structuredness and Program Contracts}
\label{sec:ws}

Not every dataflow graph fits a schedule.
To ensure that $G$ and $S$ match (so every PE reads values produced earlier
in $S$ and memory accesses follow per-bank permission chains), we first define a static predicate
$\WS(G, S, A, \pi)$ checkable on $G$ and $S$ and then lift it to the closed program level.
Here $A \subseteq \Id$ is the set of PEs whose outputs are available before $S$,
and $\pi : \Bank \rightharpoonup \Id$ maps each bank to the PE currently holding its
permission token.
$\WS$ conjoins four conditions:
\begin{enumerate}
  \item \emph{Local well-formedness.}
    Each PE in $S$ appears once, is not a \ins{Start}, matches its instruction arities,
    and has one incoming wire per active input port.
  \item \emph{Straight-line code.} At $p\,;S'$,
    $p$ is not a control gate (\ins{Philoop}, \ins{Loopout}, \ins{Steer}, \ins{Steerrev},
    \ins{Phibranch}),
    all data inputs of $p$ come from $A$,
    a memory PE of bank $b$ takes its permission from $\pi(b)$ and updates $\pi(b)$ to
    $p$, and $S'$ satisfies $\WS$ under $A \cup \{p\}$.
  \item \emph{Control constructs.} In $\Loop(\vec\phi,B,c,\vec{\mathit{lo}})\,;S'$,
    headers read port~$0$ from $A$, port~$1$ from $\vec\phi \cup \vis(B)$,
    and port~$2$ from $c$,
    the body $B$ satisfies $\WS$ under $\vec\phi$ with each accessed bank~$b$ initialized to a
    permission header $\phi_b \in \vec\phi$ reading port~$0$ from $\pi(b)$,
    the \ins{Compute} condition $c$ reads from $\vec\phi \cup \vis(B)$,
    exits read port~$0$ from $\vec\phi \cup \vis(B)$ and port~$1$ from $c$,
    each accessed bank's final permission producer in $B$ feeds port~$1$ of $\phi_b$ and
    port~$0$ of its exit $\mathit{lo}_b \in \vec{\mathit{lo}}$,
    and $S'$ satisfies $\WS$ under $A \cup \vec{\mathit{lo}}$ with each accessed bank rebound to $\mathit{lo}_b$.
    In $\If(c,\vec{\mathit{st}},\vec{\mathit{rv}},S_{\mathsf{t}},S_{\mathsf{f}},\vec\psi)\,;S'$,
    the \ins{Compute} condition $c$ reads from $A$,
    routers read port~$0$ from $A$ and port~$1$ from $c$,
    both arms satisfy $\WS$ under their respective routed sets ($\vec{\mathit{st}}$ and $\vec{\mathit{rv}}$)
    with each accessed bank~$b$ routed from $\pi(b)$ through its permission routers,
    each join reads port~$0$ from $\vec{\mathit{st}} \cup \vis(S_{\mathsf{t}})$,
    port~$1$ from $\vec{\mathit{rv}} \cup \vis(S_{\mathsf{f}})$, and port~$2$ from $c$
    (with each accessed bank's join $\psi_b \in \vec\psi$ reading the final permission producers
    of the two arms),
    and $S'$ satisfies $\WS$ under $A \cup \{c\} \cup \vec\psi$ with each accessed bank rebound to
    $\psi_b$.
  \item \emph{Region closure.} \looseness=-1 Wires leaving a loop's headers, body,
    or condition stay inside the loop,
    and wires leaving its exits go outside it.
    The same holds for a conditional's internal PEs and joins.
\end{enumerate}

A closed program $P = (G, p_0, S)$ satisfies the initial contract $\InitOk(P, \kappa)$ if
$\mathcal{P} = \{p_0\} \cup \own(S)$, every queue has capacity $\kappa \ge 2$, all queues and
histories start empty, all PEs start ready with $\lambda = \tau = 0$, $p_0$ is a valid
bootstrap \ins{Start}, and $S$ satisfies $\WS$ from $A = \{p_0\}$ with $\pi(b) = p_0$ for
every bank $b$.
Table~\ref{tab:notation} summarizes the notation and semantic layers used throughout the
rest of the paper.

\begin{table}[t]
\centering
\caption{Semantic abstraction layers and state representations across Sections~\ref{sec:machine} to~\ref{sec:compiler}. The top two layers are defined here, and the bottom two preview Sections~\ref{sec:semantics} and~\ref{sec:compiler}. For any region $S$, $\own(S)$ denotes all PEs in $S$, $\vis(S)$ denotes PEs whose outputs remain exposed after $S$, and $\bnd(S)$ denotes external source ports feeding $S$ from outside $\own(S)$.}
\label{tab:notation}
\footnotesize
\renewcommand{\arraystretch}{1.06}
\resizebox{\textwidth}{!}{%
\begin{tabular}{@{}l l l l l@{}}
\toprule
\textbf{Abstraction layer} & \textbf{State} & \textbf{Tracked components} & \textbf{Semantics / transition} & \textbf{Sec.} \\
\midrule
Unscheduled dataflow circuit & $G$ (graph $N$) & PEs, wires, gate roles, bounded FIFOs (no schedule) & $G \xrightarrow{p} G',\; G \xrightarrow{w}^* G'$ & \ref{sec:pes}, \ref{sec:expressiveness}, \ref{sec:deadelim} \\
Bounded-FIFO serial machine & $C$ & System $G$ ($\kappa \ge 2$ FIFOs), continuation stack, $D_H$ & $C \tser C',\; P \Dser^O (w, M')$ & \ref{sec:schedules}, \ref{sec:adequacy} \\
Activation frame & $\gamma = (v, M, \omega)$ & Queue-free valuation $v$, memory $M$, control bits $\omega$ & $\mathcal{M}_{\mathcal{E}}\den{S},\; \den{S}_O \in \Dom$ & \ref{sec:semantics}, \ref{sec:adequacy}, \ref{sec:compiler} \\
Traced writer frame & $(\gamma, \ell)$ & Frame $\gamma$ plus ordered memory-access log $\ell$ & $\mathcal{M}_{\mathcal{E}}^{\mathsf{tr}}\den{S}^{\xi},\; \Table(P, m)$ & \ref{sec:traced}--\ref{sec:e2e} \\
\bottomrule
\end{tabular}%
}
\end{table}

\section{Single-Activation Denotational Semantics and Algebra}
\label{sec:semantics}

\looseness=-1
Even on the serial reference machine $C \tser C'$ (Section~\ref{sec:schedules}), every state
carries bounded FIFO queues, ready bits, and a continuation stack.
This section drops queues and defines a compositional denotational semantics in two steps: we
first define a \emph{frame-level} semantics $\mathcal{M}_{\mathcal{E}}\den{S}$ over queue-free
activation frames, and then hide internal ports and control bits to obtain a
\emph{port-interface} region semantics $\den{S}_O$ for local substitution
(Section~\ref{sec:act-group}).
Sections~\ref{sec:comp} and~\ref{sec:loop} prove composition laws over arbitrary inputs, and
Section~\ref{sec:algebra} proves continuity and congruence.

\subsection{Structural Activation Semantics}
\label{sec:act-group}

To eliminate bounded FIFO queues, we collapse the machine state of Section~\ref{sec:pes} into
an \emph{activation frame} $\gamma = (v_\gamma, M_\gamma, \omega_\gamma) \in \mathsf{Frame}$:
a partial port valuation $v_\gamma : \Port \rightharpoonup \Val$ holding each output port's
latest value, memory $M_\gamma \in \Mem$, and a control-bit map
$\omega_\gamma : \Id \to \{0, 1\}$ recording each \ins{Philoop}'s phase $\lambda$ and each
\ins{Start}'s trigger bit $\tau$ ($0$ elsewhere, omitting the frame subscript when clear from
context).
Because wiring and PE instructions are fixed at runtime, we collect them into a \emph{static
environment} $\mathcal{E}$ (writing $\mathcal{E}_G$ for that of $G$): for each PE $p \in \Id$,
port valuation $v$, and input port $r$, $\mathcal{E}$ gives the input lookup
$\inp(v, p)(r) = v(\src(p, r))$ (written $\inp_G$ for $G$) and atomic frame transition
$\mathsf{atom}_{\mathcal{E}}(p) \subseteq \mathsf{Frame} \times \mathsf{Frame}$ from
Table~\ref{tab:pe-rules}.
Writing $\mathrm{id}$ for the identity relation on frames and $R_1 ; R_2$ for the composition
of binary relations $R_1, R_2$, sequentially firing a PE list $\vec p = [p_1, \dots, p_m]$ is
given by $\mathsf{group}_{\mathcal{E}}(\vec p) = \mathsf{atom}_{\mathcal{E}}(p_1) ; \cdots ;
\mathsf{atom}_{\mathcal{E}}(p_m)$ (with $\mathsf{group}_{\mathcal{E}}([]) = \mathrm{id}$).

\paragraph{Header-group snapshots}
As shown in Figure~\ref{fig:overview}(a) (Section~\ref{sec:overview}), header-to-header back
edges (such as $\phi_a \to (\phi_b, 1)$) break naive single-value updates when headers
$\vec\phi = [\phi_1, \dots, \phi_m]$ fire in sequence, because an earlier header overwrites $v$
before a later header reads its previous-iteration value on port~$1$.
We match the hardware FIFO head by freezing $v_\gamma$ right before the group fires (the
\emph{pre-group snapshot}): let $\mathsf{atom}_{\mathcal{E}}^{f}(p)$ agree with
$\mathsf{atom}_{\mathcal{E}}(p)$ except that port~$1$ reads $\inp(f, p)(1)$ from snapshot $f$,
and define the \emph{header-group relation} by
\[
  \mathsf{phi\_group}_{\mathcal{E}}(\vec\phi)(\gamma, \gamma')
  \iff
  \bigl(\mathsf{atom}_{\mathcal{E}}^{v_\gamma}(\phi_1) ; \cdots ; \mathsf{atom}_{\mathcal{E}}^{v_\gamma}(\phi_m)\bigr)(\gamma, \gamma').
\]

\paragraph{Loop fixed points and semantics}
Following one loop iteration of the serial rule in Section~\ref{sec:schedules} (body $B$,
condition $c$, exits $\vec{\mathit{lo}}$, and headers $\vec\phi$), let
$T \subseteq \mathsf{Frame} \times \mathsf{Frame}$ be the body frame relation and let $K$
stand for the remaining iterations.
The single-iteration unfolding operator (\emph{loop functional})
$\Phi_{\mathcal{E}, T, c, \vec{\mathit{lo}}, \vec\phi}$ maps an iteration-entry frame $\gamma$
to a loop-exit frame $\gamma_{\mathsf{f}}$, stopping at $\gamma'$ when $d = 0$ and continuing
via $K$ when $d \neq 0$ (firing $\vec\phi$ before testing $d = 0$ so exit resets $\lambda \coloneqq 0$ while continuation loads back-edge snapshots):
\begin{align*}
  &\Phi_{\mathcal{E}, T, c, \vec{\mathit{lo}}, \vec\phi}(K)(\gamma, \gamma_{\mathsf{f}}) \iff
    \exists \gamma_B, \gamma_c, d, \gamma_{\mathsf{lo}}, \gamma'.\;
    T(\gamma, \gamma_B) \;\land\; \mathsf{atom}_{\mathcal{E}}(c)(\gamma_B, \gamma_c)\\
  &\qquad \land\; v_{\gamma_c}(c, 0) = d
    \;\land\; \mathsf{group}_{\mathcal{E}}(\vec{\mathit{lo}})(\gamma_c, \gamma_{\mathsf{lo}})
    \;\land\; \mathsf{phi\_group}_{\mathcal{E}}(\vec\phi)(\gamma_{\mathsf{lo}}, \gamma')\\
  &\qquad \land\; \bigl(\text{if } d = 0 \text{ then } \gamma_{\mathsf{f}} = \gamma' \text{ else } K(\gamma', \gamma_{\mathsf{f}})\bigr).
\end{align*}
Since $K$ occurs only positively (and only when $d \neq 0$),
$\Phi_{\mathcal{E}, T, c, \vec{\mathit{lo}}, \vec\phi}$ is monotone and preserves directed
unions, hence Scott-continuous on frame relations~\cite{AbramskyJung94,Winskel93}.
By Kleene's fixed-point theorem~\cite{AbramskyJung94}, its least fixed point gives the
\emph{loop semantics}
\[
  \mathsf{loop\_sem}_{\mathcal{E}}(T, c, \vec{\mathit{lo}}, \vec\phi)
  = \lfp\bigl(\Phi_{\mathcal{E}, T, c, \vec{\mathit{lo}}, \vec\phi}\bigr)
  = \bigcup_{n \ge 0} \Phi_{\mathcal{E}, T, c, \vec{\mathit{lo}}, \vec\phi}^n(\emptyset),
\]
satisfying $\mathsf{loop\_sem} = \Phi(\mathsf{loop\_sem})$.
Concretely, each iterate $\Phi^n(\emptyset)$ captures runs exiting within $n$ iterations, so
their union $\mathsf{loop\_sem}$ relates an iteration-entry frame $\gamma$ to an exit frame
$\gamma_{\mathsf{f}}$ precisely when repeating the loop terminates with $d = 0$ after finitely
many iterations.

With atomic steps, header-group snapshots, and loop fixed points in place, we now define the
frame-level and port-interface semantics of any schedule $S$.

\begin{definition}[Structural denotational semantics]
\label{def:math-den}
The \emph{frame-level denotation} $\mathcal{M}_{\mathcal{E}}\den{S} \subseteq \mathsf{Frame} \times \mathsf{Frame}$
is defined by structural recursion on $S$ (entering a loop via $\mathsf{phi\_group}$ before
iterating $\mathsf{loop\_sem}$, and evaluating a conditional through $c$, routers
$\vec{\mathit{st}} \cdot \vec{\mathit{rv}}$, the chosen arm $S^d$, and joins $\vec\psi$):
\begin{align*}
  \mathcal{M}_{\mathcal{E}}\den{\nil} &= \mathrm{id},\\
  \mathcal{M}_{\mathcal{E}}\den{p\,; S} &= \mathsf{atom}_{\mathcal{E}}(p) ; \mathcal{M}_{\mathcal{E}}\den{S},\\
  \mathcal{M}_{\mathcal{E}}\den{\Loop(\vec\phi, B, c, \vec{\mathit{lo}})\,; S}
    &= \mathsf{phi\_group}_{\mathcal{E}}(\vec\phi) ;
       \mathsf{loop\_sem}_{\mathcal{E}}\bigl(\mathcal{M}_{\mathcal{E}}\den{B}, c, \vec{\mathit{lo}}, \vec\phi\bigr) ;
       \mathcal{M}_{\mathcal{E}}\den{S},\\
  \mathcal{M}_{\mathcal{E}}\den{\If(c, \vec{\mathit{st}}, \vec{\mathit{rv}}, S_{\mathsf{t}}, S_{\mathsf{f}}, \vec\psi)\,; S}(\gamma, \gamma')
    &\iff \exists \gamma_c, d, \gamma_{\mathsf{r}}, \gamma_{\mathsf{b}}, \gamma_{\mathsf{m}}.\;
      \mathsf{atom}_{\mathcal{E}}(c)(\gamma, \gamma_c) \;\land\; v_{\gamma_c}(c, 0) = d\\
    &\qquad \land\; \mathsf{group}_{\mathcal{E}}(\vec{\mathit{st}} \cdot \vec{\mathit{rv}})(\gamma_c, \gamma_{\mathsf{r}})
      \;\land\; \mathcal{M}_{\mathcal{E}}\den{S^d}(\gamma_{\mathsf{r}}, \gamma_{\mathsf{b}})\\
    &\qquad \land\; \mathsf{group}_{\mathcal{E}}(\vec\psi)(\gamma_{\mathsf{b}}, \gamma_{\mathsf{m}})
      \;\land\; \mathcal{M}_{\mathcal{E}}\den{S}(\gamma_{\mathsf{m}}, \gamma'),
\end{align*}
where $S^d$ is $S_{\mathsf{t}}$ if $d \neq 0$ and $S_{\mathsf{f}}$ if $d = 0$.
To hide internal ports and control bits behind an explicit port interface $I, O \subseteq \Port$,
we restrict $v$ to ports in $I$ ($v|_I$, undefined outside $I$), start from the zeroed control-bit
map $\omega_0$ ($\omega_0(p) = 0$), and project outputs onto $O$, defining the
\emph{port-interface region meaning} $\den{S}_{I, O}^{\mathcal{E}}$ by
\begin{equation}
\label{eq:region-math}
  ((v, M), (w, M')) \in \den{S}_{I, O}^{\mathcal{E}}
  \iff
  \exists \gamma'.\; \mathcal{M}_{\mathcal{E}}\den{S}\bigl((v|_I, M, \omega_0), \gamma'\bigr)
  \;\land\; w = v_{\gamma'}|_O \;\land\; M' = M_{\gamma'}.
\end{equation}
For a fixed system $G$, we take the default input interface to be the external boundary
$\bnd(S) = \{(s, j) \in \Port \mid \exists (q, r).\; (s, j) = \src(q, r) \land q \in \own(S) \land s \notin \own(S)\}$,
writing $\start_S(v, M) = (v|_{\bnd(S)}, M, \omega_0)$ and abbreviating
$\den{S}_O = \den{S}_{\bnd(S), O}^{\mathcal{E}_G}$.
\end{definition}

\paragraph{Locality and semantic domain}
Before proving composition laws in Sections~\ref{sec:comp} to~\ref{sec:algebra}, we establish
two basic properties of Definition~\ref{def:math-den}.
First, because $\mathcal{M}_{\mathcal{E}}\den{S}$ and $\bnd(S)$ query $\mathcal{E}$ only on
$\own(S)$, any two circuits agreeing on the PEs and incoming wiring of $\own(S)$ assign $S$
the same meaning.
Second, to represent deterministic partial meanings and loop limits, for sets $X$ and $Y$ let
$\Dom^{X,Y}$ be the set of single-valued relations in $X \times Y$ ordered by inclusion
$\subseteq$: for $R_1, R_2 \in \Dom^{X,Y}$, $R_1 \subseteq R_2$ means $R_2$ terminates on at
least all inputs where $R_1$ terminates and agrees on outputs.
Frame-level denotations belong to $\Dom^{\mathsf{Frame}, \mathsf{Frame}}$, while
port-interface region meanings belong to $\Dom = \Dom^{\Sigma, \Sigma}$ with
$\Sigma = (\Port \rightharpoonup \Val) \times \Mem$.
An input with no related output denotes non-termination or stuckness, which reduces strictly
to loop divergence under $\InitOk$ (Theorem~\ref{thm:serial}).

\begin{proposition}[Semantic domain]
\label{thm:dcpo}
For all sets $X$ and $Y$, $(\Dom^{X,Y}, \subseteq)$ is a pointed dcpo (directed-complete
partial order) with least element $\emptyset$ and directed least upper bounds given by
set union.
For every system $G$ and schedule $S$, $\mathcal{M}_{\mathcal{E}_G}\den{S}$ belongs to
$\Dom^{\mathsf{Frame}, \mathsf{Frame}}$, so every region meaning $\den{S}_O$ belongs to $\Dom$
and equals the union of its finite Kleene loop approximations.
\end{proposition}

\begin{proof}[Proof sketch]
Directed unions in $\Dom^{X,Y}$ remain single-valued because any two pairs share an upper
bound $R_u$ in the directed family.
Single-valuedness of $\mathcal{M}_{\mathcal{E}_G}\den{S}$ follows by structural induction on $S$
from determinism of Table~\ref{tab:pe-rules} and induction on $\Phi^n(\emptyset)$ for loops,
and Eq.~\eqref{eq:region-math} transfers both single-valuedness and Kleene unions to
$\den{S}_O \in \Dom$ (full proof in Appendix~\ref{app:semantics}).
\end{proof}

\begin{remark}[Relation to while-program semantics]
\label{rem:vs-while}
Like the relational semantics of while programs~\cite{Winskel93},
Definition~\ref{def:math-den} builds meanings via relational composition, branching, and Scott
least fixed points, but over circuit port valuations and stateful PE control bits rather than
source variables (which no longer exist after \tcode{CopyElim}/\tcode{ImmFold} or schedule
recovery in Section~\ref{sec:expressiveness}).
Unlike a while language where loop composition is immediate, here we must prove that
stale PE state across iterations is unobservable (Section~\ref{sec:loop}) and that this
queue-free model is adequate for the bounded-FIFO machine (Section~\ref{sec:adequacy}).
\end{remark}

\subsection{Composition Laws for Sequencing and Conditionals}
\label{sec:comp}

We next show how to compute the interface meaning of a composite region solely from the
interface meanings of its subregions over arbitrary inputs $(v, M) \in \Sigma$, using
operators $\seqc{O}$, $\IfOp_O$, and $\LoopOp_O$ on the semantic domain $\Dom$.
This decomposition is not automatic: a subregion's interface meaning $\den{S}_O$ runs $S$ in
isolation from its clean start frame $\start_S$, whereas inside a larger circuit $S$ starts
from whatever frame earlier PEs left behind.
For sequencing and conditionals, each later subregion contains only unfired PEs, so two
isolation properties suffice to bridge this gap: running a subcircuit never alters wires or
control bits outside it (Lemma~\ref{lem:frame}), and its behavior depends only on its own PEs
and the values arriving on its boundary wires (Lemma~\ref{lem:ctx}).
Loops re-execute on already-fired PEs and are treated in Section~\ref{sec:loop}.

\begin{lemma}[Frame invariance]
\label{lem:frame}
If $\mathcal{M}_{\mathcal{E}_G}\den{S}(\gamma, \gamma')$ and $p \notin \own(S)$,
then $\omega_{\gamma'}(p) = \omega_\gamma(p)$ and $v_{\gamma'}(p, j) = v_\gamma(p, j)$ for all
$j$.
\end{lemma}

\begin{proof}
By structural induction on $S$ (inducting on $n$ for $\Phi^n(\emptyset)$ in loops).
By Table~\ref{tab:pe-rules}, each atomic transition $\mathsf{atom}_{\mathcal{E}_G}(q)$ updates
only $\omega(q)$ and $v(q, \cdot)$.
Since $\mathcal{M}_{\mathcal{E}_G}\den{S}$ fires only PEs $q \in \own(S)$ and
$p \notin \own(S)$, every step has $q \neq p$ and leaves $\omega(p)$ and $v(p, j)$ unchanged.
\end{proof}

\begin{definition}[Context equivalence]
\label{def:ctx}
\looseness=-1
For $U \subseteq \Id$, frames $\gamma_1, \gamma_2$ are \emph{context equivalent on $U$}
($\gamma_1 \equiv_U \gamma_2$) if $M_{\gamma_1} = M_{\gamma_2}$ and, for every $p \in U$, they
agree on $\omega(p)$, outputs $v(p, \cdot)$, and inputs $\inp(v, p)(r)$ (for every input port
$r$).
\end{definition}

\begin{lemma}[Context invariance]
\label{lem:ctx}
Let $\own(S) \subseteq U$.
\begin{enumerate}
  \item If $\gamma_1 \equiv_U \gamma_2$ and $\mathcal{M}_{\mathcal{E}_G}\den{S}(\gamma_1, \gamma_1')$,
    then $\exists \gamma_2'.\; \mathcal{M}_{\mathcal{E}_G}\den{S}(\gamma_2, \gamma_2') \land \gamma_1' \equiv_U \gamma_2'$ (symmetrically).
  \item If $M_{\gamma_1} = M_{\gamma_2}$ and $\gamma_1, \gamma_2$ agree on $\omega, v$ over $U$
    and on $v$ over $\bnd(S)$, then $\gamma_1 \equiv_{\own(S)} \gamma_2$.
\end{enumerate}
\end{lemma}

\begin{proof}[Proof sketch]
\looseness=-1
For~(1), every atomic step or header-group snapshot on PEs in $\own(S) \subseteq U$ reads only
the inputs and control bits of PEs in $U$ (which match by $\gamma_1 \equiv_U \gamma_2$), so
determinism of Table~\ref{tab:pe-rules} produces matching memory, outputs, and control bits
and preserves $\equiv_U$.
Structural induction on $S$ (inducting on $n$ for $\Phi^n(\emptyset)$ in loops) lifts this
to $\mathcal{M}_{\mathcal{E}_G}\den{S}$.
For~(2), every incoming wire to $\own(S)$ originates in either $\own(S) \subseteq U$ or
$\bnd(S)$, so all inputs $\inp(v, p)(r)$ agree for $p \in \own(S)$ (full proof in
Appendix~\ref{app:semantics}).
\end{proof}

\paragraph{Sequential composition}
When two subcircuits $S_1$ and $S_2$ run in series, $S_2$ reads both wires entering from
outside $S_1 \cdot S_2$ (already in $v$) and wires newly produced by $S_1$ (in $w_1$).
To update the wire valuation $v$ with a subcircuit's newly produced values $w$ on its exported
ports $X \subseteq \Port$, we define the \emph{port-set patch}
$v \rhd_X w : \Port \rightharpoonup \Val$:
\[
  (v \rhd_X w)(p, j) =
  \begin{cases}
    w(p, j) & \text{if } (p, j) \in X,\\
    v(p, j) & \text{otherwise.}
  \end{cases}
\]
Reserving $O$ for the composite region's observed outputs, each subcircuit has a port
interface $(I, X)$ of boundary inputs $I$ and exported outputs $X$.

Consider two schedules $S_1, S_2$ with disjoint PE sets and no backward wires from $S_2$ to
$S_1$, written $\NoBack(S_1, S_2)$.
Their boundary inputs are $I = \bnd(S_1 \cdot S_2)$ overall, $I_1 = \bnd(S_1)$, and
$I_2 = \bnd(S_2)$.
Writing $\own(S) \times \mathbb{N}$ for all output ports of PEs in $S$, subcircuit $S_1$
exports the ports feeding $S_2$ or $O$, namely
$X_1 = (O \cup I_2) \cap (\own(S_1) \times \mathbb{N})$, while $S_2$ exports
$X_2 = O \cap (\own(S_2) \times \mathbb{N})$.
For any relations $R_1, R_2 \in \Dom$ on these interfaces (and similarly for any fixed
interfaces $(I_1, X_1), (I_2, X_2), I, O$), the sequential operator $R_1 \seqc{O} R_2 \in \Dom$
wires $R_1$ into $R_2$: it runs $R_1$ on $v|_{I_1}$, updates $v|_I$ with $R_1$'s outputs $w_1$
to form the intermediate valuation $v_1$, feeds $v_1|_{I_2}$ to $R_2$, and updates $v_1$ with $R_2$'s outputs $w_2$ before
projecting onto $O$:
\begin{equation}
\label{eq:seq}
\begin{aligned}
  &(R_1 \seqc{O} R_2)((v, M), (w, M'')) \iff \exists w_1, w_2, M'.\\
  &\qquad R_1\bigl((v|_{I_1}, M), (w_1, M')\bigr)
    \;\land\; R_2\bigl((v_1|_{I_2}, M'), (w_2, M'')\bigr)
    \;\land\; w = (v_1 \rhd_{X_2} w_2)\big|_O,
\end{aligned}
\end{equation}
where $v_1 = v|_I \rhd_{X_1} w_1$.

\paragraph{Conditional composition}
Once condition $c$ chooses an arm, a standalone conditional
$S_{\mathsf{if}} = \If(c, \vec{\mathit{st}}, \vec{\mathit{rv}}, S_{\mathsf{t}}, S_{\mathsf{f}}, \vec\psi)\,;\nil$
behaves like three subcircuits in series (if a trailing schedule $S_{\mathsf{r}}$ follows, we
compose $S_{\mathsf{if}} \cdot S_{\mathsf{r}}$ via Eq.~\eqref{eq:seq}): first the routing
prefix $\mathsf{pre} = c\,;\vec{\mathit{st}}\,;\vec{\mathit{rv}}\,;\nil$ computes
$d = u(c, 0)$ and routes inputs into the arms, next only the selected arm ($S_{\mathsf{t}}$ if
$d \neq 0$, $S_{\mathsf{f}}$ if $d = 0$) executes, and finally the join group
$\mathsf{join} = \vec\psi\,;\nil$ selects the arm's outputs.
Their boundary inputs are $I_{\mathsf{if}} = \bnd(S_{\mathsf{if}})$,
$I_{\mathsf{p}} = \bnd(\mathsf{pre})$, $I_{\psi} = \bnd(\mathsf{join})$, and
$I_a = \bnd(S_a)$ for each arm $a \in \{\mathsf{t}, \mathsf{f}\}$, and each stage exports the
ports needed by later stages or $O$ (including $(c, 0)$ in $X_{\mathsf{p}}$ so $\IfOp_O$ can read the branch decision):
\[
  X_{\mathsf{p}} = (\{(c, 0)\} \cup O \cup I_{\mathsf{t}} \cup I_{\mathsf{f}} \cup I_{\psi})
    \cap (\own(\mathsf{pre}) \times \mathbb{N}),
  \quad
  X_a = (O \cup I_{\psi}) \cap (\own(S_a) \times \mathbb{N}),
  \quad
  X_{\psi} = O \cap (\vec\psi \times \mathbb{N}).
\]
Given arm meanings $R_{\mathsf{t}}, R_{\mathsf{f}} \in \Dom$ and the condition value
$d \in \Val$ produced by $c$, write $(R^d, I^d, X^d)$ for $(R_{\mathsf{t}}, I_{\mathsf{t}}, X_{\mathsf{t}})$
if $d \neq 0$ and $(R_{\mathsf{f}}, I_{\mathsf{f}}, X_{\mathsf{f}})$ if $d = 0$.
Just as Eq.~\eqref{eq:seq} updates wire values across two stages,
$\IfOp_O(R_{\mathsf{t}}, R_{\mathsf{f}}) \in \Dom$ updates them across three:
\begin{equation}
\label{eq:ifop}
\begin{aligned}
  &\IfOp_O(R_{\mathsf{t}}, R_{\mathsf{f}})((v, M), (w, M''')) \iff
    \exists d, u, M', w_{\mathsf{a}}, M'', w_{\psi}.\\
  &\qquad \den{\mathsf{pre}}_{X_{\mathsf{p}}}\bigl((v|_{I_{\mathsf{p}}}, M), (u, M')\bigr)
    \;\land\; d = u(c, 0)
    \;\land\; R^d\bigl((v_1|_{I^d}, M'), (w_{\mathsf{a}}, M'')\bigr)\\
  &\qquad \land\; \den{\mathsf{join}}_{X_{\psi}}\bigl((v_2|_{I_{\psi}}, M''), (w_{\psi}, M''')\bigr)
    \;\land\; w = (v_2 \rhd_{X_{\psi}} w_{\psi})\big|_O,
\end{aligned}
\end{equation}
where $v_1 = v|_{I_{\mathsf{if}}} \rhd_{X_{\mathsf{p}}} u$ and $v_2 = v_1 \rhd_{X^d} w_{\mathsf{a}}$.

Combining frame invariance (Lemma~\ref{lem:frame}) and context invariance
(Lemma~\ref{lem:ctx}) shows that both interface operators match Definition~\ref{def:math-den}
over arbitrary inputs.

\begin{theorem}[Sequence and conditional composition]
\label{thm:seq-if}
Using the schedules and port interfaces defined above:
\begin{enumerate}
  \item If $\own(S_1) \cap \own(S_2) = \emptyset$ and $\NoBack(S_1, S_2)$, then
    $\den{S_1 \cdot S_2}_O = \den{S_1}_{X_1} \seqc{O} \den{S_2}_{X_2}$.
  \item If the stages $\mathsf{pre}$, $S_{\mathsf{t}}$, $S_{\mathsf{f}}$, and $\mathsf{join}$
    of $S_{\mathsf{if}}$ have pairwise disjoint PE sets, no backward wires across stages, and
    no wires between $S_{\mathsf{t}}$ and $S_{\mathsf{f}}$, with
    $O \subseteq \own(S_{\mathsf{if}}) \times \mathbb{N}$, then
    $\den{S_{\mathsf{if}}}_O = \IfOp_O(\den{S_{\mathsf{t}}}_{X_{\mathsf{t}}},\, \den{S_{\mathsf{f}}}_{X_{\mathsf{f}}})$.
\end{enumerate}
\end{theorem}

\begin{proof}[Proof sketch]
\looseness=-1
For~(1), structural induction on $S_1$ shows that
$\mathcal{M}_{\mathcal{E}_G}\den{S_1 \cdot S_2} = \mathcal{M}_{\mathcal{E}_G}\den{S_1} ; \mathcal{M}_{\mathcal{E}_G}\den{S_2}$.
Lemmas~\ref{lem:frame} and~\ref{lem:ctx} then match the intermediate and final valuations on
$X_1$, $X_2$, and $O$ to Eq.~\eqref{eq:seq}.
For~(2), fixing the branch decision $d = u(c, 0)$ computed by $\mathsf{pre}$ reduces
$\mathcal{M}_{\mathcal{E}_G}\den{S_{\mathsf{if}}}$ from $v|_{I_{\mathsf{if}}}$ to
$\mathcal{M}_{\mathcal{E}_G}\den{\mathsf{pre} \cdot S^d \cdot \mathsf{join}}$, so applying~(1)
twice and collapsing the disjoint port-set patches gives Eq.~\eqref{eq:ifop} (full proof
in Appendix~\ref{app:semantics}).
\end{proof}

\subsection{Composition Law for Loops}
\label{sec:loop}

For loops, Section~\ref{sec:act-group}'s fixed point iterates the body's frame-level relation
$\mathcal{M}_{\mathcal{E}}\den{B}$, which exposes every internal port and control bit of $B$.
Replacing $B$ by an optimized body with different internal PEs therefore requires a loop operator
$\LoopOp_O(R)$ that depends only on a port-interface body relation $R \in \Dom$.
Because a loop re-executes $B$ on frames that still hold inner header phases and stale port values
from earlier iterations, proving that this operator matches the loop's denotation requires two
properties implied by $\WS$: inner loop headers always reset to phase~$0$, and stale internal
values are never mistakenly read before being overwritten.

\paragraph{Loop interface operator}
Consider a standalone loop $L = \Loop(\vec\phi, B, c, \vec{\mathit{lo}})\,;\nil$ satisfying
$\WS$, with boundary inputs $I_L = \bnd(L)$ and $I_B = \bnd(B)$.
The ports exported by $B$ to $O$ or to the loop's headers, condition, and exits are
\[
  X_B = \bigl(O \cup \{\src(q, r) \mid q \in \vec\phi \cup \{c\} \cup \vec{\mathit{lo}}\}\bigr)
    \cap (\own(B) \times \mathbb{N}).
\]
A body relation $R \in \Dom$ returns only exported values and memory $(w_B, M_B)$, whereas the
headers $\vec\phi$ must keep their phase bits $\omega$ across iterations.
To carry memory, wire values, and $\vec\phi$'s phases from one iteration to the next,
$\LoopOp_O(R)$ maintains an \emph{iteration frame}
$\delta = (v_\delta, M_\delta, \omega_\delta) \in \mathsf{Frame}$.
One iteration $\step_R(\delta, d, \delta')$ advances $\delta$ to $\delta'$ and records the
condition value $d \in \Val$ computed by $c$ ($d \neq 0$ continues, $d = 0$ exits): it runs $R$ on
$(v_\delta|_{I_B}, M_\delta)$, patches $w_B$ into $v_\delta$ on $X_B$, and steps $c$,
$\vec{\mathit{lo}}$, and $\vec\phi$ through intermediate frames
$\gamma_c, \gamma_{\mathsf{lo}} \in \mathsf{Frame}$:
\begin{equation}
\label{eq:step}
\begin{aligned}
  &\step_R(\delta, d, \delta') \iff \exists w_B, M_B, \gamma_c, \gamma_{\mathsf{lo}}.\;
    R\bigl((v_\delta|_{I_B}, M_\delta), (w_B, M_B)\bigr)\\
  &\quad \land\; \mathsf{atom}_{\mathcal{E}_G}(c)\bigl((v_\delta \rhd_{X_B} w_B, M_B, \omega_\delta), \gamma_c\bigr)
    \;\land\; d = v_{\gamma_c}(c, 0)\\
  &\quad \land\; \mathsf{group}_{\mathcal{E}_G}(\vec{\mathit{lo}})(\gamma_c, \gamma_{\mathsf{lo}})
    \;\land\; \mathsf{phi\_group}_{\mathcal{E}_G}(\vec\phi)(\gamma_{\mathsf{lo}}, \delta').
\end{aligned}
\end{equation}
Just as $\Phi$ in Section~\ref{sec:act-group} iterates a frame-level body step, the functional
$\mathcal{F}_R$ iterates $\step_R$ on iteration-frame relations $K$, stopping when $d = 0$ and
recursing via $K$ when $d \neq 0$.
Firing $\vec\phi$ on entry in phase~$0$, iterating to the least fixed point of $\mathcal{F}_R$, and projecting the exit frame onto $O$ and final memory defines
$\LoopOp_O(R) \in \Dom$:
\begin{align*}
  \mathcal{F}_R(K)(\delta, \delta_{\mathsf{f}}) &\iff
    \exists d, \delta'.\; \step_R(\delta, d, \delta')
    \land (\text{if } d = 0 \text{ then } \delta_{\mathsf{f}} = \delta' \text{ else } K(\delta', \delta_{\mathsf{f}})),\\
  \LoopOp_O(R)((v, M), (w, M')) &\iff \exists \delta_0, \delta_{\mathsf{f}}.\;
    \mathsf{phi\_group}_{\mathcal{E}_G}(\vec\phi)\bigl((v|_{I_L}, M, \omega_0), \delta_0\bigr)\\
  &\qquad\qquad \land\; \lfp(\mathcal{F}_R)(\delta_0, \delta_{\mathsf{f}})
    \;\land\; w = v_{\delta_{\mathsf{f}}}|_O \;\land\; M' = M_{\delta_{\mathsf{f}}}.
\end{align*}

\begin{lemma}[Finite-iteration unfolding]
\label{lem:rounds}
For $R \in \Dom$, $\lfp(\mathcal{F}_R) = \bigcup_{k \ge 0} \mathcal{F}_R^k(\emptyset)$ is
single-valued and relates $\delta_0$ to $\delta_{\mathsf{f}}$ iff there exists a finite chain
of iterations $\step_R(\delta_0, d_0, \delta_1), \dots, \step_R(\delta_n, d_n, \delta_{\mathsf{f}})$
($n \ge 0$) with $d_i \neq 0$ for all $i < n$ and $d_n = 0$.
\end{lemma}

\begin{proof}
\looseness=-1
By induction on $k \in \mathbb{N}$, $\mathcal{F}_R^k(\emptyset)$ relates $\delta_0$ to
$\delta_{\mathsf{f}}$ iff such a chain exists with $n < k$ (for $k = 0$,
$\mathcal{F}_R^0(\emptyset) = \emptyset$).
Taking the union over $k$ yields $\lfp(\mathcal{F}_R) = \bigcup_{k \ge 0} \mathcal{F}_R^k(\emptyset)$.
Because $R$ is single-valued and the transitions of $c$, $\vec{\mathit{lo}}$, and $\vec\phi$ are
deterministic, $\delta$ uniquely determines $(d, \delta')$ in $\step_R(\delta, d, \delta')$.
Induction on chain length therefore shows that $\delta_{\mathsf{f}}$ is unique.
\end{proof}

\paragraph{Control-state restoration}
Because a loop body $B$ may contain straight-line code, conditionals, and nested loops, the
next two lemmas are proved for an arbitrary well-formed subschedule $S$ (and later instantiated
with $S = B$).
For $U \subseteq \Id$ and $\gamma \in \mathsf{Frame}$, write $\Zeroed(U, \gamma)$ iff
$\omega_\gamma(p) = 0$ for all $p \in U$ (all control bits in $U$ are zeroed).

\begin{lemma}[Control-state restoration]
\label{lem:seed}
If $\WS(G, S, A, \pi)$, $\Zeroed(\own(S), \gamma)$, and
$\mathcal{M}_{\mathcal{E}_G}\den{S}(\gamma, \gamma')$,
then $\Zeroed(\own(S), \gamma')$.
\end{lemma}

\begin{proof}
By $\WS$, $S$ contains no \ins{Start} PE, so by Table~\ref{tab:pe-rules} only \ins{Philoop}
PEs ever modify $\omega$ (switching $0 \to 1$ on loop entry, staying at $1$ while the loop
continues, and resetting $1 \to 0$ on exit).
We proceed by structural induction on $S$.
The case $\nil$ is immediate.
For $p\,; S'$, $\WS$ ensures $p$ is not a \ins{Philoop}, so $\omega(p)$ stays $0$ and the induction
hypothesis on $S'$ concludes.
For a conditional, its condition, routers, and joins are not \ins{Philoop}s, the untaken arm does
not run (Lemma~\ref{lem:frame}), and the induction hypothesis restores $\Zeroed$ on the taken arm
and continuation.

\looseness=-1
For a loop $\Loop(\vec\phi', B', c', \vec{\mathit{lo}}')\,; S'$, firing $\vec\phi'$ on entry
sets $\omega = 1$ on $\vec\phi'$.
Write $T' = \mathcal{M}_{\mathcal{E}_G}\den{B'}$,
$\Phi = \smash[b]{\Phi_{\mathcal{E}_G, T', c', \vec{\mathit{lo}}', \vec\phi'}}$, and
$U = \own(B') \cup \{c'\} \cup \vec{\mathit{lo}}'$.
We show by induction on $n \in \mathbb{N}$ that whenever
$\Phi^n(\emptyset)(\gamma_0, \gamma_1)$ holds with $\omega_{\gamma_0} = 1$ on $\vec\phi'$ and
$\Zeroed(U, \gamma_0)$, we obtain $\Zeroed(\vec\phi' \cup U, \gamma_1)$.
The base case $n = 0$ is vacuous.
For $n + 1$, running $B'$ restores $\Zeroed(\own(B'), \cdot)$ by the structural induction
hypothesis on $B'$ without altering $\omega$ outside $\own(B')$ (Lemma~\ref{lem:frame}), while
$c'$ and $\vec{\mathit{lo}}'$ leave $\omega$ unchanged.
Let $d$ be the condition value computed by $c'$.
If $d = 0$, firing $\vec\phi'$ resets $\omega = 0$ on $\vec\phi'$ (Table~\ref{tab:pe-rules}),
giving $\Zeroed(\vec\phi' \cup U, \gamma_1)$.
If $d \neq 0$, $\vec\phi'$ stays at $\omega = 1$ and the induction hypothesis on $n$ concludes.
Taking the union over $n$ covers $\mathsf{loop\_sem}$, and the structural induction hypothesis on
$S'$ completes the proof.
\end{proof}

\paragraph{Stale-value invariance}
To show that stale internal values are never mistakenly read before being overwritten, we
combine the available data PEs $A$ and bank permission holders
$\mathrm{img}(\pi) = \{\pi(b) \mid \pi(b) \text{ is defined}\}$ from $\WS(G, S, A, \pi)$
(Section~\ref{sec:ws}) into one fresh-output set $V \subseteq \Id$, and define the freshness
predicate $\Frontier(S, V)$ recursively on $S$:
\begin{itemize}
  \item $\Frontier(\nil, V)$ always holds, and
    $\Frontier(p\,; S', V)$ holds if every input of $p$ comes from $V$ and
    $\Frontier(S', V \cup \{p\})$.
  \item For $\If(c', \vec{\mathit{st}}', \vec{\mathit{rv}}', S_{\mathsf{t}}', S_{\mathsf{f}}', \vec\psi')\,; S'$,
    $c'$ reads from $V$, routers $\vec{\mathit{st}}', \vec{\mathit{rv}}'$ read from $V \cup \{c'\}$,
    $\Frontier(S_{\mathsf{t}}', \vec{\mathit{st}}')$ and
    $\Frontier(S_{\mathsf{f}}', \vec{\mathit{rv}}')$ hold, each join in $\vec\psi'$ reads ports
    $(0, 1, 2)$ from
    $(\vec{\mathit{st}}' \cup \vis(S_{\mathsf{t}}'),\, \vec{\mathit{rv}}' \cup \vis(S_{\mathsf{f}}'),\, \{c'\})$,
    and $\Frontier(S', V \cup \{c'\} \cup \vec\psi')$ holds.
  \item For $\Loop(\vec\phi', B', c', \vec{\mathit{lo}}')\,; S'$,
    headers $\vec\phi'$ read ports $(0, 1, 2)$ from
    $(V,\, \vec\phi' \cup \vis(B'),\, \{c'\})$, $\Frontier(B', \vec\phi')$ holds,
    $c'$ reads from $\vec\phi' \cup \vis(B')$,
    $\vec{\mathit{lo}}'$ reads from $\vec\phi' \cup \vis(B') \cup \{c'\}$,
    and $\Frontier(S', V \cup \vec{\mathit{lo}}')$ holds.
\end{itemize}
By structural induction on $S$, $\WS(G, S, A, \pi)$ implies
$\Frontier(S, A \cup \mathrm{img}(\pi))$.
Say two frames \emph{agree on a PE set $W$} if they agree on $v(p, j)$ for all $p \in W$ and $j$.

\begin{lemma}[Stale-value invariance]
\label{lem:frontier}
Assume $\WS(G, S, A, \pi)$ and $\Frontier(S, V)$ with $V \cap \own(S) = \emptyset$.
Let $\gamma_1, \gamma_2$ have the same memory, satisfy $\Zeroed(\own(S), \gamma_i)$,
and agree on $V$.
If $\mathcal{M}_{\mathcal{E}_G}\den{S}(\gamma_1, \gamma_1')$,
then $\mathcal{M}_{\mathcal{E}_G}\den{S}(\gamma_2, \gamma_2')$ for some $\gamma_2'$ with the same
memory, $\Zeroed(\own(S), \gamma_i')$, and agreement on $V \cup \vis(S)$ (and symmetrically).
\end{lemma}

\begin{proof}
We proceed by structural induction on $S$.
The case $\nil$ is immediate.
For $p\,; S'$, $p$ reads only from $V$ and has $\omega(p) = 0$ in both frames by $\Zeroed$, so
$p$ fires identically (Table~\ref{tab:pe-rules}) and the induction hypothesis on $S'$ with
$V \cup \{p\}$ concludes.
For a conditional, both runs compute the same decision $d$ and take the same arm.
Joins read only from $c'$ and the taken router or arm, while the untaken arm is excluded from
$\vis(S)$, so its stale values are unobservable.
Applying the induction hypothesis to the taken arm and then to the continuation concludes.

\looseness=-1
For a loop $\Loop(\vec\phi', B', c', \vec{\mathit{lo}}')\,; S'$, firing $\vec\phi'$ on entry
reads only port~$0$ from $V$ (with $\omega = 0$), advancing to $\omega = 1$ with agreement on
$V \cup \vec\phi'$.
With $\Phi$ and $U$ as in Lemma~\ref{lem:seed}, we show by induction on $n \in \mathbb{N}$
that whenever $\Phi^n(\emptyset)(\gamma_{1,0}, \gamma_{1,1})$ holds from frames with equal memory,
$\omega = 1$ on $\vec\phi'$, $\Zeroed(U, \cdot)$, and agreement on $V \cup \vec\phi'$, then
$\Phi^n(\emptyset)(\gamma_{2,0}, \gamma_{2,1})$ holds for some $\gamma_{2,1}$ with equal memory,
$\Zeroed(\vec\phi' \cup U, \cdot)$, and agreement on $V \cup \vec{\mathit{lo}}'$.
The base case $n = 0$ is vacuous.
For $n + 1$, the structural induction hypothesis on $B'$ (with fresh set $\vec\phi'$) yields equal
memory and agreement on $\vec\phi' \cup \vis(B')$ while leaving $V$ and $\omega$ outside
$\own(B')$ unchanged (Lemma~\ref{lem:frame}, since $V \cap \own(B') = \emptyset$), and
Lemma~\ref{lem:seed} restores $\Zeroed(\own(B'), \cdot)$.
Thus $c'$ and $\vec{\mathit{lo}}'$ read matching inputs and compute the same decision $d$, and
$\vec\phi'$ reads matching back-edge snapshots from $\vec\phi' \cup \vis(B')$ and condition $d$
from $c'$.
If $d = 0$, firing $\vec\phi'$ resets $\omega = 0$ on $\vec\phi'$ (Table~\ref{tab:pe-rules}),
leaving $\vec\phi' \cup U$ zeroed with agreement on $V \cup \vec{\mathit{lo}}'$.
If $d \neq 0$, $\vec\phi'$ stays at $\omega = 1$ with agreement on $V \cup \vec\phi'$, and the
induction hypothesis on $n$ concludes.
Taking the union over $n$ covers $\mathsf{loop\_sem}$, and the structural induction hypothesis on
$S'$ completes the proof.
\end{proof}

Lemmas~\ref{lem:ctx}, \ref{lem:rounds}, \ref{lem:seed}, and~\ref{lem:frontier} together yield
the port-interface composition law for loops.

\begin{theorem}[Loop composition]
\label{thm:loop}
If $\WS(G, L, A, \pi)$ holds and every port $(p, j) \in O$ satisfies
$p \notin \own(B)$ or $p \in \vis(B)$, then
\[
  \den{L}_O = \LoopOp_O\bigl(\den{B}_{X_B}\bigr).
\]
In particular, writing $L(B')$ for $L$ with its body replaced by a second body $B'$ that
satisfies the same well-formedness conditions, shares $(I_B, X_B)$ and $I_L$, and satisfies
$\den{B}_{X_B} = \den{B'}_{X_B}$, we have $\den{L}_O = \den{L(B')}_O$ even when
$\own(B') \neq \own(B)$.
\end{theorem}

\begin{proof}
We relate a concrete execution of $L$ under $\mathcal{M}_{\mathcal{E}_G}\den{L}$ from
$\start_L(v, M)$ to an execution of $\LoopOp_O(\den{B}_{X_B})$, which invokes $B$ from
$\start_B(v_\delta|_{I_B}, M_\delta)$ on each iteration.

\emph{Step~1.}
Define $\mathcal{R}(\gamma, \delta)$ iff $\gamma$ and $\delta$ have equal memory,
$\Zeroed(\own(B), \gamma)$ holds, both frames have $\omega = 1$ on $\vec\phi$ and agree on
$\omega$ over $\{c\} \cup \vec{\mathit{lo}}$, and they agree on every port $(p, j)$ with
$p \notin \own(B)$.
Both runs start by firing $\mathsf{phi\_group}_{\mathcal{E}_G}(\vec\phi)$ on
$\start_L(v, M)$, which sets $\omega = 1$ on $\vec\phi$ and leaves $\own(B)$ untouched
(Lemma~\ref{lem:frame}), so $\mathcal{R}$ holds initially.

\emph{Step~2.}
Assume $\mathcal{R}(\gamma, \delta)$, and let $\gamma_{\mathsf{cl}}$ be the auxiliary frame
that agrees with $\delta$ outside $\own(B)$, leaves $v$ undefined on $\own(B)$, and sets
$\omega = 0$ on $\own(B)$.
Because $\vec\phi$ is disjoint from $\own(B)$, $\gamma$ and $\gamma_{\mathsf{cl}}$ agree on
$\vec\phi$ and both satisfy $\Zeroed(\own(B), \cdot)$.
Since $\WS$ gives $\Frontier(B, \vec\phi)$, Lemma~\ref{lem:frontier} matches running $B$ from
$\gamma$ and from $\gamma_{\mathsf{cl}}$ on memory and $\vis(B)$ while restoring
$\Zeroed(\own(B), \cdot)$.
Next, $\gamma_{\mathsf{cl}}$ and $\start_B(v_\delta|_{I_B}, M_\delta)$ both have undefined
valuations and $\omega = 0$ on $\own(B)$ and agree on $I_B$, so Lemma~\ref{lem:ctx} matches
running $B$ from $\gamma_{\mathsf{cl}}$ and from $\start_B(v_\delta|_{I_B}, M_\delta)$ on all of
$\own(B)$.
Combining the two steps shows that the post-body frame $\gamma_B$ and the patched frame
$(v_\delta \rhd_{X_B} w_B, M_B, \omega_\delta)$ have equal memory, agree on all ports outside
$\own(B)$ (Lemma~\ref{lem:frame}), and agree on every port $(p, j) \in X_B$ with
$p \in \vis(B)$.
Since $\WS$ restricts every body-sourced input of $c$, $\vec{\mathit{lo}}$, and port~$1$ of
$\vec\phi$ to $\vis(B)$, and every such wire lies in $X_B$, Lemma~\ref{lem:ctx} equates the
transitions of $c$ and $\vec{\mathit{lo}}$ on both sides and produces the same decision $d$.
Firing $\mathsf{phi\_group}_{\mathcal{E}_G}(\vec\phi)$ then reads matching back-edge and condition
inputs, preserving $\mathcal{R}(\gamma', \delta')$ when $d \neq 0$, or reaching exit frames
agreeing on $O$ when $d = 0$ (since every port in $O$ lies either outside $\own(B)$ or in
$X_B \cap (\vis(B) \times \mathbb{N})$).

\emph{Step~3.}
Setting $T = \mathcal{M}_{\mathcal{E}_G}\den{B}$,
$\Phi = \smash[b]{\Phi_{\mathcal{E}_G, T, c, \vec{\mathit{lo}}, \vec\phi}}$,
and $R = \den{B}_{X_B}$, induction on $n \in \mathbb{N}$ via Step~2 matches
$\Phi^n(\emptyset)(\gamma, \gamma_{\mathsf{f}})$ with
$\mathcal{F}_R^n(\emptyset)(\delta, \delta_{\mathsf{f}})$ in both directions, ending with
matching outputs on $O$ and equal final memory.
Taking the union over $n$ (Lemma~\ref{lem:rounds}) yields
$\den{L}_O = \LoopOp_O(\den{B}_{X_B})$.
Body replacement follows because $\LoopOp_O$ depends on the body only through
$(I_B, X_B)$ and $\den{B}_{X_B}$.
\end{proof}

\subsection{Continuity and Algebraic Laws}
\label{sec:algebra}

\looseness=-1
The port-interface operators of Sections~\ref{sec:comp} and~\ref{sec:loop} are
Scott-continuous and satisfy standard algebraic and congruence laws, justifying local subcircuit
substitution in any enclosing context.

\begin{theorem}[Scott continuity]
\label{thm:cont}
The operations $\seqc{O}$, $\IfOp_O$,
and $\LoopOp_O$ preserve single-valuedness and are Scott-continuous in each argument on $\Dom$.
\end{theorem}

\begin{proof}
Single-valuedness follows from the determinism of intermediate values and, for $\LoopOp_O$,
from Lemma~\ref{lem:rounds}.
All three operators are monotone because their arguments occur only positively.
For directed unions, fix all arguments except one and let that argument range over a directed
family $\{R_i\}$ (whose least upper bound is $\bigcup_i R_i$ by Proposition~\ref{thm:dcpo}).
Any input-output pair in $\seqc{O}$ or $\IfOp_O$ applied to $\bigcup_i R_i$ invokes the union
once, so it already belongs to the result for some $R_i$.
Any input-output pair in $\LoopOp_O(\bigcup_i R_i)$ arises from a finite iteration chain
(Lemma~\ref{lem:rounds}) using finitely many $R_i$, which by directedness all lie below some $R_u$,
so it already lies in $\LoopOp_O(R_u)$.
\end{proof}

To restrict a region's observable outputs to $X \subseteq \Port$, define the \emph{hiding}
operator $\hide_X$ on $\Dom$ by
\[
  \hide_X(R)((v, M), (w, M')) \iff \exists u.\; R((v, M), (u, M')) \land w = u|_X.
\]

\begin{theorem}[Sequencing, hiding, and congruence laws]
\label{thm:laws}
Let $R, R', R_1, R_2, R_3 \in \Dom$.
\begin{enumerate}
  \item \emph{Associativity.} For three pairwise disjoint schedules $S_1, S_2, S_3$ with no
    backward wires (and more generally for any compatible port interfaces),
    $(R_1 \seqc{O_{12}} R_2) \seqc{O} R_3 = R_1 \seqc{O} (R_2 \seqc{O_{23}} R_3)$, where
    $O_{12} \mathrel{=} (O \cup \bnd(S_3)) \cap (\own(S_1 \cdot S_2) \times \mathbb{N})$ and
    $O_{23} \mathrel{=} O \cap (\own(S_2 \cdot S_3) \times \mathbb{N})$ are the ports exported by $S_1 \cdot S_2$ and $S_2 \cdot S_3$.
  \item \emph{Units.} For every schedule $S$ and output set $O$ with
    $X = O \cap (\own(S) \times \mathbb{N})$,
    $\den{\nil}_{\emptyset} \seqc{O} \den{S}_{X} = \den{S}_O = \den{S}_{X} \seqc{O} \den{\nil}_{\emptyset}$.
  \item \emph{Hiding.} For every schedule $S$ and port sets
    $X, Y, O, O' \subseteq \Port$ with $O \subseteq O'$,
    $\hide_{\Port}(R) = R$, $\hide_X(\hide_Y(R)) = \hide_{X \cap Y}(R)$,
    and $\hide_O(\den{S}_{O'}) = \den{S}_O$.
  \item \emph{Monotonicity and congruence.} For every context $\mathcal{C}$ built from
    $\hide$, $\seqc{O}$, $\IfOp_O$, and $\LoopOp_O$,
    $R \subseteq R' \implies \mathcal{C}[R] \subseteq \mathcal{C}[R']$,
    and hence $R = R' \implies \mathcal{C}[R] = \mathcal{C}[R']$.
\end{enumerate}
\end{theorem}

\begin{proof}
(1)~Writing $I = \bnd(S_1 \cdot S_2 \cdot S_3)$, $I_{12} = \bnd(S_1 \cdot S_2)$, and
$I_{23} = \bnd(S_2 \cdot S_3)$, the nested restrictions $v|_{I_{12}}|_{I_1} = v|_{I_1}$
and $(v|_I \rhd_{X_1} w_1)|_{I_{23}}|_{I_2} = (v|_{I_{12}} \rhd_{X_1} w_1)|_{I_2}$ feed $R_1$
and $R_2$ identical inputs on both sides.
Because each patch $\rhd_{X_k}$ updates only ports in $X_k$, the inputs passed to $R_3$
and the outputs on $O$ agree pointwise.
(2)~Take $S_1 = \nil$ in Theorem~\ref{thm:seq-if}(1) with $\nil \cdot S = S$ for the left
unit, and take $S_2 = \nil$ with $S \cdot \nil = S$ and $\bnd(\nil) = \emptyset$ for the
right unit.
(3)~Immediate from the definition of $\hide$ and the restriction identity
$(u|_Y)|_X = u|_{X \cap Y}$.
(4)~By structural induction on $\mathcal{C}$, since $\seqc{O}$, $\IfOp_O$, and
$\LoopOp_O$ are monotone in each argument (Theorem~\ref{thm:cont}) and $\hide_X$ is monotone
by definition. Equality follows by antisymmetry.
\end{proof}

\section{Serial Adequacy}
\label{sec:adequacy}
\label{sec:serial-adequacy}

Section~\ref{sec:semantics} replaced bounded FIFO queues with a queue-free port valuation and
a header-group snapshot rule.
We now prove that this denotation agrees with the bounded-buffer serial machine of
Section~\ref{sec:schedules} on every closed program satisfying $\InitOk(P, \kappa)$ with
$\kappa \ge 2$: both terminate on the same inputs with identical outputs and final memory
(Theorem~\ref{thm:serial}).

\looseness=-1
In a serial configuration $C$,
write $\rval_C(p, j) = \last(D_H(p, j))$ for the latest value emitted on port $(p, j)$,
and $\fe(C)$ for the set of PEs that have \emph{fired and emitted} at least one non-$\bot$
value.
To track lockstep execution over a PE set $U \subseteq \Id$, we require the machine configuration
$C$ and activation frame $\gamma$ to match on memory, PE states in $U$, and latest emitted values
on all active wires touching $U$.

\begin{definition}[Agreement between machine and frame]
\label{def:agree}
For $U \subseteq \Id$, configuration $C$, and frame $\gamma$, the relation
$\AG(C, U, \gamma)$ holds if:
\begin{enumerate}
  \item \emph{Memory.} $C$ and $\gamma$ have the same memory.
  \item \emph{PE state.} Every non-\ins{Start} PE $p \in U$ has the same instruction, arities,
    and immediate operand in $C$ as in $G$, and its loop phase $\lambda$ equals $\omega_\gamma(p)$
    whenever $p$ is a \ins{Philoop}.
  \item \emph{Inputs to $U$.} $v_\gamma(s, j) = \rval_C(s, j)$ for every wire
    $((s, j), (q, r))$ feeding $q \in U$ from an emitted source $s \in \fe(C)$.
  \item \emph{Outputs of $U$.} $v_\gamma(p, j) = \rval_C(p, j)$ for every emitted PE
    $p \in U \cap \fe(C)$ and output port $j$.
\end{enumerate}
\end{definition}

Because $\AG(C, U, \gamma)$ equates $v_\gamma$ with latest emitted values $\rval_C$, whereas
the serial machine consumes from FIFO queue heads, we first characterize the head of every consumed
queue.

\begin{lemma}[Queue-head correspondence]
\label{lem:heads}
Along every reachable serial execution of a program $P$ satisfying $\InitOk(P, \kappa)$:
\begin{enumerate}
  \item When the serial schedule selects a PE $q$ in configuration $C$ and $q$ consumes port~$r$ with
    $\src(q, r) = (s, j)$, and either $q$ lies outside a header group or $q \in \vec\phi$ with
    $s \notin \vec\phi$, we have $s \in \fe(C)$, the queue at $(q, r)$ holds a singleton $[x]$,
    and $x = \rval_C(s, j)$.
  \item Suppose the serial schedule selects a header group $\vec\phi$ in configuration $C_0$,
    and the queue on a peer back edge from $(\phi_a, 0)$ to $(\phi_b, 1)$ ($\phi_a, \phi_b \in \vec\phi$) holds $[x]$ with
    $x = \rval_{C_0}(\phi_a, 0)$.
    Then the head of this queue remains $x$ until $\phi_b$ fires.
\end{enumerate}
Consequently, under $\kappa \ge 2$, every PE selected by the serial schedule is enabled to fire.
\end{lemma}

\begin{proof}
\looseness=-1
\emph{Step~1.} Structural induction along serial execution under $\WS$ proves two occupancy
invariants: every completed conditional or loop empties its internal queues, and outside an active
header group every wire holds at most one unread token.
By $\WS$, each straight-line PE fires once per region activation, and region closure routes all
cross-region wires through $\vec\psi$ or $\vec{\mathit{lo}}$.
In a conditional, $\vec{\mathit{st}}$ and $\vec{\mathit{rv}}$ send $\bot$ to the untaken arm, the
taken arm drains by induction, and $\vec\psi$ consumes the remaining branch and condition tokens.
In a loop, each iteration drains the body by induction, after which $\vec{\mathit{lo}}$ and
phase-$1$ headers $\vec\phi$ consume all body, back-edge, and condition tokens.
Continuing iterations ($d \neq 0$) leave one token on each outgoing wire of $\vec\phi$ for the next
iteration (as on $(\phi_a, 0) \to (\phi_b, 1)$ in Figure~\ref{fig:overview}(a)), whereas loop exit
($d = 0$) emits $\bot$ and empties every loop-internal queue.

\emph{Step~2.} For~(1), $\WS$ ensures that $s$ already fired in the current activation (or
produced the feedback or condition token before $\vec\phi$ began firing), so $s \in \fe(C)$ pushed
one token onto $((s, j), (q, r))$ and does not fire again before $q$ pops it.
By Step~1, no older token remains, so the buffer at $(q, r)$ is a singleton $d_{q,r} = [x]$.
Writing $h^{\mathsf{in}}_{q,r}, h^{\mathsf{out}}_{q,r}$ for its ghost histories, Eq.~\eqref{eq:fifo}
and Eq.~\eqref{eq:hist} give $D_H(s, j) = h^{\mathsf{in}}_{q,r} = h^{\mathsf{out}}_{q,r} \cdot [x]$,
hence $x = \last(D_H(s, j)) = \rval_C(s, j)$.

\emph{Step~3.} For~(2), take any prefix of $m \le |\vec\phi|$ firings from $C_0$ to $C_m$
before $\phi_b$ fires (as on $\phi_a \to (\phi_b, 1)$ in Figure~\ref{fig:overview}(a)).
Because $\vec\phi$ has no duplicates, $\phi_b$ has not popped port~$1$, so
its port-$1$ histories in $C_m$ and $C_0$ satisfy $h^{\mathsf{out}}_{C_m} = h^{\mathsf{out}}_{C_0}$.
Meanwhile, $\phi_a$ has fired at most once, appending $t \in \{\varepsilon, [y]\}$ to
$D_H(\phi_a, 0)$ without stalling (since $d_{C_0} = [x]$ has length~$1$ and $\kappa \ge 2$).
Writing $d_{C_m}$ for the queue at $(\phi_b, 1)$ in $C_m$ and applying Eq.~\eqref{eq:fifo} and
Eq.~\eqref{eq:hist} at $C_0$ and $C_m$ gives
\[
  h^{\mathsf{out}}_{C_0} \cdot d_{C_m}
  = h^{\mathsf{out}}_{C_m} \cdot d_{C_m}
  = h^{\mathsf{in}}_{C_m}
  = h^{\mathsf{in}}_{C_0} \cdot t
  = h^{\mathsf{out}}_{C_0} \cdot [x] \cdot t.
\]
Canceling $h^{\mathsf{out}}_{C_0}$ gives $d_{C_m} = [x] \cdot t$, so $\phi_b$ pops
$x = \rval_{C_0}(\phi_a, 0)$, matching $\mathsf{phi\_group}_{\mathcal{E}_G}(\vec\phi)$.
\end{proof}

To relate a subschedule $S'$ to serial execution inside nested branches and loops, we track
the execution slice that completes its current continuation-stack frame $F$
(Section~\ref{sec:schedules}).
Call $F$ \emph{finished} in a configuration when $F$ is the active top stack frame and its remaining schedule has reached $\nil$ (and,
for a loop frame, loop exit has been taken).
Write $\Seg_F(C, C')$ for a \emph{first-return segment} of $F$: a serial run $C \tser^* C'$ such
that $F$ is finished at $C'$ and remains unfinished at every strictly earlier configuration
(possibly pushing and popping nested child frames in between).

\begin{theorem}[Serial computational adequacy]
\label{thm:serial}
Let $P = (G, p_0, S)$ satisfy $\InitOk(P, \kappa)$.
Suppose $C$ is a reachable serial configuration whose active stack frame $F$ has remaining
schedule $S'$, with $\own(S') \subseteq U$ and $\AG(C, U, \gamma)$ for $U \subseteq \Id$ and
frame $\gamma$.
\begin{enumerate}
  \item If $\mathcal{M}_{\mathcal{E}_G}\den{S'}(\gamma, \gamma')$, then $\Seg_F(C, C')$ holds
    for some $C'$ with $\AG(C', U, \gamma')$.
  \item Conversely, if $\Seg_F(C, C')$ holds, then
    $\mathcal{M}_{\mathcal{E}_G}\den{S'}(\gamma, \gamma')$ for some $\gamma'$ with
    $\AG(C', U, \gamma')$.
  \item In particular, for valid output ports $O \subseteq (\{p_0\} \cup \vis(S)) \times \mathbb{N}$,
    writing $\out(p_0) \mathrel{=} \{(p_0, 0) \mapsto \mathsf{imm}(p_0)\}$ for the valuation emitted by $p_0$,
    $\gamma_{\mathsf{start}}(P) = (\out(p_0), M_0, \omega_0)$ for the uncropped bootstrap frame, and
    $\den{P}_O = \{(v_{\gamma'}|_O, M_{\gamma'}) \mid (\gamma_{\mathsf{start}}(P), \gamma') \in \mathcal{M}_{\mathcal{E}_G}\den{S}\}$,
    denotational evaluation coincides with terminating serial execution:
  \[
    (w, M') \in \den{P}_O \iff P \Dser^O (w, M').
  \]
\end{enumerate}
\end{theorem}

\begin{proof}[Proof sketch]
\emph{Step~1.} Single steps and header groups preserve $\AG(\cdot, U, \cdot)$.
For a scheduled PE $q \in U$ outside a header group, Lemma~\ref{lem:heads}(1) ensures every
consumed port holds a singleton matching $v_\gamma$, and Step~1 of Lemma~\ref{lem:heads} keeps
every outgoing queue empty (ready under $\kappa \ge 2$).
Thus $q$ fires in lockstep with $\mathsf{atom}_{\mathcal{E}_G}(q)$ (Table~\ref{tab:pe-rules}) and
preserves $\AG$.
For a header group $\vec\phi \subseteq U$, phase~$0$ reduces to single steps, while in phase~$1$
Lemma~\ref{lem:heads}(2) keeps each peer back-edge head fixed at the pre-group snapshot in
$\gamma_0$ (with room under $\kappa \ge 2$), matching
$\mathsf{phi\_group}_{\mathcal{E}_G}(\vec\phi)$ and preserving $\AG$.

\emph{Step~2.} Part~(1) follows by structural induction on $S'$.
Step~1 handles straight-line PEs, branch prefixes and joins, and header groups.
Loops follow by induction on $n$ for $\Phi^n(\emptyset)$, taking the union over $n$ for
$\mathsf{loop\_sem}$.

\emph{Step~3.} Part~(2) follows by strong induction on the length $N$ of $\Seg_F(C, C')$ over
schedules and active loop iterations simultaneously.
Determinism of $\tser$ and Step~1 match control prefixes and header groups.
Whenever a run pushes a child frame $F_c$ for a branch arm or loop body, $F_c$ must finish and pop
before $F$ can finish, cutting out a strictly shorter child segment ($N_1 < N$) for the induction
hypothesis, and continuing loop iterations fold back via
$\mathsf{loop\_sem} = \Phi(\mathsf{loop\_sem})$.

\emph{Step~4.} For~(3), firing the bootstrap PE $p_0$ once reaches a configuration
$C_{\mathsf{init}}$ whose sole stack frame $F_{\mathsf{root}}$ holds $S$, satisfying
$\AG(C_{\mathsf{init}}, \own(S), \gamma_{\mathsf{start}}(P))$.
Reaching $\Done$ coincides with executing $\Seg_{F_{\mathsf{root}}}(C_{\mathsf{init}}, C_1)$, so
parts~(1) and~(2) equate $\mathcal{M}_{\mathcal{E}_G}\den{S}$ with serial termination under
$\AG(C_1, \own(S), \gamma')$.
Since $\vis(S)$ excludes untaken branch arms, every PE in $\vis(S)$ emits a non-$\bot$ value before
$F_{\mathsf{root}}$ finishes ($\vis(S) \subseteq \fe(C_1)$), so clauses~(1) and~(4) of
Definition~\ref{def:agree} (together with Lemma~\ref{lem:frame} on $p_0 \notin \own(S)$)
equate final memory and all outputs on $O$ (full proof in
Appendix~\ref{app:adequacy}).
\end{proof}

By Theorem~\ref{thm:serial}(3), whenever two closed programs satisfy $\InitOk(P, \kappa)$ and
share the same queue-free denotation $\den{S}_O$, they have identical termination, exported
outputs, and final memory on the bounded-buffer serial machine.
Section~\ref{sec:expressiveness} next establishes the generality of this foundation by proving an
exact expressiveness theorem for unscheduled resetting circuits, before Section~\ref{sec:compiler}
applies it to compiler verification.

\section{Expressiveness of Structured Schedules}
\label{sec:expressiveness}

Sections~\ref{sec:semantics} and~\ref{sec:adequacy} assume a circuit comes with a
structured schedule $S$ satisfying $\WS$.
To show that our semantics covers general resetting dynamic dataflow hardware rather than only
compiler outputs, we prove an exact expressiveness theorem: any normally wired, cleanly resetting
circuit admits a structured schedule covering it \emph{if and only if} its wiring avoids
three local controller-wiring obstructions (Theorem~\ref{thm:cover-iff}).
We first recover a schedule from queue token conservation under four static wiring conditions
(Section~\ref{sec:normalization}), and then show that finite FIFO capacity automatically rules out
cyclic loop dependencies, reducing those conditions to the three local obstructions
(Section~\ref{sec:cover-iff}).

\subsection{Unscheduled Dataflow Graphs and Uniform Clean Reset}
\label{sec:raw-net}

Because schedule recovery depends only on control structure, we treat all non-control PEs
other than the start PE $p_0$ (including memory PEs) as \emph{ordinary PEs}, keeping all
their data and permission wires in the graph while setting aside Section~\ref{sec:ws}'s per-bank
permission-chain check.
An \emph{unscheduled dataflow graph} is a tuple
$N = (\mathcal{V}, p_0, \mathsf{role}, E, \mathcal{K})$:
\begin{itemize}
  \item $\mathcal{V} \subseteq \Id$ is a finite set of PEs with a unique start PE
    $p_0 \in \mathcal{V}$.
  \item $\mathcal{K} \subseteq \mathcal{V}$ is the set of \emph{controllers} (PEs
    driving control-gate selector ports).
  \item $\mathsf{role}$ gives each PE's kind ($p_0$, ordinary PE, or one of the five
    control gates in Table~\ref{tab:pe-rules}) and assigns each control gate to its controller
    $c \in \mathcal{K}$.
  \item $E$ is the set of directed port-to-port wires $((s, j), (q, r))$.
\end{itemize}

\paragraph{Uniform clean reset}
Starting from an empty initial state $G_0$ (Section~\ref{sec:ws}), a schedule-free run
$G_0 \xrightarrow{w}^* G_{\mathsf{f}}$ (Section~\ref{sec:pes}) is a \emph{clean reset} if $p_0$
fires once, every queue in $G_{\mathsf{f}}$ is empty again, and every \ins{Philoop} returns to
$\lambda = 0$~\cite{Gobieski22,Ariadne26,LinEtAl2026}.
Because $N$ records only wiring and gate roles (omitting concrete compute functions, initial
memory, and queue capacities), we call a machine $G_0$ an \emph{instance} of $N$ if it has the
same vertices, roles, and wires as $N$.
A \emph{control profile} $\chi$ assigns each loop controller $c \in \mathcal{K}$ (driving at least one \ins{Philoop}) a
sequence of positive iteration counts $\chi(c) : \mathbb{N} \to \mathbb{N}_{>0}$ (emitting
$k - 1$ nonzero continue signals followed by a $0$ exit for count $k$) and each remaining (branch) controller $c \in \mathcal{K}$ a sequence of decisions $\chi(c) : \mathbb{N} \to \{0, 1\}$.
Graph $N$ satisfies \emph{uniform clean reset}, written $\mathsf{UniformReset}(N)$, if there exists
a fixed FIFO capacity bound $\kappa_{\max} \in \mathbb{N}$ such that, for every control
profile $\chi$, some empty initial instance $G_0$ of $N$ with queue capacities at most
$\kappa_{\max}$ admits a clean-reset run whose controller outputs match $\chi$.

\begin{remark}[Independent versus coupled control flow]
\label{rem:coupled-loops}
Because $\mathsf{UniformReset}(N)$ quantifies over independent control profiles $\chi$, it
excludes circuits where two loops with separate controllers exchange tokens on every iteration and
rely on an arithmetic invariant (such as $i < n$ paired with $j < 2n$ at step~$2$) to keep trip
counts equal within capacity $\kappa_{\max}$.
Merging such lockstep loops under a single controller is treated as an obligation of the
programmer or a source-level pass, while relational predicate analysis across separate controllers
is outside the scope of graph-level schedule recovery.
\end{remark}

\paragraph{Covering schedules and static preconditions}
Our goal is to recover a structured schedule $S$ that \emph{covers} $N$, written
$\mathsf{Cover}(N, S)$: $S$ visits each PE in $\mathcal{V} \setminus \{p_0\}$ once, obeys
Section~\ref{sec:ws}'s available-producer and region-closure rules from $A = \{p_0\}$
(for data and selector wires, omitting Section~\ref{sec:ws}'s per-bank memory permission
chains), and has each controller feed only selector ports of gates assigned to it by $\mathsf{role}$.
To recover such a schedule from $\mathsf{UniformReset}(N)$ in Section~\ref{sec:normalization}, we
first assume four static wiring preconditions, grouped into $\mathsf{ValidWire}(N)$
(Section~\ref{sec:cover-iff} then discharges condition~(4)'s loop part automatically using finite
FIFO capacity $\kappa_{\max}$):
\begin{enumerate}
  \item \emph{Well-formed wiring} ($\mathsf{WFNet}(N)$). PE identifiers are distinct and every
    input port has at most one incoming wire. Every controller $c \in \mathcal{K}$ is an ordinary
    PE wired to the selector ports of all gates it drives, drives either loop gates
    (including at least one \ins{Philoop} whenever it drives a \ins{Loopout}) or branch gates, and
    never mixes both.
  \item \emph{Connectivity} ($\mathsf{Conn}(N)$). Every PE in $\mathcal{V}$ is reachable from
    $p_0$ along wires in $E$.
  \item \emph{Selector-only controllers} ($\mathsf{SelOnly}(N)$). Every outgoing wire from
    $c \in \mathcal{K}$ targets only the selector port of a gate driven by $c$.
  \item \emph{Acyclic control skeleton} ($\mathsf{SkelAcyc}(N)$). No controller depends
    cyclically on itself across surrounding wires, which would prevent ordering control constructs
    into a schedule $S$.
\end{enumerate}
While conditions~(1)--(3) check individual vertices and wires, condition~(4) packs each
controller $c \in \mathcal{K}$ together with its control gates into a single macro node on
$\mathcal{I}(N)$ (the set of ordinary PEs).
Following Section~\ref{sec:ws}'s control boundaries, a non-controller ordinary PE enters and
exports at itself, a branch $c$ enters at $c$ or port~$0$ of its \ins{Steer}/\ins{Steerrev} gates
and exports at $c$ or its \ins{Phibranch} gates, and a loop $c$ enters at port~$0$ of its
\ins{Philoop} gates and exports at its \ins{Loopout} gates.
The \emph{macro graph} $(\mathcal{I}(N), \to_{\mathsf{mac}})$ adds $u \to_{\mathsf{mac}} v$
whenever a wire in $E$ connects an export of $u$ to an entry of $v$ (excluding self-wires from $c$
to port~$0$ of its own \ins{Steer}/\ins{Steerrev}, barred by condition~(3)), and
$\mathsf{SkelAcyc}(N)$ forbids any controller $c \in \mathcal{K}$ from lying on a non-empty closed
walk in $\to_{\mathsf{mac}}$.

\subsection{Recovering a Covering Schedule via Rate Quotients}
\label{sec:normalization}

We build $S$ in three stages: group ports statically into \emph{rate cells} linked by
controllers, use token conservation to prove the resulting cell graph is a tree and order
$\mathcal{I}(N)$ topologically (Lemmas~\ref{lem:clock-tree} and~\ref{lem:macro-order}), and
render $S$ recursively by controller along the tree (Theorem~\ref{thm:covering-schedule}).
This generalizes the flow-conservation analysis of Ariadne~\cite{Ariadne26} from checking deadlock
freedom on a given DFG hierarchy to recovering the schedule tree itself.

\begin{figure}[t]
\centering
\resizebox{\textwidth}{!}{%
\begin{tikzpicture}[
  font=\footnotesize,
  pe/.style={draw=palSlate, fill=white, line width=0.65pt, minimum width=6.6mm, minimum height=4.8mm, inner sep=1.2pt, align=center},
  lgate/.style={draw=palBlue, fill=white, line width=0.8pt, minimum width=12.6mm, minimum height=5.4mm, inner sep=1.2pt, align=center},
  lctrl/.style={draw=palBlue, fill=palBlueBg!75, line width=0.9pt, minimum width=8.4mm, minimum height=6.2mm, inner sep=1.2pt, align=center},
  bgate/.style={draw=palTeal, fill=white, line width=0.8pt, minimum width=11.4mm, minimum height=5.0mm, inner sep=1.2pt, align=center},
  bctrl/.style={draw=palTeal, fill=palTealBg!80, line width=0.9pt, minimum width=8.4mm, minimum height=6.2mm, inner sep=1.2pt, align=center},
  arr/.style={-{Latex[length=1.45mm,width=1.0mm]}, line width=0.6pt, draw=palSlate},
  bkarr/.style={-{Latex[length=1.45mm,width=1.0mm]}, line width=0.65pt, draw=palSlate, dashed},
  larr/.style={-{Latex[length=1.45mm,width=1.0mm]}, line width=0.7pt, draw=palBlue},
  tarr/.style={-{Latex[length=1.45mm,width=1.0mm]}, line width=0.7pt, draw=palTeal},
  marr/.style={-{Latex[length=1.55mm,width=1.05mm]}, line width=0.75pt, draw=palAmber},
  treeblue/.style={-{Latex[length=1.65mm,width=1.1mm]}, line width=0.8pt, draw=palBlue},
  treeteal/.style={-{Latex[length=1.65mm,width=1.1mm]}, line width=0.8pt, draw=palTeal},
  treeamb/.style={-{Latex[length=1.65mm,width=1.1mm]}, line width=0.8pt, draw=palAmber},
  lbl/.style={font=\scriptsize, text=black!85},
  plbl/.style={font=\fontsize{6.2}{7.0}\selectfont, text=black!85},
  subcap/.style={font=\footnotesize, align=center},
  macro/.style={draw=palSlate, fill=white, line width=0.6pt, inner xsep=3.2pt, inner ysep=2.0pt, font=\scriptsize, align=center}
]
\begin{scope}[xshift=0cm, yshift=0cm]
  \node[lbl, text=palSlate, anchor=west] at (0.20, 6.00) {\textbf{$C_0$} ($\mathsf{out}(c_L)$)};

  \fill[palBlueBg] (0.20, 0.56) rectangle (7.40, 5.28);
  \draw[palBlue, dashed, line width=0.8pt] (0.20, 0.56) rectangle (7.40, 5.28);
  \node[lbl, text=palBlue, anchor=west, align=left] at (0.38, 0.94)
    {\textbf{$C_L$}\\[-1pt]{\fontsize{6.0}{6.8}\selectfont $\mathsf{act}(c_L),\,\mathsf{act}(c_B)$}};

  \fill[palTealBg] (1.16, 2.04) rectangle (2.94, 3.52);
  \draw[palTeal, dashed, line width=0.75pt] (1.16, 2.04) rectangle (2.94, 3.52);
  \node[plbl, text=palTeal] at (2.05, 2.20) {\textbf{$C_{\mathsf{t}}$} ($\mathsf{t}(c_B)$)};

  \fill[palAmberBg] (4.66, 2.04) rectangle (6.44, 3.52);
  \draw[palAmber, dashed, line width=0.75pt] (4.66, 2.04) rectangle (6.44, 3.52);
  \node[plbl, text=palAmber] at (5.55, 2.20) {\textbf{$C_{\mathsf{f}}$} ($\mathsf{f}(c_B)$)};

  \node[pe] (p0) at (3.80, 5.96) {$p_0$};
  \node[lgate] (phi) at (3.80, 4.98) {\ins{Philoop}\;$\phi$};
  \node[bctrl] (cB) at (3.80, 3.76) {$c_B$\\[-2pt]{\fontsize{5.6}{6}\selectfont ctrl}};
  \node[bgate, minimum width=17.2mm, minimum height=5.6mm] (psi) at (3.80, 2.48) {\ins{Phibranch}\;$\psi$};
  \node[pe] (ape) at (3.80, 1.56) {$a$};
  \node[lgate] (lo) at (3.80, 0.62) {\ins{Loopout}\;$\mathit{lo}$};

  \node[bgate] (st) at (1.84, 3.76) {\ins{Steer}\;$\mathit{st}$};
  \node[pe] (fpe) at (1.84, 3.08) {$f$};
  \node[bgate] (rv) at (5.76, 3.76) {\ins{Steerrev}\;$\mathit{rv}$};
  \node[pe] (gpe) at (5.76, 3.08) {$g$};
  \node[lctrl] (cL) at (5.84, 1.56) {$c_L$\\[-2pt]{\fontsize{5.6}{6}\selectfont ctrl}};

  \draw[arr] (p0.south) -- (phi.north);
  \node[plbl, anchor=west] at (3.92, 5.50) {port 0};

  \coordinate (phisplit) at (3.80, 4.42);
  \draw[arr] (phi.south) -- (phisplit) -- (cB.north);
  \fill[palSlate] (phisplit) circle (1.0pt);
  \draw[arr] (phisplit) -| (st.north);
  \node[plbl, anchor=east] at (1.72, 4.22) {port 0};
  \draw[arr] (phisplit) -| (rv.north);
  \node[plbl, anchor=west] at (5.88, 4.22) {port 0};

  \draw[tarr] (cB.west) -- (st.east);
  \node[plbl, text=palTeal, anchor=south] at (2.89, 3.84) {port 1};
  \draw[tarr] (cB.east) -- (rv.west);
  \node[plbl, text=palTeal, anchor=south] at (4.71, 3.84) {port 1};
  \draw[tarr] (cB.south) -- (psi.north);
  \node[plbl, text=palTeal, anchor=west, inner sep=0.5pt] at (3.88, 3.12) {port 2};

  \draw[arr] (st.south) -- (fpe.north);
  \draw[arr] (fpe.south) |- (psi.west);
  \node[plbl, anchor=south, inner sep=0.5pt] at (2.46, 2.54) {port 0};

  \draw[arr] (rv.south) -- (gpe.north);
  \draw[arr] (gpe.south) |- (psi.east);
  \node[plbl, anchor=south, inner sep=0.5pt] at (5.14, 2.54) {port 1};

  \draw[arr] (psi.south) -- (ape.north);
  \draw[arr] (ape.south) -- (lo.north);
  \node[plbl, anchor=east] at (3.68, 1.12) {port 0};

  \draw[bkarr] (ape.west) -- (0.64, 1.56) -- (0.64, 4.84) -- ($(phi.west)+(0,-0.14)$);
  \node[plbl, anchor=south] at (2.12, 4.87) {port 1};

  \draw[arr] (ape.east) -- (cL.west);

  \draw[larr] (cL.south) |- ($(lo.east)+(0,0.08)$);
  \node[plbl, text=palBlue, anchor=south] at (5.14, 0.76) {port 1};
  \draw[larr] (cL.east) -- (6.96, 1.56) -- (6.96, 4.84) -- ($(phi.east)+(0,-0.14)$);
  \node[plbl, text=palBlue, anchor=south] at (5.48, 4.87) {port 2};

  \draw[arr] (lo.south) -- (3.80, 0.06);
  \node[plbl, anchor=west] at (3.92, 0.19) {out};

  \node[subcap] at (3.80, -0.36) {(a) Unscheduled circuit $N$ and cells};
\end{scope}

\begin{scope}[xshift=8.15cm, yshift=0cm]
  \draw[palSlate, fill=white, line width=0.65pt] (0.55, 4.90) rectangle (3.90, 6.10);
  \node[lbl, font=\scriptsize\bfseries, text=palSlate] at (2.225, 5.84) {$C_0 = \mathsf{cell}(p_0)$};
  \node[macro, draw=palBlue, fill=palBlueBg!40] (mcL) at (2.225, 5.30) {ctrl $c_L$ ($\phi, \mathit{lo}$)};

  \draw[treeblue] (mcL.south) -- (2.225, 4.02);
  \node[lbl, text=palBlue, anchor=east] at (2.08, 4.46) {loop $c_L$};
  \node[plbl, text=palSlate, anchor=west] at (2.36, 4.46) {($\times k$)};

  \draw[palBlue, fill=palBlueBg, line width=0.65pt] (0.0, 2.66) rectangle (4.45, 4.02);
  \node[lbl, font=\scriptsize\bfseries, text=palBlue] at (2.225, 3.76) {$C_L = \mathsf{cell}(c_L)$};
  \node[macro, draw=palTeal, fill=palTealBg!45] (mcB) at (1.50, 3.12) {ctrl $c_B$ ($\mathit{st},\mathit{rv},\psi$)};
  \node[macro, minimum width=6.6mm] (ma) at (3.84, 3.12) {$a$};
  \draw[marr] (mcB.east) -- (ma.west);
  \node[plbl, text=palAmber, anchor=south] at (3.12, 3.20) {$\to_{\mathsf{mac}}$};

  \draw[treeteal] ($(mcB.south)+(-0.20,0)$) -- (1.10, 1.54);
  \node[lbl, text=palTeal, anchor=east, align=right] at (1.06, 2.12) {$\mathsf{t}$\\[-1.5pt]{\fontsize{6.2}{7}\selectfont\color{palSlate}($\times b$)}};

  \draw[treeamb] ($(mcB.south)+(0.28,0)$) -- (3.35, 1.54);
  \node[lbl, text=palAmber, anchor=west, align=left] at (2.78, 2.12) {$\mathsf{f}$\\[-1.5pt]{\fontsize{6.2}{7}\selectfont\color{palSlate}($\times(1{-}b)$)}};

  \draw[palTeal, fill=palTealBg, line width=0.65pt] (0.30, 0.56) rectangle (1.90, 1.54);
  \node[lbl, font=\scriptsize\bfseries, text=palTeal] at (1.10, 1.32) {$C_{\mathsf{t}}$};
  \node[macro, minimum width=7.2mm] at (1.10, 0.88) {$f$};

  \draw[palAmber, fill=palAmberBg, line width=0.65pt] (2.55, 0.56) rectangle (4.15, 1.54);
  \node[lbl, font=\scriptsize\bfseries, text=palAmber] at (3.35, 1.32) {$C_{\mathsf{f}}$};
  \node[macro, minimum width=7.2mm] at (3.35, 0.88) {$g$};

  \node[subcap] at (2.225, -0.36) {(b) Cell tree \& macros};
\end{scope}

\begin{scope}[xshift=13.10cm, yshift=0cm]
  \draw[palSlateLight, fill=white, line width=0.6pt] (0.0, 2.86) rectangle (3.90, 6.10);
  \node[lbl, font=\scriptsize\bfseries, text=palSlate, anchor=west] at (0.24, 5.82) {Recovered $S = \mathsf{sched}(C_0)$};
  \draw[palSlateLight!55, line width=0.45pt] (0.22, 5.60) -- (3.68, 5.60);

  \draw[palSlate, line width=1.4pt] (0.28, 3.06) -- (0.28, 5.40);
  \draw[palBlue,  line width=1.4pt] (0.48, 3.46) -- (0.48, 5.02);
  \draw[palTeal,  line width=1.4pt] (0.68, 4.26) -- (0.68, 4.60);
  \draw[palAmber, line width=1.4pt] (0.68, 3.86) -- (0.68, 4.20);

  \node[lbl, anchor=west] at (0.38, 5.24) {$\Loop(\phi,$};
  \node[lbl, anchor=west] at (0.58, 4.84) {$\If(c_B, \mathit{st}, \mathit{rv},$};
  \node[lbl, anchor=west, text=palTeal!90!black]  at (0.78, 4.44) {$f\,;\nil,$};
  \node[lbl, anchor=west, text=palAmber!90!black] at (0.78, 4.04) {$g\,;\nil,$};
  \node[lbl, anchor=west] at (0.58, 3.64) {$\psi)\,;\; a\,;\nil,$};
  \node[lbl, anchor=west] at (0.38, 3.24) {$c_L, \mathit{lo})\,;\nil$};

  \node[plbl, text=palSlate, anchor=east] at (3.68, 5.24) {$C_0$};
  \node[plbl, text=palBlue,  anchor=east] at (3.68, 4.84) {$C_L$};
  \node[plbl, text=palTeal,  anchor=east] at (3.68, 4.44) {$C_{\mathsf{t}}$};
  \node[plbl, text=palAmber, anchor=east] at (3.68, 4.04) {$C_{\mathsf{f}}$};

  \draw[palSlateLight, fill=palSlate!5, line width=0.6pt] (0.0, 0.56) rectangle (3.90, 2.50);
  \node[lbl, font=\scriptsize\bfseries, text=palSlate, anchor=west] at (0.24, 2.24) {Control-flow view};
  \draw[palSlateLight!55, line width=0.45pt] (0.22, 2.02) -- (3.68, 2.02);
  \node[lbl, anchor=west] at (0.24, 1.74) {$x \coloneqq p_0;$};
  \node[lbl, anchor=west] at (0.24, 1.40) {$\mathbf{do}\;\{\; y \coloneqq \mathbf{if}\; c_B(x)$};
  \node[lbl, anchor=west] at (0.54, 1.06) {$\mathbf{then}\; f(x)\; \mathbf{else}\; g(x);$};
  \node[lbl, anchor=west] at (0.54, 0.74) {$x \coloneqq a(y)\;\}\;\mathbf{while}\; c_L(x)$};

  \node[subcap] at (1.95, -0.36) {(c) Schedule \& control view};
\end{scope}
\end{tikzpicture}%
}
\caption{Schedule recovery on a nested loop-with-branch circuit (Section~\ref{sec:normalization}). (a)~Wires merge port-side slots into four cells ($C_0, C_L, C_{\mathsf{t}}, C_{\mathsf{f}}$) across controllers $c_L$ and $c_B$. (b)~Controllers induce the cell tree and macro scopes ($c_B \to_{\mathsf{mac}} a$), with Lemma~\ref{lem:clock-tree} factors in parentheses. (c)~Recursive rendering yields $S$ and its control flow.}
\Description{Three-panel diagram illustrating rate-quotient schedule recovery on a nested loop containing a conditional branch: (a) the unscheduled circuit partitioned by wires and controllers into four cells C0, CL, Ct, and Cf with explicit gate input ports, (b) the controller-induced cell tree with macro nodes and intra-cell order cB to a, and (c) the recursively rendered nested schedule S alongside its equivalent do-while-if control-flow view.}
\label{fig:rate-quotient}
\end{figure}
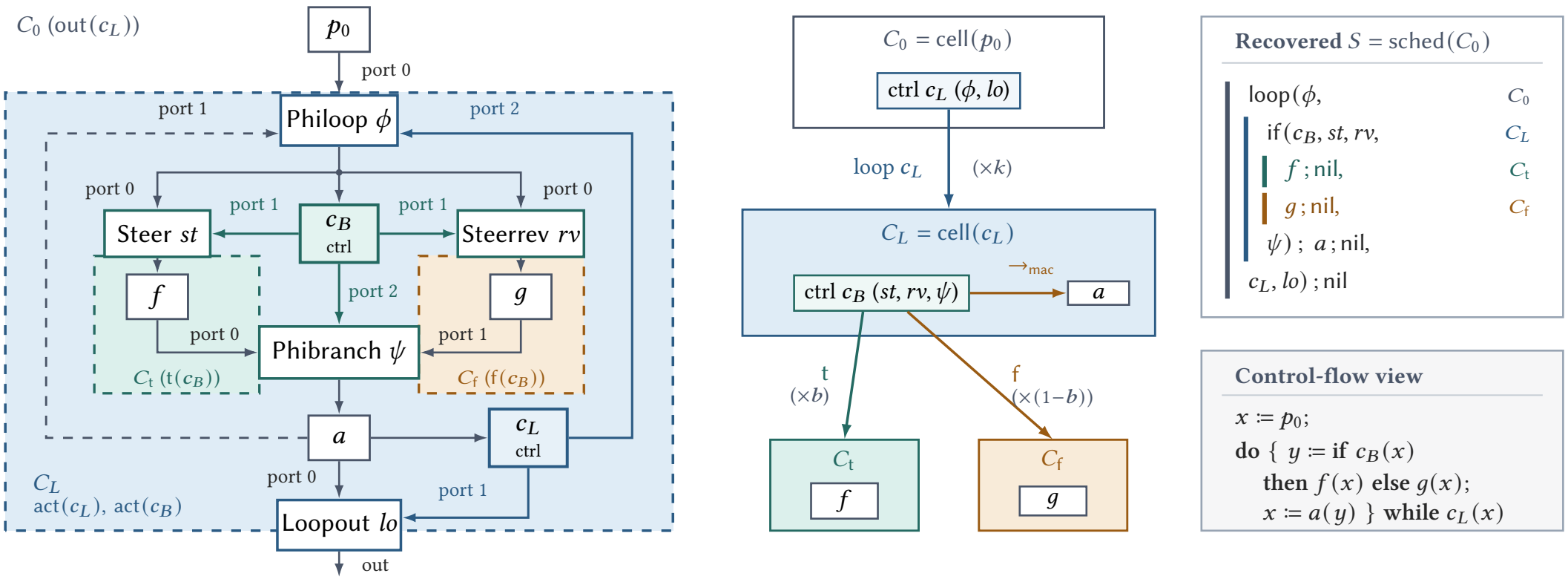

\paragraph{Rate cells and scopes}
In any clean-reset run, Eqs.~\eqref{eq:fifo} and~\eqref{eq:hist} equate the non-$\bot$ token
counts at the two ends of every wire.
Connected ports therefore share one logical firing \emph{rate} (analogous to logical clocks in
Lustre~\cite{Bourke17} and balance rates in synchronous dataflow~\cite{LeeMesserschmitt1987}), and
only control gates bridge distinct rates.
Statically, we assign each port a \emph{slot}:
\begin{itemize}
  \item Every port of $p_0$ or an ordinary PE uses that PE's own slot (written
    $\mathsf{act}(c)$ when the PE is a controller $c \in \mathcal{K}$).
  \item For a loop controller $c$, \ins{Philoop} port~$0$ and \ins{Loopout} output use
    $\mathsf{out}(c)$, and all other loop-gate ports use $\mathsf{act}(c)$.
  \item For a branch controller $c$, \ins{Steer} output and \ins{Phibranch} port~$0$ use
    $\mathsf{t}(c)$, \ins{Steerrev} output and \ins{Phibranch} port~$1$ use $\mathsf{f}(c)$, and
    all other branch-gate ports use $\mathsf{act}(c)$.
\end{itemize}
Merging slots connected by wires in $E$ partitions all ports into equivalence classes called
\emph{rate cells} $\mathcal{C}$, written $\mathsf{cell}(p)$ for $p$'s cell and
$\mathsf{cell}_{\mathsf{out}}(c), \mathsf{cell}_{\mathsf{t}}(c), \mathsf{cell}_{\mathsf{f}}(c)$ for
the cells of $\mathsf{out}(c), \mathsf{t}(c), \mathsf{f}(c)$.
Controllers connect these cells by directed \emph{rate edges} $\to_{\mathsf{rate}}$:
$\mathsf{cell}_{\mathsf{out}}(c) \to_{\mathsf{rate}} \mathsf{cell}(c)$ for each loop~$c$, and
$\mathsf{cell}(c) \to_{\mathsf{rate}} \mathsf{cell}_{\mathsf{t}}(c), \mathsf{cell}_{\mathsf{f}}(c)$
for each branch~$c$.
Each macro item $u \in \mathcal{I}(N)$ sits in its \emph{scope} $\mathsf{scope}(u) \in \mathcal{C}$,
the cell where its construct is invoked ($\mathsf{cell}_{\mathsf{out}}(u)$ for a loop controller
and $\mathsf{cell}(u)$ otherwise), and we write
$\mathcal{I}_C(N) = \{\, u \in \mathcal{I}(N) \mid \mathsf{scope}(u) = C \,\}$.
Figure~\ref{fig:rate-quotient} illustrates these cells, controller edges, scopes, and recovered
schedule on a nested loop-with-branch circuit.

\looseness=-1
To show that $(\mathcal{C}, \to_{\mathsf{rate}})$ is a tree rather than a cyclic or
reconvergent graph, we probe $N$ with constant control choices so every edge can be tuned between
factor~$1$ and a non-unit factor in $\{0, 2\}$.

\begin{lemma}[Universal balance and rate-tree recovery]
\label{lem:clock-tree}
Suppose $\mathsf{WFNet}(N)$, $\mathsf{Conn}(N)$, and $\mathsf{UniformReset}(N)$ hold.
\begin{enumerate}
  \item \emph{Universal rate balance.} Fix any valuation $\mu$ assigning each branch
    controller a bit $b \in \{0, 1\}$ (giving edge factors $b$ on $\mathsf{t}$ and $1 - b$ on
    $\mathsf{f}$) and each loop controller a count $k \in \{1, 2\}$ (giving factor~$k$).
    Writing $f_\mu(e) \in \{0, 1, 2\}$ for these edge factors, there exists
    $\rho_\mu : \mathcal{C} \to \mathbb{N}$ with $\rho_\mu(\mathsf{cell}(p_0)) = 1$ and
    $\rho_\mu(C_2) = f_\mu(e) \cdot \rho_\mu(C_1)$ on every edge $e = (C_1 \to_{\mathsf{rate}} C_2)$.
  \item \emph{Rate-tree structure.} The quotient graph $(\mathcal{C}, \to_{\mathsf{rate}})$ is
    a finite directed tree rooted at $\mathsf{cell}(p_0)$, with each edge mediated by a unique
    controller.
\end{enumerate}
\end{lemma}

\begin{proof}
For~(1), let $\chi_\mu$ repeat $\mu(c)$ on every activation or loop entry of $c$.
By $\mathsf{UniformReset}(N)$, some clean-reset run $w_\mu$ matches $\chi_\mu$ with
$\mathsf{cnt}_{w_\mu}(p_0) = 1$, where $\mathsf{cnt}_w(p)$ counts firings of $p$ in $w$.
By token conservation (Eqs.~\eqref{eq:fifo} and~\eqref{eq:hist}), firing counts are constant on
each cell and descend to $\rho_\mu : \mathcal{C} \to \mathbb{N}$ satisfying
$\rho_\mu(\mathsf{cell}(p_0)) = 1$ and $\rho_\mu(C_2) = f_\mu(e) \cdot \rho_\mu(C_1)$ on every
edge $e$, since each branch controller repeats $\mu(c)$ and each loop runs $\mu(c)$ iterations
per entry.

For~(2), each controller leaves a single source cell, so edges along any simple path leave
distinct cells and have distinct controllers, each tunable to $1$ or a non-unit factor in
$\{0, 2\}$ by~(1).

\emph{Step~1 (Reachability).} Let $\mathcal{R} \subseteq \mathcal{C}$ be the cells reachable
from $\mathsf{cell}(p_0)$.
By $\mathsf{Conn}(N)$, $(\mathcal{C}, \to_{\mathsf{rate}})$ is weakly connected.
If $\mathcal{R} \neq \mathcal{C}$, some edge $e = (C_1 \to_{\mathsf{rate}} C_2)$ enters
$\mathcal{R}$ from outside.
Take a simple path $\pi$ from $\mathsf{cell}(p_0)$ to $C_2$.
Since $C_1 \notin \mathcal{R}$, $e$'s controller does not appear on $\pi$.
Setting $\pi$ to $1$ and $e$ to a non-unit factor in $\{0, 2\}$ gives
$1 = f_\mu(e)\,\rho_\mu(C_1)$, impossible in $\mathbb{N}$.
Hence $\mathcal{R} = \mathcal{C}$.

\emph{Step~2 (Acyclicity).} If $\to_{\mathsf{rate}}$ has a simple cycle, take a shortest path
$\pi$ from $\mathsf{cell}(p_0)$ meeting it only at $C$.
All edges of $\pi$ and the cycle leave distinct cells, so setting one cycle edge to a non-unit
factor in $\{0, 2\}$ and the rest to $1$ forces $1 = \rho_\mu(C) \in \{0, 2\}$, a contradiction.

\emph{Step~3 (Unique paths).} Choose a minimal cell $C$ with two distinct simple paths from
$\mathsf{cell}(p_0)$, written $\pi_0 \cdot \sigma_1$ and $\pi_0 \cdot \sigma_2$ after their last
common cell $D$.
By acyclicity, all edges leave distinct cells except the first edges of $\sigma_1$ and $\sigma_2$
at $D$.
If those two edges are opposite arms of one branch controller, setting all other edges to $1$
forces $\rho_\mu(C)$ to be both $1$ and $0$.
Otherwise the first edge of $\sigma_1$ has a controller absent from $\pi_0, \sigma_2$ and the rest
of $\sigma_1$, so setting it to a non-unit factor in $\{0, 2\}$ and the rest to $1$ forces
$\rho_\mu(C)$ to be both $1$ and in $\{0, 2\}$, a contradiction.

Steps~1--3 together show that $(\mathcal{C}, \to_{\mathsf{rate}})$ is a finite directed tree
rooted at $\mathsf{cell}(p_0)$.
\end{proof}

\begin{lemma}[Causal ordinary acyclicity and macro topological order]
\label{lem:macro-order}
Suppose $\mathsf{WFNet}(N)$, $\mathsf{Conn}(N)$, $\mathsf{SkelAcyc}(N)$, and
$\mathsf{UniformReset}(N)$ hold.
Then the ordinary subgraph inside every rate cell is acyclic, and $(\mathcal{I}(N), \to_{\mathsf{mac}})$
admits a topological order $\vec\nu$.
\end{lemma}

\begin{proof}
For any cell $C \in \mathcal{C}$, pick a valuation $\mu_C$ assigning factor~$1$ to every edge on the unique tree path from
$\mathsf{cell}(p_0)$ to $C$ (Lemma~\ref{lem:clock-tree}(2)).
Lemma~\ref{lem:clock-tree}(1) gives a clean-reset run $w_C$ with $\rho_{\mu_C}(C) = 1$, so every
ordinary PE in $C$ fires once.
Because every queue starts empty, any wire between ordinary PEs in $C$ forces its source to fire
strictly before its target in $w_C$, giving a topological order inside $C$.

Now take any non-empty closed walk in $(\mathcal{I}(N), \to_{\mathsf{mac}})$.
Visiting a controller contradicts $\mathsf{SkelAcyc}(N)$, while visiting only non-controller
ordinary PEs confines the walk to one cell and contradicts ordinary acyclicity.
Thus $(\mathcal{I}(N), \to_{\mathsf{mac}})$ is acyclic and admits a topological order $\vec\nu$.
\end{proof}

\begin{theorem}[Uniform clean reset implies a covering structured schedule]
\label{thm:covering-schedule}
For every unscheduled dataflow graph $N$ satisfying static valid wiring and uniform clean reset, a covering structured schedule exists:
\[
  \mathsf{ValidWire}(N) \;\land\; \mathsf{UniformReset}(N)
  \;\implies\;
  \exists S.\; \mathsf{Cover}(N, S).
\]
Consequently, under $\mathsf{ValidWire}(N)$, the nonexistence of a covering structured schedule
excludes uniform clean reset.
\end{theorem}

\begin{proof}
By Lemmas~\ref{lem:clock-tree} and~\ref{lem:macro-order}, $(\mathcal{C}, \to_{\mathsf{rate}})$
is a finite tree rooted at $r_0 = \mathsf{cell}(p_0)$ and ${(\mathcal{I}(N), \to_{\mathsf{mac}})}$
has a topological order $\vec\nu$.
Write $\vec\phi_c, \vec{\mathit{lo}}_c$ and $\vec{\mathit{st}}_c, \vec{\mathit{rv}}_c, \vec\psi_c$ for the gates assigned to controller $c$.
Define $\mathsf{sched}(C)$ recursively on the tree by listing $\mathcal{I}_C(N)$ in order $\vec\nu$
and folding each item right-to-left onto $\nil$ (prepending each ordinary PE directly and wrapping each controller's child cell(s) in its gates before the remaining schedule $S_{\mathsf{next}}$) via
\[\begin{aligned}
  p \notin \mathcal{K} &\;\mapsto\; p\,;S_{\mathsf{next}}, \\
  \text{loop } c \in \mathcal{K} &\;\mapsto\; \Loop\bigl(\vec\phi_c,\, \mathsf{sched}(\mathsf{cell}(c)),\, c,\, \vec{\mathit{lo}}_c\bigr)\,;S_{\mathsf{next}}, \\
  \text{branch } c \in \mathcal{K} &\;\mapsto\; \If\bigl(c,\, \vec{\mathit{st}}_c,\, \vec{\mathit{rv}}_c,\, \mathsf{sched}(\mathsf{cell}_{\mathsf{t}}(c)),\, \mathsf{sched}(\mathsf{cell}_{\mathsf{f}}(c)),\, \vec\psi_c\bigr)\,;S_{\mathsf{next}},
\end{aligned}\]
setting $S = \mathsf{sched}(r_0)$ (Figure~\ref{fig:rate-quotient}(c)).
We verify $\mathsf{Cover}(N, S)$ in three steps.

\emph{Step~1 (Coverage and uniqueness).} Every PE in $\mathcal{V} \setminus \{p_0\}$ is either
a macro item $u \in \mathcal{I}(N)$, appearing once in $\mathsf{scope}(u)$ under $\vec\nu$, or a
control gate driven by a unique controller in its parent cell ($\mathsf{WFNet}(N)$).
Tree induction (with $p_0 \notin \mathcal{I}(N)$) shows that $S$ visits each PE in
$\mathcal{V} \setminus \{p_0\}$ once.

\emph{Step~2 (Input ordering).} Only control gates bridge distinct cells.
In the tree $(\mathcal{C}, \to_{\mathsf{rate}})$, any subtree rooted at $C'$ meets the outside only
along its unique parent edge, mediated by one controller $c$.
Every cross-cell wire therefore enters $C'$ via an entry gate of $c$ ($\vec\phi_c$ or
$\vec{\mathit{st}}_c, \vec{\mathit{rv}}_c$) and leaves via an exit gate ($\vec{\mathit{lo}}_c$ or
$\vec\psi_c$), which $\mathsf{sched}$ places around the child schedule (loop back edges into
port~$1$ of $\vec\phi_c$ stay in $\mathsf{cell}(c)$).
Inside any cell $C$, selector wires come from their controller ($\mathsf{WFNet}(N)$), loop
back edges (port~$1$ of $\vec\phi_c$) and exit inputs (port~$0$ of $\vec{\mathit{lo}}_c$) come from
$\vec\phi_c$ or the loop body, and every other wire has a non-controller source ($\mathsf{SelOnly}(N)$)
inducing a macro edge ordered by $\vec\nu$.

\emph{Step~3 (Region closure).} The internal PEs of each loop or conditional of $c$ are
exactly $c$'s child subtree(s).
By Step~2, no wire leaves that construct to an enclosing cell except through $\vec{\mathit{lo}}_c$
or $\vec\psi_c$, and $\mathsf{SelOnly}(N)$ restricts $c$'s outgoing wires to selector ports of its
own gates.
Induction on $S$ yields region closure and $\mathsf{Cover}(N, S)$.

Taking the contrapositive yields the second claim immediately.
\end{proof}

\subsection{Loop-Knot Exclusion and Local Obstructions}
\label{sec:cover-iff}

\looseness=-1
Theorem~\ref{thm:covering-schedule} assumes global control-skeleton acyclicity
($\mathsf{SkelAcyc}(N)$).
We now show that finite FIFO capacity $\kappa_{\max}$ rules out cyclic dependencies among loops
automatically, without assuming $\mathsf{SkelAcyc}(N)$.

\looseness=-1
To formalize the cyclic loop dependencies we want to rule out, call a path
$c' \to_{\mathsf{mac}} u_1 \to_{\mathsf{mac}} \dots \to_{\mathsf{mac}} u_m \to_{\mathsf{mac}} c$
($m \ge 0$) a \emph{loop bridge} if $c', c \in \mathcal{K}$ are loop controllers and every $u_i$ is
a non-controller ordinary PE (meaning $c$'s entry \ins{Philoop} waits on a \ins{Loopout} of $c'$).
Call a non-empty set $K \subseteq \mathcal{K}$ of loop controllers a \emph{loop knot} if every
$c \in K$ has an incoming loop bridge from some $c' \in K$.

\begin{lemma}[Uniform clean reset excludes loop knots]
\label{lem:no-loop-knot}
\looseness=-1
Suppose $\mathsf{WFNet}(N)$, $\mathsf{Conn}(N)$, and $\mathsf{UniformReset}(N)$ hold.
Then $N$ has no loop knot, and no closed walk in $\to_{\mathsf{mac}}$ visits only non-branch nodes.
\end{lemma}

\begin{proof}
Suppose a non-empty loop knot $K \subseteq \mathcal{K}$ exists, pick $c_0 \in K$, and let
$\kappa_{\max}$ be the uniform capacity bound from $\mathsf{UniformReset}(N)$.

\emph{Step~1.} Direct every branch along the tree path to $\mathsf{cell}_{\mathsf{out}}(c_0)$
(Lemma~\ref{lem:clock-tree}(2)) toward $c_0$, and set every loop to $\kappa_{\max} + 2$ iterations.
By $\mathsf{UniformReset}(N)$, some clean-reset run $w$ with queue capacities at most
$\kappa_{\max}$ matches this profile and enters $c_0$'s loop, so $c_0$ fires at least
$\kappa_{\max} + 2$ times.

\looseness=-1
\emph{Step~2.} Let $w_1$ be the shortest prefix of $w$ in which some $c \in K$ fires more than
$\kappa_{\max}$ times.
Then $c$ fires $\kappa_{\max} + 1$ times in $w_1$ and every other $c' \in K$ fires at most
$\kappa_{\max}$ times, so no $c' \in K$ has emitted $0$ yet.
Pick $c' \in K$ with a loop bridge to $c$: since $c'$ has not emitted $0$, its \ins{Loopout} gates
emit nothing, and induction along the bridge shows no token reaches port~$0$ of $c$'s target
\ins{Philoop} $\phi$.
Hence $\phi$ stays at $\lambda = 0$, never pops port~$2$, and buffers all $\kappa_{\max} + 1$
tokens from $c$ unread, overflowing capacity $\kappa_{\max}$.

\emph{Step~3.} Lemma~\ref{lem:macro-order}'s ordinary-acyclicity proof uses only
Lemma~\ref{lem:clock-tree} and empty initial queues, not $\mathsf{SkelAcyc}(N)$.
Any non-branch closed walk in $\to_{\mathsf{mac}}$ must therefore visit loop controllers, which
form a loop knot, contradicting Step~2.
\end{proof}

We then turn Theorem~\ref{thm:covering-schedule} into an exact necessary and sufficient
condition on unscheduled hardware systems $G$.
Call $G$ \emph{normally wired}, written $\mathsf{Normal}(G)$, if it has distinct PE identifiers,
single-source input ports, a unique \ins{Start} PE $p_0$ reaching every PE along directed wires,
and every control gate's selector port wired from output port~$0$ of an ordinary PE.
From any normally wired $G$, we directly read off an unscheduled graph $N_G$ using PE instructions
and selector wires, with $\mathsf{Conn}(N_G)$ (Section~\ref{sec:raw-net}) already satisfied.

\begin{figure}[t]
\centering
\resizebox{0.96\textwidth}{!}{%
\begin{tikzpicture}[
  pe/.style={draw, line width=0.65pt, font=\footnotesize, minimum width=9.5mm, minimum height=6.2mm, inner sep=2pt, align=center},
  ctrl/.style={pe, draw=palBlue, fill=palBlueFill},
  gate/.style={pe, draw=palTeal, fill=palTealFill},
  badgate/.style={pe, draw=palAmber, fill=palAmberFill},
  ord/.style={pe, draw=palSlate, fill=palSlateFill},
  w/.style={-{Latex[length=1.7mm,width=1.15mm]}, line width=0.65pt, draw=palSlate},
  bad/.style={-{Latex[length=1.7mm,width=1.15mm]}, line width=0.95pt, draw=palAmber},
  lbl/.style={font=\scriptsize, text=black!85},
  badlbl/.style={font=\scriptsize, text=palAmber, align=center},
  subcap/.style={font=\footnotesize, align=center},
  fix/.style={font=\footnotesize, text=palTeal, align=center}
]
\begin{scope}[xshift=0cm]
  \node[ctrl] (ca) at (0,0.8) {$c$};
  \node[gate] (sta) at (2.45,1.6) {\ins{Steer}};
  \node[ord]  (ga)  at (2.45,0.0) {$g$};
  \draw[w]   (ca.north east) -- node[lbl, above left=0pt, pos=0.48] {port 1 (sel)} (sta.west);
  \draw[bad] (ca.south east) -- node[badlbl, below left=0pt, pos=0.48] {data} (ga.west);
  \node[subcap] at (1.22,-0.95) {(a) $\mathsf{CtrlDataFanout}$};
\end{scope}

\begin{scope}[xshift=4.65cm]
  \node[ctrl]    (cb)  at (0,0.8) {$c$};
  \node[gate]    (phi) at (2.45,1.6) {\ins{Philoop}};
  \node[badgate] (rv)  at (2.45,0.0) {\ins{Steerrev}};
  \draw[w]   (cb.north east) -- node[lbl, above left=0pt, pos=0.48] {port 2 (sel)} (phi.west);
  \draw[bad] (cb.south east) -- node[badlbl, below left=0pt, pos=0.48] {port 1 (sel)} (rv.west);
  \node[subcap] at (1.22,-0.95) {(b) $\mathsf{RoleError}$};
\end{scope}

\begin{scope}[xshift=9.35cm]
  \node[ctrl] (cc)   at (0,0.8) {$c$};
  \node[gate] (psi1) at (2.15,1.65) {$\psi_1$\\[-2pt]{\scriptsize\ins{Phibranch}}};
  \node[ord]  (gc)   at (4.25,0.8) {$g$};
  \node[gate] (st2)  at (2.15,-0.05) {$\mathit{st}_2$\\[-2pt]{\scriptsize\ins{Steer}}};
  \draw[w]   (cc.north east) -- node[lbl, above left=0pt] {sel} (psi1.west);
  \draw[w]   (cc.south east) -- node[lbl, below left=0pt] {sel} (st2.west);
  \draw[bad] (psi1.east) -- node[badlbl, above right=0pt] {export} (gc.north west);
  \draw[bad] (gc.south west) -- node[badlbl, below right=0pt] {port 0} (st2.east);
  \node[badlbl] at (2.15,0.8) {$c \to_{\mathsf{mac}} g \to_{\mathsf{mac}} c$};
  \node[subcap] at (2.15,-0.95) {(c) $\mathsf{BranchCycle}$};
\end{scope}
\end{tikzpicture}%
}
\caption{The three local wiring obstructions of $\mathsf{LocalObstruct}(N)$ in Theorem~\ref{thm:cover-iff}. Amber edges highlight the offending connections: (a)~a controller $c$ feeding both a gate selector port and an ordinary data port, (b)~a controller mixing loop (\ins{Philoop}) and branch (\ins{Steerrev}) gates, and (c)~a branch controller $c$ reused across causally separated stages ($\psi_1 \to g \to \mathit{st}_2$), forming a local macro cycle inside one rate cell.}
\Description{Three-panel wiring diagram illustrating the three local obstructions of LocalObstruct(N): (a) controller-to-data fan-out where controller c drives both a Steer selector and an ordinary PE g, (b) role mismatch where controller c drives both a Philoop and a Steerrev gate, and (c) local branch-stage cycle where controller c drives Phibranch psi1 whose export reaches ordinary PE g and then port 0 of Steer st2 driven by the same controller c.}
\label{fig:obstruct}
\end{figure}
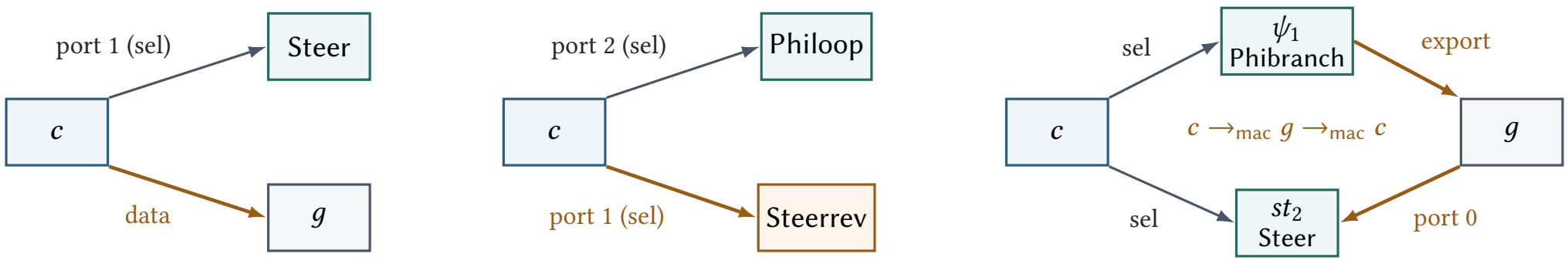

On $N = N_G$, Lemma~\ref{lem:no-loop-knot} already rules out non-branch closed walks in
$\to_{\mathsf{mac}}$.
Moreover, every edge of $\to_{\mathsf{mac}}$ follows a wire in $E$, which merges its two endpoints
into one rate cell (Section~\ref{sec:normalization}), so every walk in $\to_{\mathsf{mac}}$ stays
inside a single rate cell.
The remaining preconditions of $\mathsf{ValidWire}(N)$ (Section~\ref{sec:raw-net}) therefore reduce
to three local wiring checks (Figure~\ref{fig:obstruct}):
\begin{itemize}
  \item \emph{Controller-to-data fan-out} ($\mathsf{CtrlDataFanout}(N)$). Some controller
    $c \in \mathcal{K}$ has an outgoing wire to a non-selector input port (any input of an ordinary
    PE, or a data input of a control gate: port~$0$ or $1$ of \ins{Philoop}/\ins{Phibranch}, or
    port~$0$ of \ins{Loopout}/\ins{Steer}/\ins{Steerrev}).
  \item \emph{Gate-role error} ($\mathsf{RoleError}(N)$). Some \ins{Loopout} has a controller
    with no \ins{Philoop}, or some controller drives both a \ins{Philoop} and a branch gate
    (\ins{Steer}, \ins{Steerrev}, or \ins{Phibranch}).
  \item \emph{Local branch-stage cycle} ($\mathsf{BranchCycle}(N)$). In some rate cell
    $C \in \mathcal{C}$, a branch controller $c \in \mathcal{I}_C(N)$ lies on a non-empty closed
    walk in $\to_{\mathsf{mac}}$ inside $\mathcal{I}_C(N)$.
\end{itemize}
Write $\mathsf{LocalObstruct}(N) \iff \mathsf{CtrlDataFanout}(N) \lor \mathsf{RoleError}(N) \lor \mathsf{BranchCycle}(N)$.

\begin{theorem}[Exact necessary and sufficient condition for covering schedules]
\label{thm:cover-iff}
For every unscheduled system $G$ satisfying $\mathsf{Normal}(G)$ and uniform clean reset
on $N = N_G$, a covering structured schedule exists if and only if $N$ avoids all three local wiring obstructions:
\[
  \bigl(\exists S.\; \mathsf{Cover}(N, S)\bigr)
  \;\iff\;
  \neg\,\mathsf{LocalObstruct}(N).
\]
\end{theorem}

\begin{proof}
($\Rightarrow$)~Suppose $S$ covers $N$.
By $\mathsf{Cover}(N, S)$ (Section~\ref{sec:raw-net}), each controller feeds only selector ports
of its own gates, giving $\neg\,\mathsf{CtrlDataFanout}(N)$.
Every loop in $S$ must have a \ins{Philoop} header, or available-producer scoping
(Section~\ref{sec:ws}, which initializes a loop body's available inputs solely from
$\vec\phi$) would block outside wires from entering, contradicting reachability from $p_0$.
Since $S$ visits each PE once and separates loop gates ($\Loop$) from branch gates ($\If$),
$\neg\,\mathsf{RoleError}(N)$ holds.
Finally, available-producer ordering and region closure force every edge $u \to_{\mathsf{mac}} v$
strictly left-to-right within one sequential block of $S$, ruling out any closed walk and giving
$\neg\,\mathsf{BranchCycle}(N)$.

($\Leftarrow$)~Assume $\neg\,\mathsf{LocalObstruct}(N)$.
On $N = N_G$, $\mathsf{Normal}(G)$ gives $\mathsf{Conn}(N)$ and the wiring clauses of
$\mathsf{WFNet}(N)$, while $\neg\,\mathsf{RoleError}(N)$ supplies gate-role consistency.
Since each gate's controller is read from its selector wire, $\neg\,\mathsf{CtrlDataFanout}(N)$
gives $\mathsf{SelOnly}(N)$.
Finally, because walks in $\to_{\mathsf{mac}}$ stay inside one rate cell,
$\neg\,\mathsf{BranchCycle}(N)$ excludes closed walks through branch controllers and
Lemma~\ref{lem:no-loop-knot} excludes non-branch ones, giving $\mathsf{SkelAcyc}(N)$.
Thus $\mathsf{ValidWire}(N)$ holds, and Theorem~\ref{thm:covering-schedule} yields a covering
schedule $S$.
\end{proof}

Informally, the three patterns in $\mathsf{LocalObstruct}(N)$ reflect local
controller-sharing or role-mixing choices rather than irreducible control flow: compilers and
hardware generators avoid them directly by keeping \ins{Loopout} and \ins{Steerrev} roles distinct
and emitting dedicated condition PEs per control stage.

\section{Compositional Multi-Pass Compiler Verification}
\label{sec:compiler}

We apply Section~\ref{sec:semantics}'s queue-free semantics to verify a four-pass compiler
from structured multi-bank C kernels (allowing arbitrary computed addresses within each bank) to
bounded-buffer dataflow circuits: C-to-dataflow lowering (\tcode{Lower}), copy elimination
(\tcode{CopyElim}), immediate folding (\tcode{ImmFold}), and dead-PE elimination
(\tcode{DeadElim}).
These four passes cover the core transformation styles of a dataflow backend (lowering, graph
rewiring, constant specialization, and global pruning) and already suffice to match the unverified
LLVM-based RedPanda frontend~\cite{Huang26} in Section~\ref{sec:eval}.
The first three passes preserve the structured schedule $S$ and preserve both terminating results
and non-termination on Section~\ref{sec:semantics}'s semantics, whereas \tcode{DeadElim} prunes the
unscheduled circuit and may delete non-terminating dead loops, so it is verified operationally on
asynchronous bounded-queue circuits (Section~\ref{sec:pes}).

Section~\ref{sec:traced} first attaches an ordered memory-access log to
Section~\ref{sec:semantics}'s frames so static bank legality (that every runtime access targets its PE's assigned bank) transfers to asynchronous execution,
and Section~\ref{sec:math-transport} defines the source C denotation while generalizing
Theorem~\ref{thm:laws}(4) so passes can relate C variables to circuit frames (\tcode{Lower}) or
renamed ports (\tcode{CopyElim}).
Sections~\ref{sec:lowering}--\ref{sec:immfold} verify the first three passes,
Section~\ref{sec:worked-example} illustrates them on Figure~\ref{fig:overview}(a)'s kernel,
Section~\ref{sec:e2e} composes them with serial adequacy and bounded-queue asynchronous execution,
and Section~\ref{sec:deadelim} verifies \tcode{DeadElim} directly on asynchronous circuits.

\subsection{Monoid-Writer Lifting for Memory-Access Logs}
\label{sec:traced}

To record memory accesses alongside Section~\ref{sec:semantics}'s frame transitions
$\mathcal{M}_{\mathcal{E}}\den{S}$ (Definition~\ref{def:math-den}), we pair each activation frame
$\gamma$ with an accumulated log $\ell$ drawn from a monoid $(\mathsf{Log}, \varepsilon, \cdot)$
(a set of logs with empty log $\varepsilon$ and associative concatenation $\cdot$).
Whenever an atomic frame relation $R \subseteq \mathsf{Frame} \times \mathsf{Frame}$ steps from
$\gamma$ to $\gamma'$, a function $\mathsf{obs} : \mathsf{Frame} \to \mathsf{Log}$ reads the new
log entry from $\gamma$ right before the PE fires and appends it to $\ell$.
Formally, we extend $R$ to frame-log pairs $(\gamma, \ell) \in \mathsf{Frame} \times \mathsf{Log}$
(a \emph{monoid-writer lifting}) by
\[
  \mathsf{lift}_{\mathsf{Log}}(R, \mathsf{obs})\bigl((\gamma, \ell), (\gamma', \ell')\bigr)
  \iff
  R(\gamma, \gamma') \;\land\; \ell' = \ell \cdot \mathsf{obs}(\gamma).
\]
For memory-access verification, we instantiate $(\mathsf{Log}, \varepsilon, \cdot)$ with finite
event lists $(\mathsf{Event}^*, \varepsilon, \cdot)$.
Because a single source load or store inside nested loops executes many times, each event records
both the hardware access and its source location and loop iteration:
\[
  a = \bigl(\underbrace{p,\, b,\, \mathsf{addr},\, \mathsf{rw},\, \mathsf{val}}_{\text{hardware access}},\;
            \underbrace{\mathsf{origin},\, \xi}_{\text{source alignment}}\bigr).
\]
The five hardware fields record the memory PE $p \in \Id$ (\ins{Predload} or
\ins{Predstoreout}) executing the access, its static bank $b = \beta(p)$ (Section~\ref{sec:pes}),
memory address $\mathsf{addr}$, operation kind $\mathsf{rw} \in \{\mathsf{load}, \mathsf{store}\}$,
and value $\mathsf{val}$ read or written.
For alignment, each source load or store statement has a unique identifier
$\mathsf{origin} \in \mathbb{N}^*$, and each loop $L$ has a unique identifier
$\mathsf{site}(L) \in \mathbb{N}^*$ (encoded as positions in the source program).
When an access runs inside nested loops, its \emph{iteration vector}
$\xi \in (\mathbb{N}^* \times \mathbb{N})^*$ lists the (loop ID, iteration number) pairs of all
enclosing loops from outermost to innermost (for example, $[(\mathsf{site}(L_1), 2), (\mathsf{site}(L_2), 5)]$ means
iteration~$2$ of outer loop $L_1$ and iteration~$5$ of inner loop $L_2$).
These two tags let us match every source access to the corresponding circuit access in the exact
same loop iteration.
We define $\mathsf{strip}(\ell)$ as the list of 5-tuples $(p, b, \mathsf{addr}, \mathsf{rw}, \mathsf{val})$
obtained by dropping $(\mathsf{origin}, \xi)$ from every event in $\ell$.

To extend Definition~\ref{def:math-den} from frames to frame-log pairs, we keep the exact same
evaluation order on schedules $S$: relational composition~$;$ now threads both the frame $\gamma$
and the accumulated log $\ell$ from one step to the next, each PE appends its observation (one
event for \ins{Predload}/\ins{Predstoreout}, or $\varepsilon$ otherwise), and entering iteration
$r = 0, 1, \dots$ of a loop $L$ appends $(\mathsf{site}(L), r)$ to $\xi$ before evaluating the
body $B$.

\begin{definition}[Monoid-writer lifting]
\label{def:traced-eval}
Fix a system $G$ with static environment $\mathcal{E}_G$, mapping each memory PE $p$ to its
source identifier $\mathsf{origin}(p)$ and each loop $L$ to $\mathsf{site}(L)$.
Under iteration vector $\xi$, let $\mathsf{obs}_G(p, \xi, \gamma) \in \mathsf{Event}^*$ be $[a]$
when $p$ is a \ins{Predload} or \ins{Predstoreout} (reading $\mathsf{addr}$ and $\mathsf{val}$ from
$\inp(v_\gamma, p)$ and $M_\gamma$ under $\xi$), and $\varepsilon$ otherwise.
Extend each atomic step via
$\mathsf{atom}_{\mathcal{E}_G}^{\mathsf{tr}}(p, \xi) = \mathsf{lift}_{\mathsf{Event}^*}(\mathsf{atom}_{\mathcal{E}_G}(p), \mathsf{obs}_G(p, \xi, \cdot))$,
and extend $\mathsf{group}_{\mathcal{E}_G}$ and $\mathsf{phi\_group}_{\mathcal{E}_G}$ in the same
way.
The \emph{traced denotation}
$\mathcal{M}_{\mathcal{E}_G}^{\mathsf{tr}}\den{S}^{\xi} \subseteq (\mathsf{Frame} \times \mathsf{Event}^*) \times (\mathsf{Frame} \times \mathsf{Event}^*)$
is defined by recursion on $S$:
\begin{align*}
  \mathcal{M}_{\mathcal{E}_G}^{\mathsf{tr}}\den{\nil}^{\xi} &= \mathrm{id},\\
  \mathcal{M}_{\mathcal{E}_G}^{\mathsf{tr}}\den{p\,; S}^{\xi}
    &= \mathsf{atom}_{\mathcal{E}_G}^{\mathsf{tr}}(p, \xi) ;
       \mathcal{M}_{\mathcal{E}_G}^{\mathsf{tr}}\den{S}^{\xi},\\
  \mathcal{M}_{\mathcal{E}_G}^{\mathsf{tr}}\den{\If(c, \vec{\mathit{st}}, \vec{\mathit{rv}}, S_{\mathsf{t}}, S_{\mathsf{f}}, \vec\psi)\,; S}^{\xi}
    &= \mathsf{atom}_{\mathcal{E}_G}^{\mathsf{tr}}(c, \xi) ;
       \mathsf{group}_{\mathcal{E}_G}^{\mathsf{tr}}(\vec{\mathit{st}} \cdot \vec{\mathit{rv}}, \xi) ;\\
    &\qquad \mathsf{branch}^{\mathsf{tr}}(c, S_{\mathsf{t}}, S_{\mathsf{f}}, \xi) ;
       \mathsf{group}_{\mathcal{E}_G}^{\mathsf{tr}}(\vec\psi, \xi) ;
       \mathcal{M}_{\mathcal{E}_G}^{\mathsf{tr}}\den{S}^{\xi},\\
  \mathcal{M}_{\mathcal{E}_G}^{\mathsf{tr}}\den{\Loop(\vec\phi, B, c, \vec{\mathit{lo}})\,; S}^{\xi}
    &= \mathsf{phi\_group}_{\mathcal{E}_G}^{\mathsf{tr}}(\vec\phi, \xi) ;\\
    &\qquad \mathsf{loop\_sem}_{\mathcal{E}_G}^{\mathsf{tr}}\bigl(\lambda r.\, \mathcal{M}_{\mathcal{E}_G}^{\mathsf{tr}}\den{B}^{\xi \cdot [(\mathsf{site}(L), r)]}, c, \vec{\mathit{lo}}, \vec\phi, \xi\bigr) ;
       \mathcal{M}_{\mathcal{E}_G}^{\mathsf{tr}}\den{S}^{\xi},
\end{align*}
where $L$ denotes the $\Loop(\vec\phi, B, c, \vec{\mathit{lo}})$ node, $\mathsf{branch}^{\mathsf{tr}}$ picks $S_{\mathsf{t}}$ if $v_\gamma(c, 0) \neq 0$ and
$S_{\mathsf{f}}$ otherwise (passing the log unchanged into the chosen arm), and
$\mathsf{loop\_sem}_{\mathcal{E}_G}^{\mathsf{tr}} = \lfp(\Phi^{\mathsf{tr}})(0)$ is the least fixed
point of the lifted loop functional $\Phi^{\mathsf{tr}}$ (the same unfolding as
Section~\ref{sec:semantics}'s $\Phi$, indexed by $r = 0, 1, \dots$ until the loop controller $c$
outputs $0$).
Just as Section~\ref{sec:semantics} restricts frames to interface $(I, O)$ to define $\den{S}_{I, O}$,
starting from the empty log $\varepsilon$ defines the \emph{traced region meaning}
$\tden{S}_{I, O}^{\xi}$:
\begin{align*}
  ((v, M), (w, M', \ell)) \in \tden{S}_{I, O}^{\xi}
  \iff{} &\exists \gamma'.\;
    \bigl(((v|_I, M, \omega_0), \varepsilon), (\gamma', \ell)\bigr) \in \mathcal{M}_{\mathcal{E}_G}^{\mathsf{tr}}\den{S}^{\xi}\\
  &\land\; w = v_{\gamma'}|_O \;\land\; M' = M_{\gamma'},
\end{align*}
with $\tden{S}_O^{\xi} = \tden{S}_{\bnd(S), O}^{\xi}$.
For a closed program $P = (G, p_0, S)$ starting from Theorem~\ref{thm:serial}(3)'s uncropped
bootstrap frame $\gamma_{\mathsf{start}}(P) = (\out(p_0), M_0, \omega_0)$ (retaining $p_0$'s output
across $S$), define $\tden{P}_O = \{\, (v_{\gamma'}|_O, M_{\gamma'}, \ell) \mid
((\gamma_{\mathsf{start}}(P), \varepsilon), (\gamma', \ell)) \in
\mathcal{M}_{\mathcal{E}_G}^{\mathsf{tr}}\den{S}^{\varepsilon} \,\}$ for observed port sets
$O \subseteq (\{p_0\} \cup \vis(S)) \times \mathbb{N}$.
\end{definition}

\looseness=-1
We first check that attaching this log neither alters Section~\ref{sec:semantics}'s functional
meaning nor introduces nondeterminism.

\begin{theorem}[Erasure and determinism]
\label{thm:erasure}
For every well-structured region $S$, observed port set $O$, and iteration vector $\xi$:
\[
  ((v, M), (w, M')) \in \den{S}_O
  \iff
  \exists \ell.\; ((v, M), (w, M', \ell)) \in \tden{S}_O^{\xi}.
\]
Moreover, $\mathcal{M}_{\mathcal{E}_G}^{\mathsf{tr}}\den{S}^{\xi}$ (and hence
$\tden{S}_O^{\xi}$) is single-valued: $(v, M)$ uniquely determines $(w, M', \ell)$.
\end{theorem}

\begin{proof}
Because $\mathsf{obs}$ is a total function and leaves $R$ unchanged, dropping the log projects
$\mathsf{lift}_{\mathsf{Log}}(R, \mathsf{obs})$ onto $R$ in both directions.
Structural induction on $S$ (with induction on Kleene iterations for $\lfp(\Phi^{\mathsf{tr}})$)
yields erasure, and single-valuedness follows by the same induction since $\mathsf{atom}_{\mathcal{E}_G}$
is single-valued and $\mathsf{obs}_G$ is a function.
\end{proof}

We next connect the traced denotation to serial execution.
Running the serial machine of Section~\ref{sec:schedules} for at most $m$ steps records an ordered
\emph{access table} $\Table(P, m)$ listing each executed memory access as a 5-tuple
$(p, \beta(p), \mathsf{addr}, \mathsf{rw}, \mathsf{val})$.

\begin{theorem}[Access-table correspondence]
\label{thm:table-corr}
Let $P = (G, p_0, S)$ satisfy $\InitOk(P, \kappa)$ and suppose $(w, M', \ell) \in \tden{P}_O$.
Then for some $m \in \mathbb{N}$, the serial machine reaches $\Done$ in at most $m$ steps with final
memory $M'$, outputs $w$, and $\Table(P, m) = \mathsf{strip}(\ell)$.
\end{theorem}

\begin{proof}
By definition of $\tden{P}_O$, $((\gamma_0, \varepsilon), (\gamma_{\mathsf{f}}, \ell)) \in
\mathcal{M}_{\mathcal{E}_G}^{\mathsf{tr}}\den{S}^{\varepsilon}$ for the initial frame
$\gamma_0 = \gamma_{\mathsf{start}}(P) = (\out(p_0), M_0, \omega_0)$ (preserving $(p_0, 0)$ by Lemma~\ref{lem:frame}).
Strengthen Definition~\ref{def:agree}'s agreement $\AG(C, U, \gamma)$ to
$\AG^{\mathsf{tr}}(C, U, \gamma, \ell_{\mathsf{pre}})$ by adding
$\Table_C = \mathsf{strip}(\ell_{\mathsf{pre}})$, where $\Table_C$ is the table accumulated up to
configuration $C$.
Right after $p_0$ fires to $C_{\mathsf{init}}$,
$\Table_{C_{\mathsf{init}}} = \varepsilon = \mathsf{strip}(\varepsilon)$ because $p_0$ is a
\ins{Start} PE.
Structural induction on $S'$ (and Kleene iterations for loops) then preserves $\AG^{\mathsf{tr}}$
across each segment $\Seg_F(C, C')$ (for active frame $F$ with remaining schedule $S'$ over $U \supseteq \own(S')$) of Theorem~\ref{thm:serial}(1): non-memory PEs append nothing
to either side, while at a memory PE $p$, Lemma~\ref{lem:heads}(1) and $\AG$ ensure $C$ and
$\gamma$ share identical memory and operands, so both sides append the same 5-tuple
$(p, \beta(p), \mathsf{addr}, \mathsf{rw}, \mathsf{val})$.
Instantiating at the root frame reaches $\Done$ within some $m$ steps with final memory $M'$,
outputs $w$, and $\Table(P, m) = \mathsf{strip}(\ell)$.
\end{proof}

\looseness=-1
Because $\mathsf{strip}(\ell)$ and $\Table(P, m)$ match entry for entry, any per-access
property, in particular \emph{static bank legality} (defined by $\beta(p) = \beta_{\mathsf{addr}}(\mathsf{addr})$ for the bank maps of
Section~\ref{sec:pes}), transfers directly from the writer log to serial execution.

\subsection{Source Language, Denotational Semantics, and Relational Transport}
\label{sec:math-transport}

\paragraph{Structured source language}
Our compiler accepts single-function structured C kernels without recursion, pointers, or
unstructured \texttt{goto}, represented in the imperative core language IMP~\cite{Winskel93}
extended with banked memory accesses.
A kernel body is a structured \emph{statement} $s$ given by
\[
  s \Coloneqq \mathsf{skip}
  \;\mid\; x \coloneqq e
  \;\mid\; s_1 ; s_2
  \;\mid\; \mathsf{if}\; e\; s_1\; s_2
  \;\mid\; \mathsf{do}\; s\; \mathsf{while}\; e
  \;\mid\; x \coloneqq \mathsf{load}_b(e)
  \;\mid\; \mathsf{store}_b(e_1, e_2).
\]
Expressions $e$ combine 64-bit integer and IEEE-754 double constants, scalar variables
$x \in \Var$, and deterministic arithmetic, logical, comparison, and conversion operators.
Standard C \texttt{for} and \texttt{while} loops (along with general condition expressions
and block-local variable scopes) are normalized by the frontend into guarded
$\mathsf{do\text{-}while}$ loops and structured comparisons, matching
Section~\ref{sec:schedules}'s three schedule constructors (sequence, conditional, and loop)
one-to-one.
Each $\mathsf{load}_b(e)$ reads address $e$ and each $\mathsf{store}_b(e_1, e_2)$ writes $e_2$ to
address $e_1$.
Both carry a static bank label $b \in \Bank$ from the array-to-bank layout (an array may span
multiple banks), setting the lowered memory PE's bank $\beta(p) = b$ and permission chain
(Section~\ref{sec:pes}).

A \emph{compilation unit} $U = (s, x_{\mathsf{res}}, M_0, \beta_{\mathsf{addr}}, \kappa)$ pairs a kernel body
$s$ and designated scalar result variable $x_{\mathsf{res}} \in \Var$ (with any additional outputs written to memory $M'$) with an initial memory $M_0$, an address-to-bank map
$\beta_{\mathsf{addr}} : \Addr \to \Bank$, and a target queue capacity $\kappa \ge 2$
(Section~\ref{sec:pes}).
A unit $U$ is \emph{well-formed} if a static check verifies four source-level conditions before
lowering: (i)~every scalar variable is definitely assigned before it is read, (ii)~every variable
read inside a conditional or $\mathsf{do\text{-}while}$ loop is assigned before entering it
(ensuring every input to a lowered region has an external producer), (iii)~every expression
operator is supported by the PE instruction set, and (iv)~$x_{\mathsf{res}}$ is definitely assigned by the end of $s$.

\paragraph{Source semantics}
A program state $(\sigma, M) \in \mathsf{State} = (\Var \to \Val) \times \Mem$ pairs a
variable valuation $\sigma : \Var \to \Val$ with memory $M : \Addr \to \Val$.
Operational execution is given by a deterministic small-step function
$\cstep$~\cite{Winskel93} that advances the remaining statement and updates $(\sigma, M)$ one step
at a time.
We write $(s, \sigma, M) \Downarrow (\sigma', M')$ when a finite sequence of $\cstep$ steps
reduces $(s, \sigma, M)$ to $(\mathsf{skip}, \sigma', M')$.

Using relational composition ($\mathbin{;}$) and $\lfp$ from Section~\ref{sec:act-group}, we
define a compositional denotation
$\mathcal{S}\den{s} \subseteq \mathsf{State} \times \mathsf{State}$.
Assignments and memory accesses update $(\sigma, M)$ as in $\cstep$, expressions evaluate to
$\llbracket e \rrbracket(\sigma)$, and structured statements satisfy
\begin{align*}
  \mathcal{S}\den{\mathsf{skip}} &= \mathrm{id},\\
  \mathcal{S}\den{s_1 ; s_2} &= \mathcal{S}\den{s_1} \mathbin{;} \mathcal{S}\den{s_2},\\
  \mathcal{S}\den{\mathsf{if}\; e\; s_1\; s_2}\bigl((\sigma, M), (\sigma', M')\bigr) &\iff
    \text{if } \llbracket e \rrbracket(\sigma) \neq 0 \text{ then }
      \mathcal{S}\den{s_1}\bigl((\sigma, M), (\sigma', M')\bigr)\\
    &\qquad\text{else } \mathcal{S}\den{s_2}\bigl((\sigma, M), (\sigma', M')\bigr),\\
  \mathcal{S}\den{\mathsf{do}\; s\; \mathsf{while}\; e} &= \lfp(\Psi_{s,e}),
\end{align*}
where for loop body $s$ and condition $e$, the loop functional $\Psi_{s,e}$ unfolds one
iteration:
\begin{align*}
  \Psi_{s,e}(R)\bigl((\sigma, M), (\sigma', M')\bigr) &\iff
    \exists \sigma_1, M_1.\; \mathcal{S}\den{s}\bigl((\sigma, M), (\sigma_1, M_1)\bigr)\\
    &\quad\land\; \bigl(\text{if } \llbracket e \rrbracket(\sigma_1) = 0 \text{ then }
      (\sigma', M') = (\sigma_1, M_1) \text{ else }
      R\bigl((\sigma_1, M_1), (\sigma', M')\bigr)\bigr).
\end{align*}

For a compilation unit $U$ with result variable $x_{\mathsf{res}}$ and a compiled circuit
$P = (G, p_0, S)$ with output port $o_{\mathsf{res}}$ and initial frame
$\gamma_{\mathsf{start}}(P) = (\out(p_0), M_0, \omega_0)$ (Theorem~\ref{thm:serial}(3)),
whole-program results are given by (where source well-formedness overwrites every read variable, making $\mathcal{S}\den{U}$ independent of $\sigma$'s initial values):
\begin{align*}
  \mathcal{S}\den{U}(\sigma, v_{\mathsf{res}}, M') &\iff
    \exists \sigma'.\; \bigl((\sigma, M_0), (\sigma', M')\bigr) \in \mathcal{S}\den{s}
    \;\land\; \sigma'(x_{\mathsf{res}}) = v_{\mathsf{res}},\\
  \mathsf{Result}(P, v_{\mathsf{res}}, M') &\iff
    \exists \gamma \in \mathsf{Frame}.\;
    \bigl(\gamma_{\mathsf{start}}(P), \gamma\bigr) \in \mathcal{M}_{\mathcal{E}_G}\den{S}
    \;\land\; M_{\gamma} = M' \;\land\; v_{\gamma}(o_{\mathsf{res}}) = v_{\mathsf{res}}.
\end{align*}

The following theorem shows that $\mathcal{S}\den{s}$ agrees with small-step execution
$\cstep$.

\begin{theorem}[Source denotational exactness]
\label{thm:source-denote-exact}
For every statement $s$ and states $(\sigma, M)$ and $(\sigma', M')$ in $\mathsf{State}$,
\[
  (s, \sigma, M) \Downarrow (\sigma', M')
  \iff
  \bigl((\sigma, M), (\sigma', M')\bigr) \in \mathcal{S}\den{s}.
\]
\end{theorem}

\begin{proof}
Because $\Psi_{s,e}$ is Scott-continuous,
$\mathcal{S}\den{\mathsf{do}\; s\; \mathsf{while}\; e} = \lfp(\Psi_{s,e}) = \bigcup_{n \ge 0} \Psi_{s,e}^n(\emptyset)$
and $\lfp(\Psi_{s,e}) = \Psi_{s,e}(\lfp(\Psi_{s,e}))$.
First, a single operational step preserves the denotation: whenever
$\cstep(s, \sigma, M) = (s', \sigma_1, M_1)$, induction on $s$ gives
\[
  \bigl((\sigma, M), (\sigma', M')\bigr) \in \mathcal{S}\den{s}
  \iff
  \bigl((\sigma_1, M_1), (\sigma', M')\bigr) \in \mathcal{S}\den{s'},
\]
using associativity of $\mathbin{;}$ for $s_1 ; s_2$ and
$\lfp(\Psi_{s,e}) = \Psi_{s,e}(\lfp(\Psi_{s,e}))$ for loops.

($\Rightarrow$) At termination,
$((\sigma', M'), (\sigma', M')) \in \mathcal{S}\den{\mathsf{skip}}$ holds immediately.
Induction on the number of $\cstep$ steps reaching $(\mathsf{skip}, \sigma', M')$, applying
single-step preservation at each step, yields $((\sigma, M), (\sigma', M')) \in \mathcal{S}\den{s}$.

($\Leftarrow$) Induction on $\cstep$ steps first shows that if
$(s_1, \sigma, M) \Downarrow (\sigma_1, M_1)$ and $(s_2, \sigma_1, M_1) \Downarrow (\sigma', M')$,
then $(s_1 ; s_2, \sigma, M) \Downarrow (\sigma', M')$.
Structural induction on $s$ then yields $(s, \sigma, M) \Downarrow (\sigma', M')$:
$\mathsf{skip}$, assignments, and memory accesses finish in at most one step, sequencing composes
the two runs, conditionals step to the chosen arm, and loops follow by inner induction on $n$ for
$\Psi_{s,e}^n(\emptyset)$, applying the structural induction hypothesis on $s$ at each iteration.
\end{proof}

\paragraph{Relational transport}
Congruence in Section~\ref{sec:algebra} (Theorem~\ref{thm:laws}(4):
$R = R' \implies \mathcal{C}[R] = \mathcal{C}[R']$) substitutes one subcircuit for another only
when both subcircuits share the same boundary ports and agree on every input port valuation.
Our first three passes instead relate states through a correspondence: \tcode{Lower} matches C
states $(\sigma, M)$ to frames $\gamma$ holding $\sigma(x)$ on assigned ports with
$M_\gamma = M$, \tcode{CopyElim} matches old and new frames under a port renaming, and
\tcode{ImmFold} matches frames only where \ins{Predconst} ports hold their constants.

We abstract out this pattern as \emph{relational transport} between a pre-pass denotation
$f \subseteq A \times B$ and a post-pass denotation $g \subseteq C \times D$.
An entry relation $R_{\mathsf{in}} \subseteq A \times C$ and an exit relation
$R_{\mathsf{out}} \subseteq B \times D$ specify how states correspond on entry and exit (allowing
the correspondence to update across a region, as when \tcode{Lower} allocates fresh ports), and
$\mathsf{transport}(R_{\mathsf{in}}, R_{\mathsf{out}}, f, g)$ requires matching entry states to
reach matching exit states in both directions:
\begin{align*}
  \mathsf{transport}(R_{\mathsf{in}}, R_{\mathsf{out}}, f, g)
  \iff{} &\forall a, c.\; R_{\mathsf{in}}(a, c) \implies\\
  &\bigl(\forall b.\; f(a, b) \implies \exists d.\; g(c, d) \land R_{\mathsf{out}}(b, d)\bigr)\\
  \land\;&\bigl(\forall d.\; g(c, d) \implies \exists b.\; f(a, b) \land R_{\mathsf{out}}(b, d)\bigr).
\end{align*}

Once $\mathsf{transport}$ is proved for single steps, the following rules compose it across
sequential and loop regions, and preserve it when attaching a memory-access log.
To include logs, we extend any state relation $R$ to state-log pairs by
$R^{\mathsf{wr}}\bigl((x, \ell_1), (y, \ell_2)\bigr) \iff R(x, y) \land \ell_1 = \ell_2$,
applying Section~\ref{sec:traced}'s $\mathsf{lift}_{\mathsf{Log}}$ on arbitrary state sets.

\begin{proposition}[Closure laws of relational transport]
\label{prop:transport}
The judgment $\mathsf{transport}$ satisfies:
\begin{enumerate}
  \item \emph{Basic rules.} $\mathsf{transport}(R, R, \mathrm{id}, \mathrm{id})$ holds.
    If $\mathsf{transport}(R_{\mathsf{in}}, R_{\mathsf{out}}, f, g)$, then
    $\mathsf{transport}(R_{\mathsf{in}}^{-1}, \allowbreak R_{\mathsf{out}}^{-1}, \allowbreak g, f)$, and
    $\mathsf{transport}(R'_{\mathsf{in}}, \allowbreak R'_{\mathsf{out}}, \allowbreak f, g)$ whenever
    $R'_{\mathsf{in}} \subseteq R_{\mathsf{in}}$ and
    $R_{\mathsf{out}} \subseteq R'_{\mathsf{out}}$.
  \item \emph{Sequencing.} If $\mathsf{transport}(R_1, R_2, f_1, g_1)$ and
    $\mathsf{transport}(R_2, R_3, f_2, g_2)$, then
    $\mathsf{transport}(R_1, R_3, f_1 \mathbin{;} f_2, g_1 \mathbin{;} g_2)$.
  \item \emph{Loops.} For Scott-continuous $\Phi_1, \Phi_2$, if
    $\mathsf{transport}(R_{\mathsf{in}}, R_{\mathsf{out}}, \allowbreak f, g)$ implies
    $\mathsf{transport}(R_{\mathsf{in}}, R_{\mathsf{out}}, \allowbreak \Phi_1(f), \Phi_2(g))$ for all $f, g$,
    then $\mathsf{transport}(R_{\mathsf{in}}, R_{\mathsf{out}}, \allowbreak \lfp(\Phi_1), \lfp(\Phi_2))$.
  \item \emph{Attaching logs.} If $\mathsf{transport}(R_{\mathsf{in}}, R_{\mathsf{out}}, f, g)$
    and $R_{\mathsf{in}}(a, c) \implies \mathsf{obs}_1(a) = \mathsf{obs}_2(c)$ for all $a, c$,
    then
    \[
      \mathsf{transport}\bigl(R_{\mathsf{in}}^{\mathsf{wr}},\, R_{\mathsf{out}}^{\mathsf{wr}},\,
        \mathsf{lift}_{\mathsf{Log}}(f, \mathsf{obs}_1),\, \mathsf{lift}_{\mathsf{Log}}(g, \mathsf{obs}_2)\bigr).
    \]
\end{enumerate}
\end{proposition}

\begin{proof}
(1) and~(2) follow by unfolding $\mathsf{transport}$ and $\mathbin{;}$.
For~(3), $\mathsf{transport}(R_{\mathsf{in}}, R_{\mathsf{out}}, \emptyset, \emptyset)$ holds
trivially at $n = 0$, induction on $n$ gives
$\mathsf{transport}(R_{\mathsf{in}}, R_{\mathsf{out}}, \Phi_1^n(\emptyset), \Phi_2^n(\emptyset))$
for all $n \ge 0$, and taking the union over $n$ yields the result for
$\lfp(\Phi_i) = \bigcup_{n \ge 0} \Phi_i^n(\emptyset)$.
For~(4), any $R_{\mathsf{in}}^{\mathsf{wr}}$-related inputs $(a, \ell)$ and $(c, \ell)$ start with
the same log $\ell$ and emit $\mathsf{obs}_1(a) = \mathsf{obs}_2(c)$, so both sides end with
$\ell \cdot \mathsf{obs}_1(a) = \ell \cdot \mathsf{obs}_2(c)$.
\end{proof}

Finally, we attach Section~\ref{sec:traced}'s memory-access log to $\mathcal{S}\den{s}$.
Using Section~\ref{sec:traced}'s source identifiers $\mathsf{origin}$ and $\mathsf{site}(L)$, each
executed $\mathsf{load}_b$ or $\mathsf{store}_b$ appends
$(b, \mathsf{addr}, \mathsf{rw}, \mathsf{val}, \mathsf{origin}, \xi)$, omitting only the circuit
PE $p$ from Section~\ref{sec:traced}'s event tuple, and entering iteration $r = 0, 1, \dots$ of a
$\mathsf{do\text{-}while}$ loop $L$ appends $(\mathsf{site}(L), r)$ to $\xi$.
Starting from the empty log $\varepsilon$ gives the traced statement denotation
$\mathcal{S}^{\mathsf{tr}}\den{s}^{\xi}$ mapping $(\sigma, M)$ to $(\sigma', M', \ell)$, and
starting from $M_0$ and $\xi = \varepsilon$ gives $\mathcal{S}^{\mathsf{tr}}\den{U}(\sigma, v_{\mathsf{res}}, M', \ell)$.

\subsection{Pass 1: C-to-Dataflow Lowering}
\label{sec:lowering}

Pass~1 (\tcode{Lower}) translates a well-formed unit $U$ with body statement $s$
(Section~\ref{sec:math-transport}) into a closed dataflow program $P = (G, p_0, S)$ whose schedule
$S$ mirrors the control tree of $s$.
Recall from Section~\ref{sec:math-transport} that statements $s$ evaluate expressions $e$ (over
constants, variables $x$, and operators) to update variables $x$, access banked memory, or steer
branches and loops.
Every emitted PE $q$ outputs on port $(q, 0)$, which may fan out to multiple inputs.
To replace variable reads and sequential same-bank accesses with wires, translation maintains two
tables: $\Gamma : \Var \rightharpoonup \Port$ maps each assigned variable $x$ to the port holding
$x$'s latest value, and $\Pi : \Bank \rightharpoonup \Port$ maps each accessed bank $b$ to the port
holding $b$'s latest permission token.
Starting from the \ins{Start} PE $p_0$ with $\Gamma = \emptyset$ and $\Pi(b) = (p_0, 0)$ for each
accessed bank $b$, translating the root body $s$ yields the circuit $G$, full schedule $S$, and
final tables whose entry for $x_{\mathsf{res}}$ becomes the result port $o_{\mathsf{res}}$
(Section~\ref{sec:math-transport}).

\paragraph{Translation rules}
Under $(\Gamma, \Pi)$, translating an expression $e$ returns its output port $u_e$ and the
schedule $S_e$ of PEs emitted for $e$: a variable $x$ returns $(\Gamma(x), \nil)$, an operator
emits a \ins{Compute} PE wired from its operand ports (scheduled after them), and a constant emits
a constant PE (\ins{Predconst}).
Whereas \ins{Compute} and memory PEs fire automatically once their data operands and bank
permissions arrive, a \ins{Predconst} PE has no source operands, so its trigger input (port~$0$,
Table~\ref{tab:pe-rules}) is wired from $(p_0, 0)$ at top level or from an entry gate of the
enclosing branch arm or loop to fire once per execution of that block.
Translating a statement $s$ under $(\Gamma, \Pi)$ extends $G$ and returns the subschedule $S_s$
for $s$ together with updated tables $(\Gamma', \Pi')$:
\begin{itemize}
  \item \emph{Skip} ($\mathsf{skip}$). Translation adds nothing and returns
    $(\nil, \Gamma, \Pi)$.
  \item \emph{Assignment} ($x \coloneqq e$). Translation lowers $e$ to $(u_e, S_e)$, appends a
    \ins{Copy} PE $q$ wired from $u_e$ (removed later by \tcode{CopyElim}) to give
    $S_s = S_e \cdot (q\,;\nil)$, and sets $\Gamma'(x) = (q, 0)$ with $\Pi' = \Pi$.
  \item \emph{Memory} ($x \coloneqq \mathsf{load}_b(e)$ and $\mathsf{store}_b(e_1, e_2)$).
    Translation lowers the operand expression(s), appends a \ins{Predload} or \ins{Predstoreout} PE
    $q$ on bank $b$ (with source access ID $\mathsf{origin}(q)$, Section~\ref{sec:traced}) wired
    from the operand port(s) and $\Pi(b)$ after the operand schedule(s), and sets
    $\Pi'(b) = (q, 0)$ (plus $\Gamma'(x) = (q, 0)$ for loads).
  \item \emph{Sequence} ($s_1 ; s_2$). Translation lowers $s_1$ from $(\Gamma, \Pi)$ to
    $(S_1, \Gamma_1, \Pi_1)$, then $s_2$ from $(\Gamma_1, \Pi_1)$ to $(S_2, \Gamma', \Pi')$,
    returning $(S_1 \cdot S_2, \Gamma', \Pi')$.
  \item \emph{Conditional} ($\mathsf{if}\;e\;s_1\;s_2$). Translation evaluates $e$'s operands via prefix schedule $S_{\mathsf{pre}}$ into a fresh condition \ins{Compute} PE $c$.
    For each variable in $\Gamma$ and each bank accessed in $s_1$ or $s_2$, it routes the entry
    port through \ins{Steer} and \ins{Steerrev} gates $\vec{\mathit{st}}, \vec{\mathit{rv}}$
    controlled by $(c, 0)$, translates $s_1$ under $\vec{\mathit{st}}$ to $S_{\mathsf{t}}$ and
    $s_2$ under $\vec{\mathit{rv}}$ to $S_{\mathsf{f}}$, and merges their outputs with
    \ins{Phibranch} joins $\vec\psi$ to form $(\Gamma', \Pi')$ (keeping unaccessed banks at
    $\Pi(b)$), returning
    $S_s = S_{\mathsf{pre}} \cdot (\If(c, \vec{\mathit{st}}, \vec{\mathit{rv}}, S_{\mathsf{t}}, S_{\mathsf{f}}, \vec\psi)\,;\nil)$.
  \item \emph{Loop} ($\mathsf{do}\;s\;\mathsf{while}\;e$). For each variable in $\Gamma$ and
    each bank accessed in $s$, translation creates a \ins{Philoop} header $\phi$ (entry from
    $\Gamma$ or $\Pi$) and a \ins{Loopout} exit $\mathit{lo}$ (recording loop ID
    $\mathsf{site}(L)$, Section~\ref{sec:traced}).
    It translates $s$ under header outputs $(\Gamma_\phi, \Pi_\phi)$ to $(B_s, \Gamma_B, \Pi_B)$
    and $e$'s operands under $\Gamma_B$ to prefix schedule $S_{\mathsf{pre}}$ feeding a fresh condition \ins{Compute} PE $c$, sets loop body
    $B = B_s \cdot S_{\mathsf{pre}}$, wires $(\Gamma_B, \Pi_B)$ to the back edges of $\vec\phi$
    and inputs of $\vec{\mathit{lo}}$ controlled by $(c, 0)$, and updates those entries to
    $\vec{\mathit{lo}}$ in $(\Gamma', \Pi')$ (keeping unaccessed banks at $\Pi(b)$), returning
    $S_s = \Loop(\vec\phi, B, c, \vec{\mathit{lo}})\,;\nil$.
\end{itemize}

\paragraph{How correctness is guaranteed}
Correctness has two parts.
Statically (Lemma~\ref{lem:lower-static}), source well-formedness
(Section~\ref{sec:math-transport}) ensures every variable read in $s$ is assigned beforehand, so
every port looked up in $\Gamma$ or $\Pi$ belongs to an already-scheduled PE while permission wires
and control gates match Section~\ref{sec:ws}'s $\WS$ clauses.
Dynamically (Theorem~\ref{thm:lowering}), because $S_s$ shares the control tree of $s$, we prove
equivalence on the queue-free semantics via relational transport
(Proposition~\ref{prop:transport}) by maintaining equal memory $M$ and port-to-variable matching
$v \models (\Gamma, \sigma, \Pi)$, defined by $v(\Gamma(x)) = \sigma(x)$ for all $x$ in $\Gamma$
and $v(\Pi(b))$ defined for all $b$ in $\Pi$.
Write $\mathsf{ports}(\Gamma, \Pi)$ for the set of ports $(p, 0)$ recorded in $\Gamma$ or $\Pi$.

\begin{lemma}[Static lowering invariants]
\label{lem:lower-static}
Translating any well-formed statement $s$ under $(\Gamma, \Pi)$ to $(S_s, \Gamma', \Pi')$
satisfies:
\begin{enumerate}
  \item Every newly created PE has a fresh identifier and appears once in $S_s$.
  \item For any available PE set $A \subseteq \Id$ containing all $p$ with
    $(p, 0) \in \mathsf{ports}(\Gamma, \Pi)$ and permission map $\pi$ with $\Pi(b) = (\pi(b), 0)$,
    $\WS(G, S_s, A, \pi)$ holds.
  \item Every port $(p, 0) \in \mathsf{ports}(\Gamma', \Pi')$ has $p \in A \cup \vis(S_s)$
    and obeys region closure.
\end{enumerate}
\end{lemma}

\begin{proof}
By structural induction on $s$ against Section~\ref{sec:ws}'s four $\WS$ clauses: sequential
ID allocation ensures unique PEs and single-source inputs, source well-formedness places all read
variable ports in $A$ while memory PEs chain $\Pi(b)$ into $\vis(S_s)$, sequencing advances $A$ to
$A \cup \vis(S_1)$, and the $\If$ and $\Loop$ templates enclose internal wires and export updated
entries through $\vec\psi$ or $\vec{\mathit{lo}}$ in $\vis(S_s)$ (leaving unaccessed banks in $A$).
\end{proof}

\begin{theorem}[Lowering correctness]
\label{thm:lowering}
\label{thm:math-lowering}
Let Pass~1 translate a well-formed unit $U$ with $\kappa \ge 2$ to $P = (G, p_0, S)$.
\begin{enumerate}
  \item $P$ satisfies $\InitOk(P, \kappa)$.
  \item For every initial valuation $\sigma$, result value $v_{\mathsf{res}}$, and final
    memory $M'$,
  \[
    \mathcal{S}\den{U}(\sigma, v_{\mathsf{res}}, M')
    \iff
    \mathsf{Result}(P, v_{\mathsf{res}}, M').
  \]
  \item For every statement $s$ translated from $(\Gamma, \Pi)$ to $(S_s, \Gamma', \Pi')$,
    iteration vector $\xi$, port interface $(I, O)$ with
    $I \supseteq \bnd(S_s) \cup \mathsf{ports}(\Gamma, \Pi)$ and
    $O \supseteq \mathsf{ports}(\Gamma', \Pi')$, and input port valuation
    $v \models (\Gamma, \sigma, \Pi)$ defined on $\bnd(S_s)$, $s$ and $S_s$ terminate with identical memory, matching exit ports, and identical access logs once circuit PE IDs are dropped (writing $\mathsf{proj}$ for dropping the circuit PE field $p$ from each event in $\ell_G$):
  \begin{align*}
    \bigl((\sigma, M), (\sigma', M', \ell)\bigr) \in \mathcal{S}^{\mathsf{tr}}\den{s}^{\xi}
    &\implies \exists w, \ell_G.\; \bigl((v, M), (w, M', \ell_G)\bigr) \in \tden{S_s}_{I, O}^{\xi}\\
    &\qquad\land\; w \models (\Gamma', \sigma', \Pi') \;\land\; \mathsf{proj}(\ell_G) = \ell,\\
    \bigl((v, M), (w, M', \ell_G)\bigr) \in \tden{S_s}_{I, O}^{\xi}
    &\implies \exists \sigma'.\; \bigl((\sigma, M), (\sigma', M', \mathsf{proj}(\ell_G))\bigr) \in \mathcal{S}^{\mathsf{tr}}\den{s}^{\xi}\\
    &\qquad\land\; w \models (\Gamma', \sigma', \Pi').
  \end{align*}
\end{enumerate}
\end{theorem}

\begin{proof}
Part~(1) instantiates Lemma~\ref{lem:lower-static} on the root body $s$ from $A = \{p_0\}$
and $\pi(b) = p_0$.
For Part~(3), we transport $\mathcal{S}^{\mathsf{tr}}\den{s}^{\xi}$ to
$\mathcal{M}_{\mathcal{E}_G}^{\mathsf{tr}}\den{S_s}^{\xi}$ (Proposition~\ref{prop:transport}) under
the state relation
$v_\gamma \models (\Gamma, \sigma, \Pi) \land M_\gamma = M \land (\forall p \in \own(S_s).\, \omega_\gamma(p) = 0)$
by induction on $s$.
Expression induction gives $v_{\gamma'}(u_e) = \llbracket e \rrbracket(\sigma)$, so assignments
update $\Gamma'(x)$ to $\llbracket e \rrbracket(\sigma)$ and memory PEs perform the same access on
$M$ as $\cstep$, emit the matching event under $\xi$ (via $\mathsf{origin}(q)$ and
Proposition~\ref{prop:transport}(4)), and place a token on $\Pi'(b)$.
Proposition~\ref{prop:transport}(2) composes sequences, conditional gates route matching through
the taken arm to $\vec\psi$, and Proposition~\ref{prop:transport}(3) lifts the loop body across
$\lfp$ (with $\vec\phi$'s snapshot reloading $(\Gamma_\phi, \Pi_\phi)$ when $c \neq 0$ and
$\vec{\mathit{lo}}$ exporting $(\Gamma', \Pi')$ with $\omega$ reset to $0$ when $c = 0$).
Part~(2) follows on the root body $s$ (where initial $\Gamma = \emptyset$ matches any $\sigma$) by
log erasure (Theorem~\ref{thm:erasure}) and $o_{\mathsf{res}}$.
\end{proof}

\subsection{Pass 2: Copy Elimination}
\label{sec:c1elim}

Pass~1 emits a forwarding \ins{Copy} PE for every scalar variable assignment, such as
$b \coloneqq a$ in Figure~\ref{fig:overview}(a)'s kernel.
Pass~2, $\mathsf{copyelim}(P)$, deletes all \ins{Copy} PEs from any program $P = (G, p_0, S)$
satisfying $\InitOk(P, \kappa)$ and wires their consumers directly to the upstream non-\ins{Copy}
source ports.
Because both Pass~2 and Pass~3 (Section~\ref{sec:immfold}) consume and re-establish the
standalone contract $\InitOk(\cdot, \kappa)$ while preserving $\tden{\cdot}_O$, any
structure-preserving optimization verified against this contract plugs modularly into the pipeline
in any order without altering surrounding pass proofs or concurrency lifting.
On hardware, deleting a \ins{Copy} PE inside a loop removes a capacity-$\kappa$ queue and can
create a direct header-to-header back edge such as $\phi_a \to (\phi_b, 1)$ in
Figure~\ref{fig:overview}(a), which would force an operational proof to re-establish queue and
back-pressure invariants.
On our queue-free semantics, $\mathsf{copyelim}$ reduces to a port renaming, while
Section~\ref{sec:adequacy}'s adequacy theorem handles the bounded queues once and for all under
$\kappa \ge 2$.

\paragraph{Rewrite definition}
Because $\WS$ places every \ins{Copy} PE after its input producer without cycles, following
$\src_G(\cdot, 0)$ upstream from any \ins{Copy} output port $(p, 0)$ reaches a unique first
non-\ins{Copy} port.
This defines the port renaming $\eta_{\mathsf{cp}} : \Port \to \Port$, which maps every
non-\ins{Copy} port to itself and recursively maps each \ins{Copy} output port $(p, 0)$ (with
$\src_G(p, 0) \neq \bot$) by
\[
  \eta_{\mathsf{cp}}(p, 0) = \eta_{\mathsf{cp}}\bigl(\src_G(p, 0)\bigr).
\]
Let $\mathcal{P}_{\mathsf{cp}} \subseteq \mathcal{P}$ be the set of \ins{Copy} PEs in $G$.
The rewritten program $P' = (G', p_0, S') = \mathsf{copyelim}(P)$ keeps $p_0$, $M_0$, $\beta$,
$\mathsf{origin}(p)$, and $\mathsf{site}(L)$, updates the result port to
$o'_{\mathsf{res}} = \eta_{\mathsf{cp}}(o_{\mathsf{res}})$, deletes $\mathcal{P}_{\mathsf{cp}}$
from the straight-line steps of $S$ to form $S'$, and defines $G' = (\mathcal{P}', E', M_0, \beta)$
by
\begin{align*}
  \mathcal{P}' &= \mathcal{P} \setminus \mathcal{P}_{\mathsf{cp}}, &
  E' &= \bigl\{\, \bigl(\eta_{\mathsf{cp}}(s, j),\; (q, r)\bigr) \;\big|\; ((s, j), (q, r)) \in E \;\land\; q \notin \mathcal{P}_{\mathsf{cp}} \,\bigr\}.
\end{align*}

\begin{lemma}[Port renaming and contract preservation]
\label{lem:c1-static}
Let $P = (G, p_0, S)$ satisfy $\InitOk(P, \kappa)$ and let
$P' = (G', p_0, S') = \mathsf{copyelim}(P)$.
\begin{enumerate}
  \item For every retained PE $q \in \mathcal{P}'$ and input port $r$,
    $\src_{G'}(q, r) = \eta_{\mathsf{cp}}(\src_G(q, r))$ (with $\eta_{\mathsf{cp}}(\bot) = \bot$).
  \item For every \ins{Copy} PE $p \in \mathcal{P}_{\mathsf{cp}}$,
    $\eta_{\mathsf{cp}}(p, 0) = (s, j)$ has $s \notin \mathcal{P}_{\mathsf{cp}}$ preceding $p$ in
    $S$ within the same control region: if $p$ lies in a loop body $B$, then
    $s \in \vec\phi \cup \own(B)$, and if $p$ lies in a branch arm $S_{\mathsf{t}}$ or
    $S_{\mathsf{f}}$, then $s$ lies in $\vec{\mathit{st}} \cup \own(S_{\mathsf{t}})$ or
    $\vec{\mathit{rv}} \cup \own(S_{\mathsf{f}})$, respectively.
  \item $P'$ contains no \ins{Copy} PEs, preserves all memory PEs, $\beta$,
    $\mathsf{origin}(p)$, and $\mathsf{site}(L)$, and satisfies $\InitOk(P', \kappa)$.
\end{enumerate}
\end{lemma}

\begin{proof}
Part~(1) follows from the definition of $E'$ and single-source wiring, since dropping wires
into $\mathcal{P}_{\mathsf{cp}}$ never removes an incoming wire of $q \in \mathcal{P}'$.
For~(2), $\WS$ ensures that every \ins{Copy} PE reads its sole input from an earlier available PE
in the same region or its entry gates, so following $\src_G(\cdot, 0)$ stays inside that region and
ends at a non-\ins{Copy} PE $s$ preceding $p$.
Part~(3) checks Section~\ref{sec:ws}'s four $\WS$ clauses on $S'$ by induction using~(1) and~(2):
filtering preserves local well-formedness, (1) preserves single-source inputs and permission chains
(as memory PEs and control gates are not in $\mathcal{P}_{\mathsf{cp}}$), and (2) preserves
available-producer ordering and region closure.
\end{proof}

\paragraph{Port-renaming transport}
Because $G'$ deletes $\mathcal{P}_{\mathsf{cp}}$, each deleted port $(p, 0)$ holds its value
directly on $\eta_{\mathsf{cp}}(p, 0)$ in $G'$.
For any PE set $V \subseteq \Id$, we say frames $\gamma$ (in $G$) and $\gamma'$ (in $G'$)
\emph{match on $V$ under $\eta_{\mathsf{cp}}$}, written $\gamma \approx_V \gamma'$, if
$M_\gamma = M_{\gamma'}$, $\omega_\gamma(q) = \omega_{\gamma'}(q)$ for all $q \in \mathcal{P}'$,
and every valid output port $(p, j)$ of $G$ with $p \in V$ satisfies
\[
  v_\gamma(p, j) = v_{\gamma'}\bigl(\eta_{\mathsf{cp}}(p, j)\bigr).
\]

\begin{theorem}[Copy elimination correctness]
\label{thm:c1elim}
Let $P = (G, p_0, S)$ satisfy $\InitOk(P, \kappa)$ and let $P' = \mathsf{copyelim}(P)$.
\begin{enumerate}
  \item For every subschedule $S_0$ of $P$ (rewritten to $S'_0$) whose external inputs come
    from an available PE set $V \subseteq \Id$ ($\Frontier(S_0, V)$ with
    $V \cap \own(S_0) = \emptyset$), write $\mathcal{R}_W(\gamma, \gamma')$ for
    $\gamma \approx_W \gamma' \land \Zeroed(\own(S_0), \gamma)$.
    Entry frames matching on $V$ under $\eta_{\mathsf{cp}}$ step in both directions across $S_0$
    and $S'_0$ to exit frames matching on $V \cup \vis(S_0)$:
    \[
      \mathsf{transport}\bigl(\mathcal{R}_V,\; \mathcal{R}_{V \cup \vis(S_0)},\;
        \mathcal{M}_{\mathcal{E}_G}\den{S_0},\;
        \mathcal{M}_{\mathcal{E}_{G'}}\den{S'_0}\bigr).
    \]
    In particular, $\mathsf{Result}(P, v_{\mathsf{res}}, M') \iff
    \mathsf{Result}(P', v_{\mathsf{res}}, M')$ for all $v_{\mathsf{res}}$ and $M'$.
  \item For every observed port set $O \subseteq (\{p_0\} \cup \vis(S)) \times \mathbb{N}$ of $P$, $P$ and $P'$ produce identical final memories
    and access logs under $\eta_{\mathsf{cp}}$:
    \[
      (w, M', \ell) \in \tden{P}_O
      \iff
      \exists w'.\; (w', M', \ell) \in \tden{P'}_{\eta_{\mathsf{cp}}(O)}
      \;\land\; \forall u \in O.\; w(u) = w'(\eta_{\mathsf{cp}}(u)).
    \]
\end{enumerate}
\end{theorem}

\begin{proof}
We prove~(1) by structural induction on $S_0$ via Proposition~\ref{prop:transport}.
Firing a \ins{Copy} PE $p \in \mathcal{P}_{\mathsf{cp}}$ in $G$ sets
$v_{\gamma_1}(p, 0) = v_\gamma(\src_G(p, 0))$ without altering $M$ or $\omega$, and since
$\eta_{\mathsf{cp}}(p, 0) = \eta_{\mathsf{cp}}(\src_G(p, 0))$,
$\gamma_1 \approx_{V \cup \{p\}} \gamma'$ holds with no step in $G'$.
At any retained PE $q \in \mathcal{P}'$, Lemma~\ref{lem:c1-static}(1) and
$\gamma \approx_V \gamma'$ give $v_{\gamma'}(\src_{G'}(q, r)) = v_\gamma(\src_G(q, r))$ on every
input $r$, and $\eta_{\mathsf{cp}}(q, j) = (q, j)$, so $q$ steps identically in $G$ and $G'$ and
extends matching to $V \cup \{q\}$.
By $\WS$, condition PEs and control gates are never \ins{Copy} PEs, so all of them are retained and
read matching inputs (including $\vec\phi$'s snapshot back edges) by Lemma~\ref{lem:c1-static}(1),
letting Proposition~\ref{prop:transport}(1)--(3) and Lemma~\ref{lem:seed} lift the induction across
sequences, conditionals, and loops.
Instantiating $S_0 = S$ from $\gamma_{\mathsf{start}}(P)$ and $\gamma_{\mathsf{start}}(P')$ with
$V = \{p_0\}$ and $o'_{\mathsf{res}} = \eta_{\mathsf{cp}}(o_{\mathsf{res}})$ yields equivalence of
$\mathsf{Result}$.
Part~(2) follows by Proposition~\ref{prop:transport}(4) because deleted \ins{Copy} PEs emit
$\varepsilon$ while retained memory PEs see identical inputs and memory, emitting the identical log
$\ell$.
\end{proof}

\subsection{Pass 3: Immediate Operand Folding}
\label{sec:immfold}

Lowering emits a triggered \ins{Predconst} PE and a wire for every constant literal, such as
$1$ in $i + 1$ and $N$ in $i < N$.
Pass~3, $\mathsf{immfold}(P)$, folds such constants directly into binary \ins{Compute} PEs while
leaving any unused \ins{Predconst} PEs (with no remaining consumers) for Pass~4 to prune.
Although $\mathsf{immfold}$ keeps the PE set and schedule $S$ unchanged,
Section~\ref{sec:algebra}'s plain congruence does not apply directly because on an arbitrary input
valuation $v$ with $v(p_{\mathsf{lit}}, 0) \neq k$, the original \ins{Compute} PE reads
$v(p_{\mathsf{lit}}, 0)$ whereas the folded PE hardcodes $k$.
Relational transport (Proposition~\ref{prop:transport}) resolves this by carrying the upstream fact
$v(p_{\mathsf{lit}}, 0) = k$ for every \ins{Predconst} PE already scheduled in the available set
$V$.

\paragraph{Folding candidates and rewrite rules}
A PE $q$ in $G$ is a \emph{folding candidate} if $q$ is a binary arithmetic, logical, or
comparison \ins{Compute} PE with $\mathsf{imm}(q) = \bot$, wired on ports~$0$ and~$1$ and unwired
on port~$2$, such that at least one input $r_{\mathsf{f}} \in \{0, 1\}$ has
$\src_G(q, r_{\mathsf{f}}) = (p_{\mathsf{lit}}, 0)$ for a \ins{Predconst} PE $p_{\mathsf{lit}}$
with immediate $k$.
Selecting the first such input wire in $E$ defines the partial map
$\mathsf{cand}_G(q) = (p_{\mathsf{lit}}, r_{\mathsf{f}}, k)$.
The rewrite $\mathsf{immfold}(P) = (G', p_0, S)$ preserves $p_0$, $S$, $M_0$, $\beta$,
$o_{\mathsf{res}}$, $\mathsf{origin}(p)$, and $\mathsf{site}(L)$, and updates each candidate $q$
with $\mathsf{cand}_G(q) = (p_{\mathsf{lit}}, r_{\mathsf{f}}, k)$ as follows:
\begin{itemize}
  \item Set $\mathsf{imm}(q) \coloneqq k$ and
    $\mathsf{imm\_pos}(q) \coloneqq 1 - r_{\mathsf{f}}$.
  \item Delete the constant wire from $p_{\mathsf{lit}}$ into $(q, r_{\mathsf{f}})$, and if
    $r_{\mathsf{f}} = 0$, shift $q$'s remaining incoming wire from port~$1$ to port~$0$.
\end{itemize}
Thus the remaining dynamic wire always enters port~$0$ of $q$: when $r_{\mathsf{f}} = 1$
(right constant), $\mathsf{imm\_pos}(q) = 0$ evaluates $f(x_0, k)$, and when $r_{\mathsf{f}} = 0$
(left constant), port~$1$'s wire moves to port~$0$ and $\mathsf{imm\_pos}(q) = 1$ evaluates
$f(k, x_0)$, preserving operand order for subtraction and comparison.

\begin{lemma}[Local firing equivalence for folded compute PEs]
\label{lem:immfold-local}
If $\mathsf{cand}_G(q) = (p_{\mathsf{lit}}, r_{\mathsf{f}}, k)$ and $v(p_{\mathsf{lit}}, 0) = k$,
then firing $q$ in $G$ under $v$ produces the same outputs, memory, and control bits $\omega$ as
firing $q$ in $G'$ under $v$.
\end{lemma}

\begin{proof}
Write $(x_0, x_1) = (\inp_G(v, q)(0), \inp_G(v, q)(1))$.
If $r_{\mathsf{f}} = 1$, then $x_1 = k$, port~$0$ still reads $x_0$ in $G'$, and
$\mathsf{imm\_pos}(q) = 0$ evaluates $f(x_0, k) = f(x_0, x_1)$.
If $r_{\mathsf{f}} = 0$, then $x_0 = k$, port~$1$'s wire shifts to port~$0$ so port~$0$ reads $x_1$
in $G'$, and $\mathsf{imm\_pos}(q) = 1$ evaluates $f(k, x_1) = f(x_0, x_1)$.
Neither step alters memory or $\omega$.
\end{proof}

\begin{theorem}[Immediate folding correctness]
\label{thm:immfold}
Let $P = (G, p_0, S)$ satisfy $\InitOk(P, \kappa)$ and let $P' = \mathsf{immfold}(P)$.
\begin{enumerate}
  \item $P'$ satisfies $\InitOk(P', \kappa)$, preserves all memory PEs, bank layout $\beta$,
    $o_{\mathsf{res}}$, $\mathsf{origin}(p)$, $\mathsf{site}(L)$, and schedule $S$, and introduces
    no \ins{Copy} PEs.
  \item For every result value $v_{\mathsf{res}}$ and final memory $M'$,
    $\mathsf{Result}(P, v_{\mathsf{res}}, M') \iff \mathsf{Result}(P', v_{\mathsf{res}}, M')$.
  \item For every observed port set $O \subseteq (\{p_0\} \cup \vis(S)) \times \mathbb{N}$ of $P$, $\tden{P}_O = \tden{P'}_O$.
\end{enumerate}
\end{theorem}

\begin{proof}
Part~(1) holds because folding updates only immediate fields of \ins{Compute} PEs and deletes
or shifts one data wire at port~$0$ or~$1$ without changing PE sets, active port counts, permission
chains, or region closure, preserving $\WS$ and $\InitOk(P', \kappa)$.

For~(2), unlike \tcode{CopyElim}, frames in $G$ and $G'$ stay equal ($\gamma = \gamma'$).
For any subschedule $S_0$ whose external inputs come from an available PE set $V \subseteq \Id$
($\Frontier(S_0, V)$ with $V \cap \own(S_0) = \emptyset$), define
$\mathsf{ConstInv}_{V, S_0}(\gamma, \gamma')$ to require $\gamma = \gamma'$,
$\Zeroed(\own(S_0), \gamma)$, and $v_\gamma(p_{\mathsf{lit}}, 0) = k$ for every
\ins{Predconst} PE $p_{\mathsf{lit}} \in V$ with immediate $k$.
Structural induction on $S_0$ shows that entry frames satisfying $\mathsf{ConstInv}_{V, S_0}$ step
in both directions in $G$ and $G'$ to exit frames satisfying
$\mathsf{ConstInv}_{V \cup \vis(S_0), S_0}$:
\[
  \mathsf{transport}\bigl(\mathsf{ConstInv}_{V, S_0},\;
    \mathsf{ConstInv}_{V \cup \vis(S_0), S_0},\;
    \mathcal{M}_{\mathcal{E}_G}\den{S_0},\;
    \mathcal{M}_{\mathcal{E}_{G'}}\den{S_0}\bigr).
\]
At an unfolded PE $p$, transitions in $G$ and $G'$ coincide, and if $p$ is a \ins{Predconst}
with immediate $k$, Table~\ref{tab:pe-rules} sets $v_{\gamma_1}(p, 0) = k$, extending
$\mathsf{ConstInv}$ to $V \cup \{p\}$.
At a folded candidate $q$ with $\mathsf{cand}_G(q) = (p_{\mathsf{lit}}, r_{\mathsf{f}}, k)$,
$\Frontier(S_0, V)$ places $p_{\mathsf{lit}}$ in $V$, so $v_\gamma(p_{\mathsf{lit}}, 0) = k$ holds
and Lemma~\ref{lem:immfold-local} equates the step in $G$ and $G'$, extending $\mathsf{ConstInv}$
to $V \cup \{q\}$.
Because control gates are never folded and any folded branch or loop condition $c$ reads its
\ins{Predconst} operand from the current available set,
Proposition~\ref{prop:transport}(1)--(3) and Lemma~\ref{lem:seed} lift $\mathsf{ConstInv}$ across
sequences, conditionals, and loops.
Instantiating $S_0 = S$ from $\gamma_{\mathsf{start}}(P) = \gamma_{\mathsf{start}}(P')$ with
$V = \{p_0\}$ holds vacuously since $p_0$ is a \ins{Start} PE rather than a \ins{Predconst},
giving~(2).
Part~(3) follows by Proposition~\ref{prop:transport}(4) because folding leaves all memory PEs and
their emitted events unchanged.
\end{proof}

\subsection{Worked Example on the Loop Kernel}
\label{sec:worked-example}

\begin{figure}[t]
\centering
\resizebox{\textwidth}{!}{%
\begin{tikzpicture}[
  font=\scriptsize,
  pe/.style={draw, line width=0.6pt, minimum width=7.8mm, minimum height=5.4mm, inner sep=1.2pt, align=center},
  hdr/.style={pe, draw=palTeal, fill=palTealFill},
  cmp/.style={pe, draw=palSlate, fill=palSlateFill},
  fold/.style={pe, draw=palBlue, fill=palBlueFill},
  cst/.style={pe, draw=palBlue, fill=white},
  ext/.style={pe, draw=palAmber, fill=palAmberFill},
  dead/.style={pe, draw=black!65, fill=white, dashed, line width=0.62pt, text=black!72},
  panel/.style={draw=palSlate!38, fill=white, line width=0.5pt},
  w/.style={-{Latex[length=1.38mm,width=0.96mm]}, line width=0.56pt, draw=palSlate},
  bw/.style={-{Latex[length=1.38mm,width=0.96mm]}, line width=0.58pt, draw=palBlue},
  aw/.style={-{Latex[length=1.38mm,width=0.96mm]}, line width=0.58pt, draw=palAmber},
  bk/.style={w, dashed},
  tbk/.style={-{Latex[length=1.52mm,width=1.06mm]}, line width=0.82pt, draw=palTeal, dashed},
  deadw/.style={-{Latex[length=1.34mm,width=0.94mm]}, line width=0.58pt, draw=black!62, dashed},
  passarr/.style={-{Latex[length=1.8mm,width=1.22mm]}, line width=0.75pt, draw=palBlue},
  lbl/.style={font=\fontsize{6.0}{6.9}\selectfont, text=black!82},
  ttl/.style={font=\footnotesize\bfseries, text=black!88}
]
\begin{scope}[xshift=0cm]
  \draw[panel] (0,-0.32) rectangle (4.06,4.26);
  \node[ttl] at (2.03,4.52) {(a) Pass 1: \tcode{Lower} $(G_0, S_0)$};

  \node[hdr] (a_pa) at (0.60,3.58) {$\phi_a$};
  \node[cst] (a_c1) at (2.03,3.58) {$c_1$\\[-1.6pt]{\fontsize{5.3}{5.8}\selectfont\ins{Copy}}};
  \node[hdr] (a_pb) at (3.46,3.58) {$\phi_b$};
  \draw[bw] (a_pa) -- (a_c1);
  \draw[bk, draw=palBlue] (a_c1) -- node[lbl, above=0.8pt] {$1$} (a_pb);

  \node[hdr, minimum width=6.4mm] (a_pi)  at (0.42,1.92) {$\phi_i$};
  \node[cst, minimum width=7.6mm] (a_p1)  at (1.48,2.52) {$p_1$\\[-1.6pt]{\fontsize{5.2}{5.8}\selectfont\textsf{const} $1$}};
  \node[cmp, minimum width=8.0mm] (a_inc) at (1.48,1.50) {$\mathit{inc}\,(+)$};
  \node[cst, minimum width=7.6mm] (a_pN)  at (2.64,2.52) {$p_N$\\[-1.6pt]{\fontsize{5.2}{5.8}\selectfont\textsf{const} $N$}};
  \node[cmp, minimum width=7.4mm] (a_c)   at (2.64,1.50) {$c\,(<)$};
  \draw[bw] (a_pi.north) |- (a_p1.west);
  \draw[bw] (a_pi.north) |- (0.42,3.02) -| (a_pN.north);
  \draw[w]  ([yshift=-1.0mm]a_pi.east) |- ([yshift=0.9mm]a_inc.west);
  \draw[bk] ([yshift=-1.2mm]a_inc.west) -| node[lbl, below=1.1pt, pos=0.23] {$1$} (a_pi.south);
  \draw[bw] (a_p1.south) -- node[lbl, right=1.1pt, pos=0.45] {$1$} (a_inc.north);
  \draw[w]  (a_inc.east) -- (a_c.west);
  \draw[bw] (a_pN.south) -- node[lbl, right=1.1pt, pos=0.45] {$1$} (a_c.north);
  \draw[w]  (a_c.east) -- ++(0.22,0) node[lbl, right=0.5pt] {\textit{cond}};

  \node[ext, minimum width=6.8mm] (a_loa) at (0.58,0.54) {$\mathit{lo}_a$};
  \node[ext, minimum width=6.8mm] (a_lo0) at (1.55,0.54) {$\mathit{lo}_0$};
  \node[ext, fill=white, minimum width=6.8mm] (a_lob) at (2.51,0.54) {$\mathit{lo}_b$};
  \node[ext, fill=white, minimum width=6.8mm] (a_loi) at (3.48,0.54) {$\mathit{lo}_i$};
  \foreach \n in {a_loa,a_lo0,a_lob,a_loi} { \draw[w] ($(\n.north)+(0,0.22)$) -- (\n.north); }
  \draw[aw] (a_loa.south) -- ++(0,-0.22);
  \draw[aw] (a_lo0.south) -- ++(0,-0.22);
  \node[lbl] at (1.065,-0.16) {live ($o_{\mathsf{res}}$, perm)};
  \node[lbl, text=palAmber] at (2.995,-0.16) {no consumer};
\end{scope}

\begin{scope}[xshift=4.62cm]
  \draw[panel] (0,-0.32) rectangle (4.06,4.26);
  \node[ttl] at (2.03,4.52) {(b) Pass 2: \tcode{CopyElim} $(G_1, S_1)$};

  \node[lbl, text=palTeal] at (2.03,3.99) {$\eta_{\mathsf{cp}}(c_1, 0) = (\phi_a, 0)$};
  \node[hdr] (b_pa) at (0.64,3.45) {$\phi_a$};
  \node[hdr] (b_pb) at (3.42,3.45) {$\phi_b$};
  \draw[tbk] (b_pa) -- node[lbl, below=0.8pt] {port $1$} (b_pb);

  \node[hdr, minimum width=6.4mm] (b_pi)  at (0.42,1.92) {$\phi_i$};
  \node[cst, minimum width=7.6mm] (b_p1)  at (1.48,2.52) {$p_1$\\[-1.6pt]{\fontsize{5.2}{5.8}\selectfont\textsf{const} $1$}};
  \node[cmp, minimum width=8.0mm] (b_inc) at (1.48,1.50) {$\mathit{inc}\,(+)$};
  \node[cst, minimum width=7.6mm] (b_pN)  at (2.64,2.52) {$p_N$\\[-1.6pt]{\fontsize{5.2}{5.8}\selectfont\textsf{const} $N$}};
  \node[cmp, minimum width=7.4mm] (b_c)   at (2.64,1.50) {$c\,(<)$};
  \draw[bw] (b_pi.north) |- (b_p1.west);
  \draw[bw] (b_pi.north) |- (0.42,3.02) -| (b_pN.north);
  \draw[w]  ([yshift=-1.0mm]b_pi.east) |- ([yshift=0.9mm]b_inc.west);
  \draw[bk] ([yshift=-1.2mm]b_inc.west) -| node[lbl, below=1.1pt, pos=0.23] {$1$} (b_pi.south);
  \draw[bw] (b_p1.south) -- node[lbl, right=1.1pt, pos=0.45] {$1$} (b_inc.north);
  \draw[w]  (b_inc.east) -- (b_c.west);
  \draw[bw] (b_pN.south) -- node[lbl, right=1.1pt, pos=0.45] {$1$} (b_c.north);
  \draw[w]  (b_c.east) -- ++(0.22,0) node[lbl, right=0.5pt] {\textit{cond}};

  \node[ext, minimum width=6.8mm] (b_loa) at (0.58,0.54) {$\mathit{lo}_a$};
  \node[ext, minimum width=6.8mm] (b_lo0) at (1.55,0.54) {$\mathit{lo}_0$};
  \node[ext, fill=white, minimum width=6.8mm] (b_lob) at (2.51,0.54) {$\mathit{lo}_b$};
  \node[ext, fill=white, minimum width=6.8mm] (b_loi) at (3.48,0.54) {$\mathit{lo}_i$};
  \foreach \n in {b_loa,b_lo0,b_lob,b_loi} { \draw[w] ($(\n.north)+(0,0.22)$) -- (\n.north); }
  \draw[aw] (b_loa.south) -- ++(0,-0.22);
  \draw[aw] (b_lo0.south) -- ++(0,-0.22);
  \node[lbl] at (2.78,-0.16) {$c_1$ removed};
\end{scope}

\begin{scope}[xshift=9.24cm]
  \draw[panel] (0,-0.32) rectangle (4.06,4.26);
  \node[ttl] at (2.03,4.52) {(c) Pass 3: \tcode{ImmFold} $(G_2, S_1)$};

  \node[hdr] (c_pa) at (0.64,3.45) {$\phi_a$};
  \node[hdr] (c_pb) at (3.42,3.45) {$\phi_b$};
  \draw[tbk] (c_pa) -- node[lbl, below=0.8pt] {port $1$} (c_pb);

  \node[hdr,  minimum width=6.4mm] (c_pi)  at (0.42,1.92) {$\phi_i$};
  \node[dead, minimum width=7.6mm] (c_p1)  at (1.48,2.52) {$p_1$\\[-1.6pt]{\fontsize{5.2}{5.8}\selectfont\textsf{const} $1$}};
  \node[fold, minimum width=8.4mm] (c_inc) at (1.48,1.50) {$\mathit{inc}\,(+1)$};
  \node[dead, minimum width=7.6mm] (c_pN)  at (2.68,2.52) {$p_N$\\[-1.6pt]{\fontsize{5.2}{5.8}\selectfont\textsf{const} $N$}};
  \node[fold, minimum width=8.0mm] (c_c)   at (2.68,1.50) {$c\,(<N)$};
  \draw[deadw] (c_pi.north) |- (c_p1.west);
  \draw[deadw] (c_pi.north) |- (0.42,3.02) -| (c_pN.north);
  \draw[w]     ([yshift=-1.0mm]c_pi.east) |- ([yshift=0.9mm]c_inc.west);
  \draw[bk]    ([yshift=-1.2mm]c_inc.west) -| node[lbl, below=1.1pt, pos=0.23] {$1$} (c_pi.south);
  \draw[w]     (c_inc.east) -- (c_c.west);
  \draw[w]     (c_c.east) -- ++(0.20,0) node[lbl, right=0.5pt] {\textit{cond}};

  \node[ext,  minimum width=6.8mm] (c_loa) at (0.58,0.54) {$\mathit{lo}_a$};
  \node[ext,  minimum width=6.8mm] (c_lo0) at (1.55,0.54) {$\mathit{lo}_0$};
  \node[dead, minimum width=6.8mm] (c_lob) at (2.51,0.54) {$\mathit{lo}_b$};
  \node[dead, minimum width=6.8mm] (c_loi) at (3.48,0.54) {$\mathit{lo}_i$};
  \foreach \n in {c_loa,c_lo0} { \draw[w] ($(\n.north)+(0,0.22)$) -- (\n.north); }
  \foreach \n in {c_lob,c_loi} { \draw[deadw] ($(\n.north)+(0,0.22)$) -- (\n.north); }
  \draw[aw] (c_loa.south) -- ++(0,-0.22);
  \draw[aw] (c_lo0.south) -- ++(0,-0.22);
  \node[lbl, text=black!72] at (2.82,-0.16) {dead sinks in $S_1$};
\end{scope}

\begin{scope}[xshift=13.86cm]
  \draw[panel] (0,-0.32) rectangle (4.06,4.26);
  \node[ttl] at (2.03,4.52) {(d) Pass 4: \tcode{DeadElim} $(G_{\mathsf{out}})$};

  \node[hdr] (d_pa) at (0.64,3.45) {$\phi_a$};
  \node[hdr] (d_pb) at (3.42,3.45) {$\phi_b$};
  \draw[tbk] (d_pa) -- node[lbl, below=0.8pt] {port $1$} (d_pb);

  \node[hdr,  minimum width=6.4mm] (d_pi)  at (0.42,1.98) {$\phi_i$};
  \node[fold, minimum width=8.4mm] (d_inc) at (1.50,1.98) {$\mathit{inc}\,(+1)$};
  \node[fold, minimum width=8.0mm] (d_c)   at (2.68,1.98) {$c\,(<N)$};
  \draw[w]  ([yshift=1.1mm]d_pi.east) -- ([yshift=1.1mm]d_inc.west);
  \draw[bk] ([yshift=-1.1mm]d_inc.west) -- node[lbl, below=1.1pt] {$1$} ([yshift=-1.1mm]d_pi.east);
  \draw[w]  (d_inc.east) -- (d_c.west);
  \draw[w]  (d_c.east) -- ++(0.20,0) node[lbl, right=0.5pt] {\textit{cond}};

  \node[ext, minimum width=7.2mm] (d_loa) at (1.30,0.54) {$\mathit{lo}_a$};
  \node[ext, minimum width=7.2mm] (d_lo0) at (2.76,0.54) {$\mathit{lo}_0$};
  \foreach \n in {d_loa,d_lo0} {
    \draw[w] ($(\n.north)+(0,0.22)$) -- (\n.north);
    \draw[aw] (\n.south) -- ++(0,-0.22);
  }
  \node[lbl] at (2.03,-0.16) {sinks pruned (= Figure~\ref{fig:overview}(a))};
\end{scope}

\draw[passarr] (4.11,2.01) -- (4.57,2.01);
\draw[passarr] (8.73,2.01) -- (9.19,2.01);
\draw[passarr, draw=palSlate] (13.35,2.01) -- (13.81,2.01);

\draw[draw=palBlue!70, fill=palBlueFill!70, line width=0.55pt] (0,-1.02) rectangle (13.30,-0.52);
\node[font=\scriptsize, text=palBlue] at (6.65,-0.77) {\textbf{Queue-free denotational layer:} schedule $S$ preserved, verified locally via relational transport (Secs.~\ref{sec:lowering}--\ref{sec:immfold})};

\draw[draw=palSlate!75, fill=palSlateFill, line width=0.55pt] (13.86,-1.02) rectangle (17.92,-0.52);
\node[font=\scriptsize, text=palSlate] at (15.89,-0.77) {\textbf{Async layer:} trace proj.\ (Sec.~\ref{sec:deadelim})};

\draw[-{Latex[length=1.4mm,width=0.95mm]}, line width=0.6pt, draw=palSlate] (13.32,-0.77) -- node[lbl, above=0.5pt] {lift} (13.84,-0.77);
\end{tikzpicture}%
}
\caption{Four-pass compilation of Section~\ref{sec:overview}'s loop kernel (showing the three transformed motifs and omitting routine post-operator copies and unchanged $\mathit{ld}, \mathit{add}$). (a)~\tcode{Lower} emits forwarding \ins{Copy} PE $c_1$ for $b \coloneqq a$, \ins{Predconst} PEs $p_1, p_N$ triggered by $\phi_i$, and all four \ins{Loopout} exits. (b)~\tcode{CopyElim} drops $c_1$ and rewires $(\phi_b, 1)$ directly to $(\phi_a, 0)$. (c)~\tcode{ImmFold} inlines constants~$1$ and~$N$ into $\mathit{inc}$ and $c$, leaving $p_1, p_N$ unused (with no consumers) in $S_1$. (d)~After lifting to asynchronous execution, \tcode{DeadElim} drops the schedule and prunes the dead sinks $p_1, p_N, \mathit{lo}_b, \mathit{lo}_i$ to yield Figure~\ref{fig:overview}(a).}
\Description{Four-panel diagram tracing the compilation of the running loop kernel across (a) Lower, (b) CopyElim, (c) ImmFold, and (d) DeadElim, separating the queue-free denotational layer of Passes 1 to 3 from the unscheduled asynchronous trace-projection layer of Pass 4.}
\label{fig:pass-example}
\end{figure}
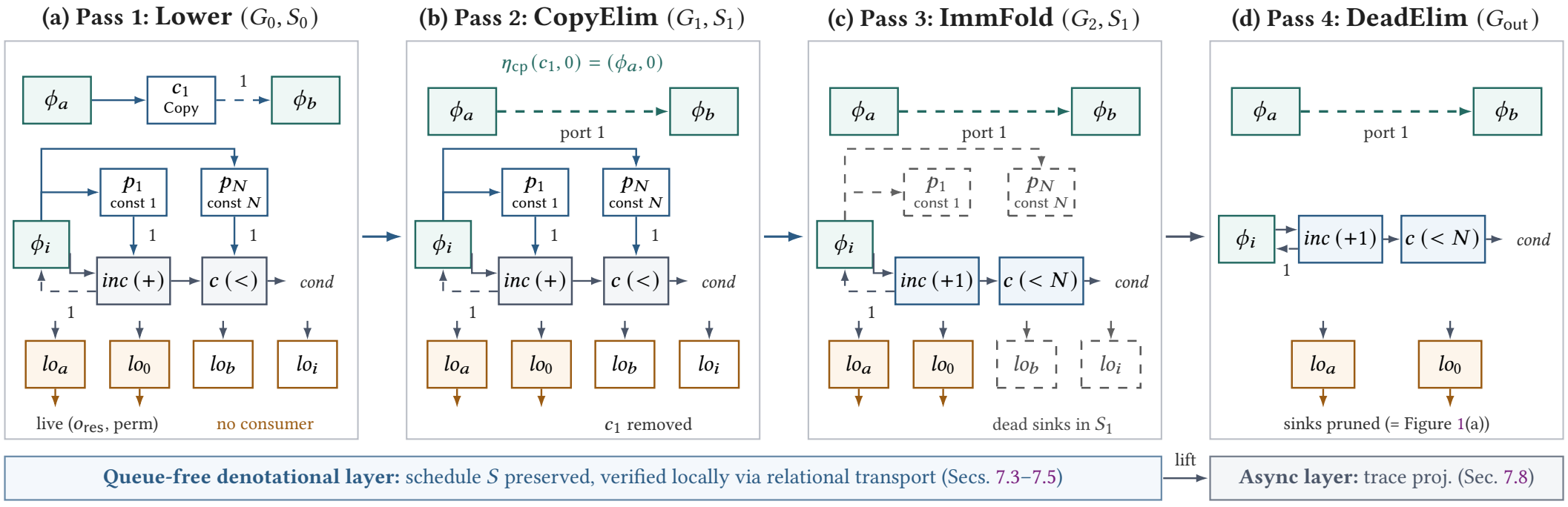

Figure~\ref{fig:pass-example} traces all four passes on Section~\ref{sec:overview}'s loop kernel:
\[
  \mathsf{do}\;\{\, x \coloneqq \mathsf{load}_0(i);\; t \coloneqq b + x;\; b \coloneqq a;\; a \coloneqq t;\; i \coloneqq i + 1 \,\}\;\mathsf{while}\;(i < N).
\]
Omitting routine post-operator copies on $t, a, i$ (removed identically by \tcode{CopyElim}),
Pass~1 (\tcode{Lower}) produces $(G_0, S_0)$ with loop body
$B_0 = \mathit{ld}\,; \mathit{add}\,; c_1\,; p_1\,; \mathit{inc}\,; p_N\,;\nil$ followed by loop
condition $c$ and four exits $\mathit{lo}_{a,0,b,i}$ (Figure~\ref{fig:pass-example}(a)).
Passes~2 and~3 transform $(G_0, S_0)$ on the queue-free semantics in two local steps:
\begin{enumerate}
  \item \tcode{CopyElim} maps $\eta_{\mathsf{cp}}(c_1, 0) = (\phi_a, 0)$, rewires
    $(\phi_b, 1)$ directly to $(\phi_a, 0)$, and drops $c_1$ to yield $(G_1, S_1)$ with
    $B_1 = \mathit{ld}\,; \mathit{add}\,; p_1\,; \mathit{inc}\,; p_N\,;\nil$
    (Figure~\ref{fig:pass-example}(b)).
    Theorem~\ref{thm:c1elim} transports $\mathcal{M}_{\mathcal{E}_{G_0}}\den{B_0}$ to
    $\mathcal{M}_{\mathcal{E}_{G_1}}\den{B_1}$ under $\approx_V$.
  \item \tcode{ImmFold} folds $(p_1, 1, 1)$ into $\mathit{inc}$ inside $B_1$ and
    $(p_N, 1, N)$ into condition $c$ ($\mathsf{imm\_pos} = 0$), deleting both constant wires to
    produce $(G_2, S_1)$ while leaving $p_1$ and $p_N$ with no consumers
    (Figure~\ref{fig:pass-example}(c)).
    Because $p_N \in \vis(B_1)$, advancing $\mathsf{ConstInv}$ across $B_1$ supplies
    $v(p_N, 0) = N$ to $c$, and Theorem~\ref{thm:immfold} transports the full loop while preserving
    the bank-$0$ access log $\ell$.
\end{enumerate}
Serial adequacy (Theorem~\ref{thm:serial}) then transfers equivalence to the bounded-FIFO
machine under $\kappa \ge 2$ (with Lemma~\ref{lem:heads} covering the two-token queue at
$(\phi_b, 1)$).
Sections~\ref{sec:e2e} and~\ref{sec:deadelim} next lift $G_2$ to schedule-free parallel execution
and prune the dead sinks $p_1, p_N, \mathit{lo}_b, \mathit{lo}_i$ to obtain
Figure~\ref{fig:pass-example}(d), matching Figure~\ref{fig:overview}(a).

\paragraph{Port-interface congruence versus relational transport}
Both composition principles build on Section~\ref{sec:semantics}'s queue-free activation
frames, capacity-two header snapshots, frame invariance (Lemma~\ref{lem:frame}), control-state
restoration (Lemma~\ref{lem:seed}), and frontier freshness ($\Frontier$).
Optimizations that preserve a region's boundary ports while reordering independent PEs or replacing
a loop body can apply Section~\ref{sec:semantics}'s port-interface operators and congruence laws
(Theorems~\ref{thm:seq-if}, \ref{thm:loop}, and~\ref{thm:laws}) directly as black-box
substitutions.
Because \tcode{Lower}, \tcode{CopyElim}, and \tcode{ImmFold} change the state representation,
rename boundary ports, or rely on upstream constant values,
Sections~\ref{sec:lowering} to~\ref{sec:immfold} instead apply relational transport
(Proposition~\ref{prop:transport}) over the same queue-free semantics.

\subsection{End-to-End Compiler Correctness}
\label{sec:e2e}

Let $\mathsf{compile}(U) = \mathsf{immfold}(\mathsf{copyelim}(\mathsf{lower}(U)))$ compose our
three structure-preserving passes.
We first chain their queue-free equivalences into end-to-end correctness on the bounded-FIFO serial
machine (Theorem~\ref{thm:e2e-compiler}), and then lift terminating bank-legal serial runs to all
schedule-free asynchronous interleavings (Theorem~\ref{thm:wavelet}).

\begin{theorem}[End-to-end serial compiler correctness]
\label{thm:e2e-compiler}
Let $U = (s, x_{\mathsf{res}}, M_0, \beta_{\mathsf{addr}}, \kappa)$ be a well-formed
compilation unit with $\kappa \ge 2$.
Then $P = (G_0, p_0, S) = \mathsf{compile}(U)$ succeeds and satisfies:
\begin{enumerate}
  \item $P$ satisfies $\InitOk(P, \kappa)$, preserves address bank layout
    $\beta_{\mathsf{addr}}$, and contains no \ins{Copy} PEs.
  \item For every initial variable valuation $\sigma_0$, return value
    $v_{\mathsf{res}}$, final memory $M'$, and observed port set
    $O \subseteq (\{p_0\} \cup \vis(S)) \times \mathbb{N}$ containing $o_{\mathsf{res}}$, operational C execution,
    source denotation, queue-free circuit denotation, and bounded-queue serial execution all
    agree:
  \begin{align*}
    \bigl(\exists \sigma'.\; (s, \sigma_0, M_0) \Downarrow (\sigma', M') \land \sigma'(x_{\mathsf{res}}) = v_{\mathsf{res}}\bigr)
    &\iff \mathcal{S}\den{U}(\sigma_0, v_{\mathsf{res}}, M')\\
    &\iff \mathsf{Result}(P, v_{\mathsf{res}}, M')\\
    &\iff \bigl(\exists w.\; P \Dser^O (w, M') \land w(o_{\mathsf{res}}) = v_{\mathsf{res}}\bigr).
  \end{align*}
  \item Whenever
    $\mathcal{S}^{\mathsf{tr}}\den{U}(\sigma_0, v_{\mathsf{res}}, M', \ell)$ holds, there
    exist a circuit access log $\ell_G$ with $\mathsf{proj}(\ell_G) = \ell$ and a step bound
    $m$ such that serial execution reaches $\Done$ within $m$ steps with final memory $M'$ and
    access table $\Table(P, m) = \mathsf{strip}(\ell_G)$.
    In particular, if every event in $\ell$ accesses its declared bank
    ($b = \beta_{\mathsf{addr}}(\mathsf{addr})$), then every entry
    $(p, b, \mathsf{addr}, \mathsf{rw}, \mathsf{val})$ in $\Table(P, m)$ satisfies static
    bank legality ($\beta(p) = \beta_{\mathsf{addr}}(\mathsf{addr})$).
\end{enumerate}
\end{theorem}

\begin{proof}
Part~(1) chains Theorem~\ref{thm:math-lowering}(1), Lemma~\ref{lem:c1-static}(3), and
Theorem~\ref{thm:immfold}(1).
Part~(2) chains Theorem~\ref{thm:source-denote-exact}, Theorem~\ref{thm:math-lowering}(2),
Theorem~\ref{thm:c1elim}(1), Theorem~\ref{thm:immfold}(2), and Theorem~\ref{thm:serial}(3).
Part~(3) chains Theorems~\ref{thm:lowering}(3), \ref{thm:c1elim}(2), and~\ref{thm:immfold}(3) with
Theorem~\ref{thm:table-corr}, and transfers bank legality via $\beta(p) = b$ and
$\mathsf{proj}(\ell_G) = \ell$.
\end{proof}

Theorem~\ref{thm:e2e-compiler} exports $\InitOk(P, \kappa)$ and $\Table(P, m)$ as the contract
between functional verification and concurrency lifting~\cite{LinEtAl2026,Lin24}.
Intuitively, single-source FIFOs keep token delivery deterministic, per-bank permission chains
order same-bank accesses while static bank legality separates distinct banks onto disjoint
addresses, and the terminating serial run witnesses that capacity $\kappa \ge 2$ suffices without
back-pressure deadlock.
Adapting Wavelet's witness-commutation argument~\cite[Theorem~5.7]{LinEtAl2026} to bounded FIFOs
and banked memory (commuting any enabled step to the front of a terminating witness run to obtain
a one-step-shorter residual witness) yields strong normalization for any program satisfying this
contract, and hence for $P = \mathsf{compile}(U)$.

\begin{theorem}[Asynchronous execution under bounded queues]
\label{thm:wavelet}
Let $P = (G_0, p_0, S)$ satisfy $\InitOk(P, \kappa)$ with $\kappa \ge 2$, and suppose its
serial run $P \Dser^O (w, M')$ completes in $m$ steps, emitting $N$ PE firings with an access table
$\Table(P, m)$ satisfying static bank legality
($\beta(p) = \beta_{\mathsf{addr}}(\mathsf{addr})$).
Then under schedule-free asynchronous execution from $G_0$:
\begin{enumerate}
  \item Every finite firing sequence $G_0 \xrightarrow{w_1}^* G'$ has length $|w_1| \le N$ and
    extends to a quiescent terminal state $G_{\mathsf{f}}$ with empty queues, final memory $M'$,
    emission histories $D_H$ matching the serial run (so $\last(D_H(p, j)) = w(p, j)$ for all
    $(p, j) \in O$), and total firing length $N$.
  \item Every quiescent state reachable from $G_0$ coincides with $G_{\mathsf{f}}$ and its
    emission histories $D_H$.
\end{enumerate}
\end{theorem}

\begin{proof}
\emph{Step~1 (Serial run as a witness run).} Dropping stack transitions from the serial run
gives an asynchronous firing sequence $G_0 \xrightarrow{w_{\mathsf{ser}}}^* G_{\mathsf{f}}$ of
length $N$ reaching a quiescent state $G_{\mathsf{f}}$ (empty queues and no enabled PE) with memory
$M'$, serial emission histories $D_H$, and table $\Table(P, m)$.
Along any run, say step $i$ (firing $p_i$) directly causes step $j > i$ (firing $p_j$) if
$p_i = p_j$ or step $j$ pops the $k$-th token pushed onto a wire by step $i$.
Structural induction on $S$ under $\InitOk(P, \kappa)$ follows each bank's permission token across
straight-line memory PEs, branch gates, and loop gates, showing that all same-bank memory steps in
$w_{\mathsf{ser}}$ are ordered by the transitive closure of direct causality.
Call a terminating quiescent run $G \xrightarrow{w_{\mathsf{wit}}}^* G_{\mathsf{f}}$ from any state
$G$ reachable from $G_0$ a \emph{witness run} if every memory step satisfies static bank legality
and all same-bank memory steps are causally ordered.
Thus $w_{\mathsf{ser}}$ is a witness run of length $N$ from $G_0$.

\emph{Step~2 (Single-step bounded-queue commutation).} Let
$G \xrightarrow{w_{\mathsf{wit}}}^* G_{\mathsf{f}}$ be a witness run and let
$G \xrightarrow{q} G_1$ be any enabled PE step.
Under single-source wiring, no PE $p \neq q$ pops $q$'s inputs, pushes to $q$'s outputs, or alters
$q$'s control state, so if $q$ never fired in $w_{\mathsf{wit}}$ it would remain enabled in
$G_{\mathsf{f}}$, contradicting quiescence.
Split $w_{\mathsf{wit}} = u \cdot [q] \cdot v$ at $q$'s first occurrence ($q \notin u$).
Since $q$ is already enabled in $G$, all tokens consumed by this occurrence of $q$ are already in
$G$, so no step in $u$ causally precedes it.
Hence $q$ commutes leftward past every step $p \in u$: (i)~on memory, if $q$ accesses bank $b$,
same-bank causal ordering excludes bank-$b$ accesses from $u$, so static bank legality places $u$'s
memory accesses on disjoint addresses, and (ii)~on bounded queues, $q$ popping its inputs only
frees buffer slots for producers in $u$, while $q$ pushes only to its own outgoing queues, which no
$p \in u$ writes to, preserving every $p$'s ready bit and head tokens.
Commuting $q$ to the front gives
$G \xrightarrow{q} G_1 \xrightarrow{u \cdot v}^* G_{\mathsf{f}}$ with identical terminal state and
histories $D_H$, and dropping the leading step $q$ (which has no causal predecessors in $u$)
preserves bank legality and same-bank causal order on $w'_{\mathsf{wit}} = u \cdot v$.

\emph{Step~3 (Prefix completion).} Induction on any finite run $G_0 \xrightarrow{w_1}^* G'$
shortens $w_{\mathsf{ser}}$ step by step via Step~2 to a residual witness run
$G' \xrightarrow{w_2}^* G_{\mathsf{f}}$ with $|w_1| + |w_2| = N$, giving $|w_1| \le N$ and
completion to $G_{\mathsf{f}}$.
Any quiescent $G'$ forces $w_2 = \varepsilon$ and $G' = G_{\mathsf{f}}$.
\end{proof}

\subsection{Pass 4: Dead-PE Elimination on Asynchronous Circuits}
\label{sec:deadelim}

After Passes~1 to~3, a circuit $G$ may still contain PEs whose outputs never reach the program
result or any memory store, such as folded constant producers ($p_1$ and $p_N$ in
Figure~\ref{fig:pass-example}(c)--(d)), unused branch or loop exits ($\mathit{lo}_b$ and
$\mathit{lo}_i$), or dead computations.
Pass~4 (\tcode{DeadElim}) drops the structured schedule $S$ and deletes these dead PEs and their
incident wires directly from $G$.
Deleting a side-effect-free dead infinite loop turns a non-terminating circuit into a terminating
one, so \tcode{DeadElim} preserves all terminating runs rather than preserving non-termination in
both directions as Passes~1 to~3 do.
We therefore verify it operationally on Section~\ref{sec:pes}'s schedule-free asynchronous machine
after Theorem~\ref{thm:wavelet}.
The proof is short: when no kept PE reads from any deleted PE and no store PE is deleted, kept PEs
retain the exact same input wires and memory values, and removing dead consumers only frees output
queues without adding back-pressure.

\paragraph{Reachability-based pruning}
Given a circuit $G = (\mathcal{P}, E, M_0, \beta)$ and a set of protected PEs
$R \subseteq \mathcal{P}$, define the live root set as $R$ together with all memory-store PEs:
\[
  \mathsf{Roots}(R, G) = R \cup \{\, p \in \mathcal{P} \mid p \text{ is a \ins{Predstoreout} PE} \,\}.
\]
A subset $D \subseteq \mathcal{P}$ is a \emph{valid erasure} for $(R, G)$ if
$D \cap \mathsf{Roots}(R, G) = \emptyset$ and no kept PE reads from $D$: whenever
$((s, j), (q, r)) \in E$ with $s \in D$, we also have $q \in D$.
The pruned circuit $G \setminus D$ keeps the PEs $\mathcal{P} \setminus D$ and all wires in $E$
between kept PEs, leaving $M_0$, $\beta$, and single-source wiring unchanged.

To remove all dead PEs, $\mathsf{dead\_elim}(R, G)$ traverses $E$ backward from
$\mathsf{Roots}(R, G)$ to collect all PEs that can reach a root, and erases the remaining PEs
$D_0$, returning $G \setminus D_0$.
Because any PE feeding a backward-reachable PE is itself backward-reachable, no kept PE reads from
$D_0$, so $D_0$ is a valid erasure.
For a compiled program $P = (G, p_0, S)$ with scalar result port
$o_{\mathsf{res}} = (p_{\mathsf{res}}, j_{\mathsf{res}})$, we provide two pruning functions:
$\mathsf{dead\_out}(P) = \mathsf{dead\_elim}(\{p_0, p_{\mathsf{res}}\}, G)$ keeps all PEs needed
for either the scalar return value or final memory, whereas
$\mathsf{dead\_mem}(P) = \mathsf{dead\_elim}(\{p_0\}, G)$ is used when all kernel outputs reside in
memory, also pruning PEs that feed only $o_{\mathsf{res}}$.

\begin{theorem}[Dead-PE trace projection]
\label{thm:dead-proj}
Let $G$ have single-source wiring and queue capacity $\kappa \ge 2$, and let
$D \subseteq \mathcal{P}$ be a valid erasure for $(R, G)$ giving $G' = G \setminus D$.
From the initial empty-queue state of $G$, if $G \xrightarrow{w}^* G_{\mathsf{f}}$ is a terminating
asynchronous run reaching quiescence with empty queues, then dropping all firings in $D$ yields a
terminating asynchronous run $G' \xrightarrow{w'}^* G'_{\mathsf{f}}$ (where
$w' = w|_{\mathcal{P} \setminus D}$) reaching quiescence with empty queues, equal final memory
$M_{G'_{\mathsf{f}}} = M_{G_{\mathsf{f}}}$, and identical emission histories $D_H$ on all kept PEs
$p \in \mathcal{P} \setminus D$.
Moreover, if every memory step in $w$ accesses its declared bank and all same-bank memory steps in
$w$ are causally ordered as in Theorem~\ref{thm:wavelet}, the same holds for $w'$.
\end{theorem}

\begin{proof}
Because $D$ contains no store PE and no kept PE reads from $D$, firing any $s \in D$ never
writes memory or pushes tokens to $\mathcal{P} \setminus D$.
Along $G \xrightarrow{w}^* G_{\mathsf{f}}$, we maintain the invariant that $G$ and $G'$ share the
same memory and agree on the instructions, control states, input queues, and emission histories
$D_H$ of all kept PEs, while readiness in $G$ implies readiness in $G'$ because $G'$ drops outgoing
wires to $D$.
Each step of $w$ in $D$ leaves $G'$ unchanged, and each step in $\mathcal{P} \setminus D$ is
enabled in $G'$ and preserves the invariant.
At $G_{\mathsf{f}}$, all queues are empty so all kept PEs are ready in both $G_{\mathsf{f}}$ and
$G'_{\mathsf{f}}$, and matching control states and empty input queues leave no kept PE enabled in
$G'_{\mathsf{f}}$.
Finally, each kept memory step in $w'$ accesses the same bank as in $w$, and because no wire leaves
$\mathcal{P} \setminus D$ into $D$ and returns to $\mathcal{P} \setminus D$, every causal chain in
$w$ between two kept same-bank memory steps lies entirely in $\mathcal{P} \setminus D$ and is
preserved in $w'$.
\end{proof}

\begin{theorem}[End-to-end correctness of pruned asynchronous circuits]
\label{thm:dead-e2e}
Let $U = (s, x_{\mathsf{res}}, M_0, \beta_{\mathsf{addr}}, \kappa)$ be a well-formed
compilation unit with $\kappa \ge 2$ such that
$\mathcal{S}^{\mathsf{tr}}\den{U}(\sigma_0, v_{\mathsf{res}}, M', \ell)$ holds with every event in
$\ell$ accessing its declared bank ($b = \beta_{\mathsf{addr}}(\mathsf{addr})$).
Let $P = \mathsf{compile}(U)$, $G_{\mathsf{out}} = \mathsf{dead\_out}(P)$, and
$G_{\mathsf{mem}} = \mathsf{dead\_mem}(P)$.
Then for each pruned circuit $G' \in \{G_{\mathsf{out}}, G_{\mathsf{mem}}\}$, there exists a step
bound $N \in \mathbb{N}$ such that under schedule-free asynchronous execution from $G'$:
\begin{enumerate}
  \item Every finite firing sequence has length at most $N$ and extends in $N$ total firings
    to a unique reachable quiescent state $G'_{\mathsf{f}}$, which has empty queues and final
    memory $M'$.
  \item When $G' = G_{\mathsf{out}}$, every execution reaching $G'_{\mathsf{f}}$ also outputs
    the return value $\last(D_H(o_{\mathsf{res}})) = v_{\mathsf{res}}$.
\end{enumerate}
\end{theorem}

\begin{proof}
Applying Theorems~\ref{thm:e2e-compiler} and~\ref{thm:wavelet} with $O = \{o_{\mathsf{res}}\}$
gives a terminating asynchronous run $w_{\mathsf{ser}}$ of $P$ reaching quiescence with empty
queues, final memory $M'$, $\last(D_H(o_{\mathsf{res}})) = v_{\mathsf{res}}$, bank-legal memory
steps, and causally ordered same-bank memory steps.
For each $G' \in \{G_{\mathsf{out}}, G_{\mathsf{mem}}\}$, Theorem~\ref{thm:dead-proj} projects
$w_{\mathsf{ser}}$ to a terminating run $w'$ of $G'$ of length $N = |w'|$ that preserves empty
queues, final memory $M'$, bank legality, and same-bank causal ordering.
When $G' = G_{\mathsf{out}}$, $p_{\mathsf{res}} \in \{p_0, p_{\mathsf{res}}\}$ is kept, so $w'$
also preserves $D_H(o_{\mathsf{res}})$.
Because $G'$ keeps single-source wiring and $\kappa \ge 2$, the commutation argument of
Theorem~\ref{thm:wavelet} (Steps~2 and~3) applies directly to $w'$, proving~(1) and~(2).
\end{proof}

\section{Mechanization in Rocq}
\label{sec:mech}

\begin{table}[t]
\centering
\caption{Rocq~9.1 proof modules and line counts (non-blank specification lines, proof lines, and total physical lines, excluding two unverified \tcode{dotemitter/} printing and extraction modules totaling 760 lines).}
\label{tab:mech}
\footnotesize
\renewcommand{\arraystretch}{1.03}
\setlength{\tabcolsep}{4pt}
\resizebox{\textwidth}{!}{%
\begin{tabular}{@{}l l r r r l@{}}
\toprule
\textbf{Layer} & \textbf{Module / Directory} & \textbf{Spec} & \textbf{Proof} & \textbf{Total} & \textbf{Key formalized results} \\
\midrule
\tcode{activation} & \tcode{MpdActivationMathematicalDenotation} & 1{,}287 & 1{,}590 & 3{,}094 & Def.~\ref{def:math-den}, structural $\lfp$, evaluator eq. \\
                   & 4 aux.\ modules (\tcode{Actor}, \tcode{Schedule}, \tcode{Boundary}, \tcode{Algebra}) & 338 & 246 & 650 & Aux.\ evaluator, $\bnd(S)$, hiding \& algebra \\
                   & \tcode{MpdActivationComposition} & 648 & 1{,}419 & 2{,}176 & Prop.~\ref{thm:dcpo}, Lemmas~\ref{lem:frame}, \ref{lem:ctx}, \ref{lem:rounds} \\
                   & \tcode{MpdActivationLoopConstruction} & 178 & 697 & 896 & Frontier construction from $\WS$ \\
                   & \tcode{MpdActivationPortInterface} & 836 & 3{,}063 & 3{,}983 & Port-interface Thms.~\ref{thm:seq-if}, \ref{thm:loop}, \ref{thm:cont}, \ref{thm:laws} \\
                   & \tcode{MpdActivationOperational} & 1{,}422 & 3{,}845 & 5{,}498 & Lemma~\ref{lem:heads}, Thm.~\ref{thm:serial} \\
\cmidrule{2-6}
                   & \emph{Subtotal (semantics \& adequacy, 9 modules)} & \emph{4{,}709} & \emph{10{,}860} & \emph{16{,}297} & \\
\midrule
\tcode{validgraph} & \tcode{validgraph.v} & 3{,}656 & 7{,}409 & 11{,}821 & Rate quotient, Lemmas~\ref{lem:clock-tree}, \ref{lem:macro-order}, Thm.~\ref{thm:covering-schedule} \\
                   & \tcode{validgraph\_cond.v} & 925 & 2{,}409 & 3{,}541 & Loop-knot exclusion (Lemma~\ref{lem:no-loop-knot}), iff (Thm.~\ref{thm:cover-iff}) \\
\cmidrule{2-6}
                   & \emph{Subtotal (schedule expressiveness, 2 modules)} & \emph{4{,}581} & \emph{9{,}818} & \emph{15{,}362} & \\
\midrule
\tcode{compiler-}  & \tcode{math/} (23 modules: \tcode{Transport}, \tcode{Writer}, \tcode{Adequacy}, \dots) & 1{,}891 & 3{,}247 & 5{,}597 & Def.~\ref{def:traced-eval}, Prop.~\ref{prop:transport}, Thms.~\ref{thm:erasure}, \ref{thm:e2e-compiler} \\
\tcode{denotation} & \tcode{deadinit/} (3 modules: \tcode{DeadInit}, \tcode{Denotation}, \tcode{Writer}) & 278 & 373 & 704 & Aux.\ source dead-assignment pass (Prop.~\ref{prop:transport}) \\
                   & \tcode{cparser/} (51 modules: \tcode{Lowering}, \tcode{Native*}, \tcode{Access*}, \dots) & 4{,}123 & 21{,}595 & 26{,}621 & Pass~1 defs, $\InitOk$, untraced \& traced Thms.~\ref{thm:table-corr}, \ref{thm:source-denote-exact}, \ref{thm:lowering} \\
                   & \tcode{c1elim/} (7 modules: \tcode{DncC1*}, \tcode{Static}, \tcode{Denotation}, \tcode{Writer}) & 888 & 5{,}488 & 6{,}574 & Pass~2 (\tcode{CopyElim}), Lemma~\ref{lem:c1-static}, untraced \& traced Thm.~\ref{thm:c1elim} \\
                   & \tcode{immfold/} (5 modules: \tcode{DncImmFold*}, \tcode{Static}, \tcode{Writer}) & 466 & 1{,}825 & 2{,}367 & Pass~3 defs, untraced \& traced Thm.~\ref{thm:immfold} \\
                   & \tcode{deadelim/} (5 modules: \tcode{DncDeadElim*}, \tcode{Simulation}, \tcode{Correctness}) & 767 & 1{,}467 & 2{,}429 & Async.\ dead-PE pruning, Thms.~\ref{thm:dead-proj}, \ref{thm:dead-e2e} \\
\cmidrule{2-6}
                   & \emph{Subtotal (denotational, traced \& pruning compiler, 94 modules)} & \emph{8{,}413} & \emph{33{,}995} & \emph{44{,}292} & \\
\midrule
\textbf{Core total} & \textbf{105 core modules} & \textbf{17{,}703} & \textbf{54{,}673} & \textbf{75{,}951} & \textbf{Semantics, expressiveness \& compiler} \\
\midrule
\tcode{machine/}   & Machine \& serial invariants (57 modules) & 15{,}353 & 51{,}111 & 68{,}604 & Machine defs (Sec.~\ref{sec:machine}) \& queue invariants \\
\tcode{support}    & \tcode{wavelet.v} (1 module) & 1{,}498 & 5{,}497 & 7{,}246 & Witness commutation \& same-bank causal ordering (Thm.~\ref{thm:wavelet}) \\
\midrule
\textbf{Proof total} & \textbf{163 verified proof modules} & \textbf{34{,}554} & \textbf{111{,}281} & \textbf{151{,}801} & \textbf{Thms.~\ref{thm:covering-schedule}, \ref{thm:cover-iff}, \ref{thm:e2e-compiler}--\ref{thm:dead-e2e}} \\
\bottomrule
\end{tabular}%
}
\end{table}

\paragraph{Scope and modular proof effort}
All definitions, theorems, and compiler passes in Sections~\ref{sec:machine}
to~\ref{sec:compiler} are mechanized in Rocq~9.1 across 163 verified modules (151{,}801 lines).
Following standard proof-engineering metrics, Table~\ref{tab:mech} splits each layer into
non-blank specification lines (definitions and theorem statements), proof lines, and total
physical lines, comprising 34{,}554 specification lines and 111{,}281 proof lines ($3.2\times$
proof-to-specification ratio).
Nearly half of the development (57 machine and support modules, 68{,}604 lines, plus 7{,}246 lines
in \tcode{wavelet.v} for Theorem~\ref{thm:wavelet}) formalizes the full hardware PE instruction
set, 64-bit integer and floating-point operators, bounded-FIFO valid/ready handshakes, banked
memory, and queue invariants rather than an idealized calculus.
Once the queue-free semantics (\tcode{activation}, 16{,}297 lines) and relational-transport
framework (\tcode{math/}, 5{,}597 lines) are established, each optimization pass stays compact and
self-contained: \tcode{CopyElim} requires 888 specification and 5{,}488 proof lines,
\tcode{ImmFold} requires 466 and 1{,}825 lines, and \tcode{DeadElim} requires 767 and 1{,}467
lines, without revisiting queue invariants or concurrency lifting.

\paragraph{Formalization design choices}
Two representation choices keep the mechanization tractable at this scale.
First, Definition~\ref{def:math-den} defines region meanings relationally via Kleene least fixed
points $\bigcup_{n \ge 0} \Phi^n(\emptyset)$, so domain laws hold directly in \texttt{Prop}
(making Proposition~\ref{thm:dcpo} completely axiom-free).
For the composition and serial-adequacy proofs of Sections~\ref{sec:semantics}
and~\ref{sec:adequacy}, the mechanization bridges $\den{S}_O$ to an equivalent fuel-indexed
executable evaluator on PE records (\tcode{MpdActivationActor} and
\tcode{MpdActivationSchedule}), so straight-line and gate steps reduce by computation rather than
repeated existential elimination over intermediate frames.
Second, all four compiler passes (\tcode{Lower}, \tcode{CopyElim}, \tcode{ImmFold}, and
\tcode{DeadElim}) and static checks are implemented as total functions over list-based graph tables
and identifier maps, simplifying structural induction invariants while extracting directly to
OCaml.

\paragraph{Axioms, extraction, and trusted computing base}
All 163 verified modules contain no \texttt{Admitted} lemmas, introduce no custom axioms, and
pass standalone kernel checking via \tcode{coqchk} (together with two unverified Graphviz
DOT-printing and extraction modules in \tcode{dotemitter/}), with the artifact documentation
mapping each paper theorem to its exact Rocq declaration.
Running \texttt{Print Assumptions} on all top-level theorems (Theorems~\ref{thm:serial},
\ref{thm:cover-iff}, \ref{thm:e2e-compiler}, and~\ref{thm:dead-e2e}) reports only standard
classical axioms from the Rocq standard library: functional and propositional
extensionality and excluded middle with classical decidability in
\texttt{Prop}.
Because all compiler passes and checkers live purely in constructive \texttt{Type}, Rocq
extraction erases every \texttt{Prop} proof and classical axiom when generating OCaml code.
Furthermore, because Theorems~\ref{thm:e2e-compiler} and~\ref{thm:dead-e2e} connect source C
evaluation directly to schedule-free asynchronous hardware execution, our \emph{trusted computing
base} (TCB) excludes the
queue-free denotation, structured schedules, serial reference machine, circuit access logs, and
all four compiler passes.
Among our formal definitions, the TCB includes only the source C syntax, small-step semantics, and
bank-legality predicate (\tcode{CSyntax.v} and \tcode{CSmallStep.v}, 166 specification lines, plus
\tcode{DncSourceWriter.v}), and the target PE, bounded-FIFO, and asynchronous step rules
(\tcode{PEBase.v} and \tcode{NoCBase.v}, 930 specification lines, plus \tcode{SequentialStep.v}
and \tcode{wavelet.v}).
Outside Rocq~9.1 and \tcode{coqchk}, the unverified software stack consists of OCaml extraction
and runtime, a Rust parser from C to the source abstract syntax tree (AST) with static
array-to-bank mapping (discharging $\beta(p) = \beta_{\mathsf{addr}}(\mathsf{addr})$), the
760-line \tcode{dotemitter/} serializer (749 lines of Rocq DOT printing and an 11-line extraction
script) with its 509-line OCaml driver, and the downstream hardware synthesis and simulation tools
in Section~\ref{sec:eval-setup}.

\section{Experimental Evaluation}
\label{sec:eval}

We evaluate our extracted OCaml compiler on 13 C benchmarks across spatial FPGA synthesis and
temporal dataflow simulation (Section~\ref{sec:eval-setup}).
We first measure how much lowered circuit overhead each verified optimization pass eliminates
(Section~\ref{sec:eval-ablation}), and then compare execution cycles, FPGA LUT area, and
critical-path delay against an unverified LLVM-based dataflow compiler with and without loop memory
pipelining (Section~\ref{sec:eval-hw}).

\subsection{Target Backends and Experimental Setup}
\label{sec:application}
\label{sec:eval-setup}

Extracted to OCaml, our four-pass compiler (\tcode{Lower}, \tcode{CopyElim}, \tcode{ImmFold},
and \tcode{DeadElim}) and Graphviz DOT emitter generate bounded-FIFO dataflow circuits
($\kappa = 2$) in the Ariadne dataflow instruction set architecture (ISA)~\cite{Ariadne26}.
For every terminating, bank-legal source run, Theorem~\ref{thm:dead-e2e} guarantees that the
emitted circuit $G$ terminates without deadlock on Section~\ref{sec:pes}'s bounded-queue machine
and preserves final memory (and the scalar return value when exported) across all asynchronous
firing orders under $\kappa \ge 2$.
We compile 13 C kernels covering regular loop nests and irregular control- or memory-intensive
workloads from PolyBench/C~\cite{Pouchet12}, MachSuite~\cite{Reagen14}, and prior dynamic HLS
suites~\cite{Huang26,Josipovic18} (Table~\ref{tab:ablation}).

Following RedPanda's unified compilation flow~\cite{Huang26}, the same verified dataflow
graph $G$ serves as the input representation for two downstream hardware backends (trusted as part
of Section~\ref{sec:mech}'s external software stack):
\begin{itemize}
  \item \emph{Spatial FPGA synthesis and register-transfer level (RTL) simulation.}
    Realizing Section~\ref{sec:pes}'s machine model one-to-one, a parameterized
    Chisel~\cite{Bachrach12} generator translates $G$ into SystemVerilog with one hardware PE
    module per node of $G$ and one capacity-$\kappa$ FIFO per input port.
    Every circuit is simulated in Icarus Verilog against GCC~\tcode{-O2} reference outputs and
    synthesized in Vivado~2024.2 (in out-of-context mode, without I/O pin buffers) for a Xilinx
    Kintex UltraScale+ FPGA (\tcode{xcku5p-ffvb676-1-e}) at a 10.0\,ns (100\,MHz) clock target.
  \item \emph{Temporal CGRA/RDA simulation.}
    To test applicability to time-multiplexed reconfigurable arrays, Ariadne's backend
    mapper~\cite{Ariadne26} places and routes $G$ onto a $6\times 6\times 16$ Ariadne
    array ($6 \times 6$ PE array with $16$ configuration slots per PE), using local
    tags and interleaved switching in hardware to multiplex $G$'s nodes and queues onto shared
    physical resources on Ariadne's cycle-accurate simulator~\cite{Ariadne26}.
\end{itemize}

We compare the circuits produced by our four-pass compiler against an unverified LLVM-based
reimplementation of RedPanda~\cite{Huang26} targeting the same ISA under two configurations:
\tcode{RP-base}, which enforces per-bank loop permission chains like our compiler on all 13
kernels, and \tcode{RP-pipe}, which enables loop memory pipelining (overlapping loop memory
accesses across iterations without \ins{Philoop} permission back edges) on the 11 eligible kernels
marked $^{\dagger}$ in Tables~\ref{tab:hw-cycles} and~\ref{tab:hw-fpga}.

\subsection{Graph-Size Ablation Across Passes}
\label{sec:eval-ablation}

\begin{table}[t]
\centering
\caption{Lowered PE counts (excluding inline immediate operands) and directed wire counts across verified passes, alongside RedPanda sizes, \tcode{Ver/RP} ratios, and verified compile times. +\tcode{ImmFold} reports folded immediates (\tcode{Imms}), each removing one constant wire without changing the PE count. All stages pass GCC~\tcode{-O2} validation.}
\label{tab:ablation}
\footnotesize
\renewcommand{\arraystretch}{1.03}
\setlength{\tabcolsep}{3.5pt}
\resizebox{\textwidth}{!}{%
\begin{tabular}{@{}l rr rr r rr rr rr rr r@{}}
\toprule
 & \multicolumn{2}{c}{\textbf{\tcode{Lower}}} & \multicolumn{2}{c}{\textbf{+\tcode{CopyElim}}} & \multicolumn{1}{c}{\textbf{+\tcode{ImmFold}}} & \multicolumn{2}{c}{\textbf{+\tcode{DeadElim}}} & \multicolumn{2}{c}{\textbf{Red.\ (\%)}} & \multicolumn{2}{c}{\textbf{RedPanda}} & \multicolumn{2}{c}{\textbf{Ver/RP}} & \textbf{Time} \\
\cmidrule(lr){2-3}\cmidrule(lr){4-5}\cmidrule(lr){6-6}\cmidrule(lr){7-8}\cmidrule(lr){9-10}\cmidrule(lr){11-12}\cmidrule(lr){13-14}
\textbf{Kernel} & \textbf{PE} & \textbf{Edge} & \textbf{PE} & \textbf{Edge} & \textbf{Imms} & \textbf{PE} & \textbf{Edge} & \textbf{PE} & \textbf{Edge} & \textbf{PE} & \textbf{Edge} & \textbf{PE} & \textbf{Edge} & \textbf{(s)} \\
\midrule
\tcode{atax}       & 125 &  245 & 100 &  220 & 13 &  69 & 156 & 44.8 & 36.3 &  52 & 120 & 1.33$\times$ & 1.30$\times$ &   0.64 \\
\tcode{gemm}       & 198 &  384 & 147 &  333 & 17 &  97 & 229 & 51.0 & 40.4 &  68 & 165 & 1.43$\times$ & 1.39$\times$ &   2.62 \\
\tcode{2mm}        & 232 &  459 & 185 &  412 & 32 & 120 & 278 & 48.3 & 39.4 &  87 & 200 & 1.38$\times$ & 1.39$\times$ &   3.25 \\
\tcode{3mm}        & 316 &  623 & 249 &  556 & 45 & 153 & 356 & 51.6 & 42.9 & 122 & 280 & 1.25$\times$ & 1.27$\times$ &   6.36 \\
\tcode{covariance} & 259 &  512 & 208 &  461 & 40 & 118 & 269 & 54.4 & 47.5 &  91 & 208 & 1.30$\times$ & 1.29$\times$ &   3.09 \\
\tcode{spmv}       & 126 &  255 & 105 &  234 &  7 &  76 & 172 & 39.7 & 32.5 &  69 & 164 & 1.10$\times$ & 1.05$\times$ &   1.00 \\
\tcode{kmp}        & 474 &  993 & 432 &  951 & 28 & 317 & 697 & 33.1 & 29.8 & 285 & 686 & 1.11$\times$ & 1.02$\times$ &  47.66 \\
\tcode{nw}         & 875 & 1764 & 729 & 1618 & 67 & 417 & 917 & 52.3 & 48.0 & 321 & 757 & 1.30$\times$ & 1.21$\times$ & 137.22 \\
\tcode{mergesort}  & 381 &  764 & 307 &  690 & 26 & 168 & 375 & 55.9 & 50.9 & 182 & 439 & 0.92$\times$ & 0.85$\times$ &  13.00 \\
\tcode{viterbi}    & 417 &  814 & 333 &  730 & 46 & 225 & 502 & 46.0 & 38.3 & 170 & 395 & 1.32$\times$ & 1.27$\times$ &  16.66 \\
\tcode{histogram}  &  78 &  162 &  70 &  154 &  4 &  40 &  86 & 48.7 & 46.9 &  34 &  73 & 1.18$\times$ & 1.18$\times$ &   0.30 \\
\tcode{get\_tanh}  &  82 &  147 &  57 &  122 &  7 &  36 &  78 & 56.1 & 46.9 &  26 &  55 & 1.38$\times$ & 1.42$\times$ &   0.16 \\
\tcode{triangular} &  99 &  197 &  81 &  179 & 14 &  46 & 104 & 53.5 & 47.2 &  41 &  98 & 1.12$\times$ & 1.06$\times$ &   0.30 \\
\midrule
\textbf{Geomean}   &     &      &     &      &    &     &     & \textbf{49.3} & \textbf{42.4} &     &     & \textbf{1.23$\times$} & \textbf{1.20$\times$} & \textbf{3.07} \\
\bottomrule
\end{tabular}%
}
\end{table}

Table~\ref{tab:ablation} shows the circuit-size impact of our verified optimization passes
(\tcode{RP-base} and \tcode{RP-pipe} share identical sizes because loop memory pipelining only
rewires feedback edges~\cite{Huang26}).
Unoptimized lowering (\tcode{Lower}) alone emits $2.43\times$ as many PEs and $2.08\times$ as many
wires as RedPanda by geometric mean, and on \tcode{nw} emits 875~PEs (729 after \tcode{CopyElim}),
exceeding the 576-slot capacity of the $6 \times 6 \times 16$ Ariadne array.
Our three verified optimization passes eliminate 49.3\% of lowered PEs (over 50\% on 7 of the 13
kernels, up to 56.1\% on \tcode{get\_tanh}) and 42.4\% of wires: \tcode{CopyElim} removes 8.9\%
to 30.5\% of PEs, \tcode{ImmFold} inlines 4 to 67 constant operands while preserving the schedule
$S$, and \tcode{DeadElim} prunes the unused constant producers, dead exits, and dead subgraphs
(together cutting PEs by 37.2\% and wires by 36.2\% relative to +\tcode{CopyElim}).

Together, these passes reduce the size ratio against LLVM-based RedPanda from $2.43\times$ to
$1.23\times$ PEs and from $2.08\times$ to $1.20\times$ wires, shrinking \tcode{nw} to 417 mappable
PEs and producing a smaller graph than RedPanda on branch-heavy \tcode{mergesort} ($0.92\times$ PEs
and $0.85\times$ wires, where direct structured lowering plus global \tcode{DeadElim} avoids extra
LLVM control-flow merge gates).
The remaining $1.23\times$ difference comes from classical LLVM middle-end passes (common
subexpression elimination, loop-invariant code motion, and address simplification) applied by
RedPanda prior to dataflow lowering, whereas our compiler lowers directly from the source C AST.
Compile times average 3.07\,s by geometric mean (0.16\,s on \tcode{get\_tanh} to 137.22\,s on
875-PE \tcode{nw}), where superlinear runtime on the largest graphs reflects linear lookups over
Section~\ref{sec:mech}'s list-based tables ($O(|E|(|\mathcal{P}|+|E|))$ in
\tcode{CopyElim} and \tcode{ImmFold}, and up to $O(|\mathcal{P}|^2|E|)$ in
\tcode{DeadElim}), replaceable by balanced finite maps without altering the verified pass
algorithms.

\subsection{Execution Cycles and FPGA Synthesis Against RedPanda}
\label{sec:eval-hw}

\begin{table}[t]
\centering
\caption{Three-way cycle comparison across spatial HLS RTL and the 6$\times$6$\times$16 Ariadne CGRA. Under \tcode{RP-pipe}, the 11 kernels marked $^{\dagger}$ use loop memory pipelining, while the remaining two (\tcode{kmp}, \tcode{histogram}) fall back to \tcode{RP-base}.}
\label{tab:hw-cycles}
\footnotesize
\renewcommand{\arraystretch}{1.03}
\resizebox{\textwidth}{!}{%
\begin{tabular}{@{}l rr rr rr rr@{}}
\toprule
 & \multicolumn{4}{c}{\textbf{Spatial HLS Cycles}} & \multicolumn{4}{c}{\textbf{Temporal 6$\times$6$\times$16 Ariadne CGRA Cycles}} \\
\cmidrule(lr){2-5}\cmidrule(lr){6-9}
 & \multicolumn{2}{c}{\textbf{vs.\ \tcode{RP-base}}} & \multicolumn{2}{c}{\textbf{vs.\ \tcode{RP-pipe}}} & \multicolumn{2}{c}{\textbf{vs.\ \tcode{RP-base}}} & \multicolumn{2}{c}{\textbf{vs.\ \tcode{RP-pipe}}} \\
\cmidrule(lr){2-3}\cmidrule(lr){4-5}\cmidrule(lr){6-7}\cmidrule(lr){8-9}
\textbf{Kernel} & \textbf{Ver / Base} & \textbf{Ver/B} & \textbf{Pipe} & \textbf{Ver/P} & \textbf{Ver / Base} & \textbf{Ver/B} & \textbf{Pipe} & \textbf{Ver/P} \\
\midrule
\tcode{atax}$^{\dagger}$       & 2802 / 1974 & 1.42$\times$ & 1049 & 2.67$\times$ & 16787 / 10308 & 1.63$\times$ & 10153 & 1.65$\times$ \\
\tcode{gemm}$^{\dagger}$       & 2128 / 1677 & 1.27$\times$ &  654 & 3.25$\times$ & 15408 / 12745 & 1.21$\times$ & 10030 & 1.54$\times$ \\
\tcode{2mm}$^{\dagger}$        & 4737 / 4277 & 1.11$\times$ & 2850 & 1.66$\times$ & 32189 / 25850 & 1.25$\times$ & 30467 & 1.06$\times$ \\
\tcode{3mm}$^{\dagger}$        &  625 /  630 & 0.99$\times$ &  410 & 1.52$\times$ &  4284 /  3427 & 1.25$\times$ &  3970 & 1.08$\times$ \\
\tcode{covariance}$^{\dagger}$ & 1434 / 1242 & 1.15$\times$ &  885 & 1.62$\times$ &  7846 /  5971 & 1.31$\times$ &  5269 & 1.49$\times$ \\
\tcode{spmv}$^{\dagger}$       &  522 /  234 & 2.23$\times$ &  234 & 2.23$\times$ &  4643 /  1520 & 3.05$\times$ &  1794 & 2.59$\times$ \\
\tcode{kmp}                    &  291 /  110 & 2.65$\times$ &  110 & 2.65$\times$ &  3566 /  1452 & 2.46$\times$ &  1452 & 2.46$\times$ \\
\tcode{nw}$^{\dagger}$         & 3921 / 1281 & 3.06$\times$ & 1239 & 3.16$\times$ & 30036 / 15150 & 1.98$\times$ & 17055 & 1.76$\times$ \\
\tcode{mergesort}$^{\dagger}$  & 4015 / 2701 & 1.49$\times$ & 2058 & 1.95$\times$ & 38180 / 24407 & 1.56$\times$ & 25118 & 1.52$\times$ \\
\tcode{viterbi}$^{\dagger}$    &  334 /  168 & 1.99$\times$ &  149 & 2.24$\times$ &  2357 /  1274 & 1.85$\times$ &  1373 & 1.72$\times$ \\
\tcode{histogram}              &  442 /  393 & 1.12$\times$ &  393 & 1.12$\times$ &  3232 /  1192 & 2.71$\times$ &  1192 & 2.71$\times$ \\
\tcode{get\_tanh}$^{\dagger}$  & 2354 / 2346 & 1.00$\times$ &  345 & 6.82$\times$ &  4867 /  4182 & 1.16$\times$ &   950 & 5.12$\times$ \\
\tcode{triangular}$^{\dagger}$ &  428 /  429 & 1.00$\times$ &  285 & 1.50$\times$ &  3002 /  2607 & 1.15$\times$ &  2521 & 1.19$\times$ \\
\midrule
\textbf{Geomean} & & \textbf{1.46$\times$} & & \textbf{2.23$\times$} & & \textbf{1.64$\times$} & & \textbf{1.80$\times$} \\
\bottomrule
\end{tabular}%
}
\end{table}

\begin{table}[t]
\centering
\caption{Vivado~2024.2 FPGA synthesis (\tcode{xcku5p-ffvb676-1-e}, 100\,MHz target) across Verified, \tcode{RP-base}, and \tcode{RP-pipe} (configured as in Table~\ref{tab:hw-cycles}), reporting configurable logic block (CLB) LUTs, minimum clock period $T_{\min}$ (ns, with delay geomeans listing \tcode{Ver/B} and \tcode{Ver/P}), and execution latency ($\text{spatial cycles} \times T_{\min}$).}
\label{tab:hw-fpga}
\footnotesize
\renewcommand{\arraystretch}{1.03}
\resizebox{\textwidth}{!}{%
\begin{tabular}{@{}l rr rr rrr rr rr@{}}
\toprule
 & \multicolumn{4}{c}{\textbf{CLB LUTs}} & \multicolumn{3}{c}{\textbf{Critical-Path Delay (ns)}} & \multicolumn{4}{c}{\textbf{HLS Exec.\ Latency ($\mu$s)}} \\
\cmidrule(lr){2-5}\cmidrule(lr){6-8}\cmidrule(lr){9-12}
\textbf{Kernel} & \textbf{Ver / Base} & \textbf{Ver/B} & \textbf{Pipe} & \textbf{Ver/P} & \textbf{Ver} & \textbf{Base} & \textbf{Pipe} & \textbf{Ver / Base} & \textbf{Ver/B} & \textbf{Pipe} & \textbf{Ver/P} \\
\midrule
\tcode{atax}$^{\dagger}$       &  6791 /  6447 & 1.05$\times$ &  6454 & 1.05$\times$ &  7.62 &  7.18 &  7.59 &  21.36 / 14.18 & 1.51$\times$ &  7.96 & 2.68$\times$ \\
\tcode{gemm}$^{\dagger}$       &  7625 /  7858 & 0.97$\times$ &  7877 & 0.97$\times$ &  6.25 &  6.28 &  6.28 &  13.31 / 10.52 & 1.26$\times$ &  4.10 & 3.24$\times$ \\
\tcode{2mm}$^{\dagger}$        &  9524 /  9002 & 1.06$\times$ &  9228 & 1.03$\times$ &  7.34 &  7.11 &  7.25 &  34.75 / 30.39 & 1.14$\times$ & 20.66 & 1.68$\times$ \\
\tcode{3mm}$^{\dagger}$        & 11492 / 11602 & 0.99$\times$ & 11297 & 1.02$\times$ &  7.13 &  7.19 &  7.17 &   4.46 /  4.53 & 0.98$\times$ &  2.94 & 1.51$\times$ \\
\tcode{covariance}$^{\dagger}$ &  9392 /  9123 & 1.03$\times$ &  9263 & 1.01$\times$ &  7.18 &  6.60 &  6.87 &  10.30 /  8.19 & 1.26$\times$ &  6.08 & 1.70$\times$ \\
\tcode{spmv}$^{\dagger}$       & 11265 /  7531 & 1.50$\times$ &  7485 & 1.51$\times$ &  8.95 &  8.08 &  8.20 &   4.67 /  1.89 & 2.47$\times$ &  1.92 & 2.43$\times$ \\
\tcode{kmp}                    & 31710 / 30141 & 1.05$\times$ & 30141 & 1.05$\times$ & 19.39 & 21.70 & 21.70 &   5.64 /  2.39 & 2.36$\times$ &  2.39 & 2.36$\times$ \\
\tcode{nw}$^{\dagger}$         & 36881 / 35137 & 1.05$\times$ & 35145 & 1.05$\times$ & 30.74 & 21.11 & 21.45 & 120.52 / 27.05 & 4.46$\times$ & 26.58 & 4.53$\times$ \\
\tcode{mergesort}$^{\dagger}$  & 15927 / 17894 & 0.89$\times$ & 22284 & 0.71$\times$ & 12.50 & 10.79 & 10.53 &  50.17 / 29.14 & 1.72$\times$ & 21.67 & 2.31$\times$ \\
\tcode{viterbi}$^{\dagger}$    & 23258 / 24308 & 0.96$\times$ & 24705 & 0.94$\times$ & 14.65 & 13.77 & 13.48 &   4.89 /  2.31 & 2.11$\times$ &  2.01 & 2.44$\times$ \\
\tcode{histogram}              &  4489 /  4356 & 1.03$\times$ &  4356 & 1.03$\times$ & 11.02 & 11.02 & 11.02 &   4.87 /  4.33 & 1.12$\times$ &  4.33 & 1.12$\times$ \\
\tcode{get\_tanh}$^{\dagger}$  &  7232 /  7029 & 1.03$\times$ &  7048 & 1.03$\times$ & 11.08 & 11.08 & 11.08 &  26.09 / 26.00 & 1.00$\times$ &  3.82 & 6.82$\times$ \\
\tcode{triangular}$^{\dagger}$ &  3478 /  3599 & 0.97$\times$ &  3625 & 0.96$\times$ &  5.87 &  5.76 &  5.87 &   2.51 /  2.47 & 1.02$\times$ &  1.67 & 1.50$\times$ \\
\midrule
\textbf{Geomean} & & \textbf{1.04$\times$} & & \textbf{1.02$\times$} & \multicolumn{3}{c}{\textbf{1.06$\times$ / 1.05$\times$}} & & \textbf{1.55$\times$} & & \textbf{2.34$\times$} \\
\bottomrule
\end{tabular}%
}
\end{table}

Across all 13 kernels and all three evaluated configurations (Verified, \tcode{RP-base}, and
\tcode{RP-pipe}), both spatial SystemVerilog simulation and Ariadne array simulation match
GCC~\tcode{-O2} outputs with zero mismatches and zero deadlocks, and all Vivado syntheses finish
with zero critical warnings.

In execution cycles (Table~\ref{tab:hw-cycles}), under matching per-bank memory ordering
(\tcode{RP-base}), our verified circuits match \tcode{RP-base} within 1\% in spatial cycles on
\tcode{3mm} ($0.99\times$), \tcode{get\_tanh} ($1.00\times$), and \tcode{triangular}
($1.00\times$) and within 15\% on \tcode{2mm} and \tcode{covariance}, averaging $1.46\times$
spatial cycles and $1.64\times$ temporal array cycles overall due to longer unoptimized scalar and
address chains on irregular kernels (\tcode{nw}, \tcode{kmp}, \tcode{spmv}, and \tcode{viterbi},
Section~\ref{sec:eval-ablation}).
Enabling loop memory pipelining in \tcode{RP-pipe} raises the spatial ratio to $2.23\times$
overall ($2.34\times$ on the 11 pipelined kernels), peaking at $6.82\times$ on \tcode{get\_tanh}
where cross-iteration memory accesses dominate the loop critical path, while slot
time-multiplexing and single-port bank serialization on the $6\times 6\times 16$ array
dampen this ratio to $1.80\times$ ($1.69\times$ on the 11 pipelined kernels).

In Vivado~2024.2 FPGA synthesis (Table~\ref{tab:hw-fpga}), our verified circuits average
$1.04\times$ CLB LUTs and $1.06\times$ critical-path delay against \tcode{RP-base} ($1.02\times$
LUTs and $1.05\times$ delay against \tcode{RP-pipe}), matching or using fewer LUTs than RedPanda
on 5 of the 13 kernels (\tcode{gemm}, \tcode{3mm}, \tcode{mergesort}, \tcode{viterbi}, and
\tcode{triangular}) and yielding $1.55\times$ and $2.34\times$ HLS execution latency ($2.50\times$
on the 11 pipelined kernels).
Critical-path delay stays within $1.16\times$ on 12 of the 13 kernels, rising to $1.46\times$ only
on 417-PE \tcode{nw} due to routing congestion from extra PEs and wires.
Similarly, LUT area stays within $1.06\times$ on every kernel except \tcode{spmv} ($1.50\times$),
where Vivado implements the scratchpad in logic LUTs (0 block RAMs (BRAMs)) for Verified versus
4.0 dedicated BRAMs for RedPanda, whereas the opposite BRAM allocation (4.0 vs.\ 0 BRAMs) favors
Verified on \tcode{viterbi} and on \tcode{RP-pipe} \tcode{nw} and \tcode{mergesort}.

\section{Related Work}
\label{sec:related}

\paragraph{Dataflow execution models and stream semantics}
\looseness=-1
Token-firing dataflow models began with static architectures that allow at most one token per
wire via acknowledgment signals~\cite{Dennis74} and tagged-token architectures that support
re-entrant loops by matching dynamic iteration tags in associative memory~\cite{ArvindNikhil90}.
Modern dynamically scheduled HLS and dataflow
accelerators~\cite{Gobieski22,Josipovic18,Kong25,Ariadne26} avoid associative tag-matching
hardware by buffering untagged tokens in point-to-point bounded FIFO queues with local valid/ready
back-pressure~\cite{CarloniEtAl2001,CortadellaEtAl2006}.
Semantically, Kahn process networks model deterministic operators over unbounded FIFO channels as
continuous functions on finite and infinite token streams~\cite{Kahn74,KahnMacQueen1977}, with actor-firing
operational realizations~\cite{LeeMatsikoudis2009,LeeParks95,LynchStark89} and a Coq
formalization~\cite{PaulinMohring2009}.
Nondeterministic extensions use causal scenario and trace
sets~\cite{BrockAckerman81,Broy87,Jonsson94,Russell89} or relational stream
models~\cite{Hildebrandt03,PanangadenShanbhogue92}, algebraic models represent feedback wires via
cyclic stream operators~\cite{DiLavore22,Joyal96,Stark92,Stefanescu00}, and Interaction Trees
(ITrees)~\cite{Xia20} represent recursive, effectful programs in Coq as potentially infinite trees
of external events equated by observable behavior.
None of these models directly captures finite-queue back-pressure (where a full downstream FIFO
stalls upstream PEs and can deadlock cycles), shared banked memory, or loop headers
(\ins{Philoop}) with persistent phase bits, and tracking bounded queue contents inside stream or
event-tree states re-couples subcircuits globally.
For single-activation kernels that drain to a clean reset, Section~\ref{sec:semantics} eliminates
queues and internal gate phases from the semantic state without stream histories or coinduction:
under capacity $\kappa \ge 2$, each structured region denotes a
single-valued port-and-memory relation (partial function) that supports local
subcircuit substitution (including compositional loop-body fixed-point decomposition,
Theorem~\ref{thm:loop}, cf.~\cite{AbramskyJung94,Bekic84}) and is bidirectionally adequate
for bounded-FIFO serial execution.

\paragraph{Bounded-buffer scheduling, synchronous languages, and SSA}
Marked graphs~\cite{Commoner71} and synchronous dataflow (SDF)~\cite{LeeMesserschmitt1987} use
token-conservation equations to synthesize bounded-buffer schedules when firing rates are fixed at
compile time, and dynamic extensions~\cite{BuckLee1993,Parks1995} analyze bounded-memory execution
for data-dependent switches, but neither provides compositional functional semantics for
shared-memory imperative code or variable-latency handshakes.
Synchronous languages such as Lustre~\cite{Caspi87} and its Coq-verified compiler
V\'elus~\cite{Bourke17} compile stream equations into sequential imperative code under a global
logical clock, rather than targeting asynchronous hardware with local queue back-pressure.
At the gate level, our control PEs correspond to gated SSA's $\mu$, $\eta$, and $\gamma$
operators~\cite{CytronEtAl1991,OttensteinBallanceMaccabe1990,TuPadua1995}, and verified SSA
middle-ends such as CompCertSSA~\cite{Barthe14} reason locally over software $\phi$-nodes.
Unlike software $\phi$-nodes, which update scalar registers instantaneously without buffering,
hardware \ins{Philoop} PEs buffer back-edge tokens in bounded FIFOs and retain phase bits
$\lambda \in \{0, 1\}$ across iterations.
Using structured schedules as a compile-time proof index with capacity-two snapshots imposes no
static rate or global clock at runtime, and Section~\ref{sec:expressiveness} proves that a
connected, normally wired resetting circuit admits a covering schedule if and only if it avoids
three local controller obstructions (Theorem~\ref{thm:cover-iff}).

\paragraph{Verified hardware design and statically scheduled HLS}
\looseness=-1
Hardware verification frameworks in Coq such as Kami~\cite{Choi17} and
K\^oika~\cite{Bourgeat20} specify circuits directly as state-update rules that execute atomically
one at a time, proving that low-level RTL implements a higher-level hardware specification rather
than compiling sequential C programs.
In high-level synthesis, Vericert~\cite{Herklotz21} extends CompCert~\cite{Leroy09} to compile C
into Verilog by assigning operations to states of a central finite-state machine (FSM) and proving
step-by-step operational simulation.
Because a central FSM fixes a compile-time cycle schedule, it stalls entire blocks on
variable-latency accesses, whereas our compiler lowers sequential multi-bank C into distributed
dataflow circuits~\cite{Gobieski22,Josipovic18,Kong25,Ariadne26,Nowatzki14} whose PEs pipeline
asynchronously via local FIFO handshakes.

\paragraph{Verification of dynamically scheduled dataflow circuits}
\looseness=-1
Recent mechanized work on dynamic dataflow circuits uses operational reasoning over more
restricted settings.
A Coq formalization of asynchronous dataflow circuits~\cite{LawDemangeBlazy2025} proves that
execution is deterministic, but assumes unbounded queues without back-pressure, banked memory, or
compiler passes.
FlowCert~\cite{Lin24} checks individual compiled CGRA graphs by tracking memory-ownership tokens on
operational states to rule out races, validating one compiled circuit per run rather than proving
compiler passes correct once for all inputs, and does not verify multi-pass graph optimizations.
ElasticMiter~\cite{ElakhrasEtAl2025} checks isolated circuit rewrites by running a model checker on
a combined circuit pairing the old and new subgraphs, and Graphiti~\cite{HerklotzEtAl2026} proves
operational trace inclusion for dynamically reordered memory accesses, both verifying standalone
circuit transformations rather than C-to-hardware compilation or compositional denotations.
Wavelet~\cite{LinEtAl2026} verifies lowering in Lean from a functional intermediate representation
(IR), whose type system restricts each memory-permission token to single use, to asynchronous
dataflow under a single clean-reset invocation.
However, Wavelet does not compile imperative C loops over shared banked memory, models unbounded
channels without back-pressure, and proves lowering by operational simulation over channel states
while leaving post-linking graph optimizations unverified.
Thus prior mechanized work on dynamic dataflow either checks one compiled circuit or local rewrite
at a time, or simulates global channel states over unbounded queues without verifying post-lowering
graph optimizations.
By separating queue-free functional equivalence from bounded-queue concurrency lifting (adapting
Wavelet's commutation proof in Theorem~\ref{thm:wavelet}), we verify imperative C lowering and
structure-preserving optimizations by structural induction without tracking queues or
interleavings, while guaranteeing deadlock-free execution preserving final memory and results
across all asynchronous firing orders on finite ($\kappa \ge 2$) queues.

\section{Conclusion}
\label{sec:concl}

\looseness=-1
Modular pass proofs require isolated subcircuit meanings, yet bounded-FIFO back-pressure,
stateful control gates, and banked memory couple each subcircuit to surrounding buffer space and
firing orders.
For terminating single-activation kernels that start with empty queues and finish in a clean reset,
we evaluate functional behavior along a structured serial schedule and prove bounded-queue
concurrency lifting separately.
Under queue capacity at least two, a pre-group loop-header snapshot and phase-reset invariants
eliminate FIFO queues and internal control bits from the semantic state while preserving
bidirectional equivalence with bounded-FIFO serial execution, so each subcircuit denotes a partial
function on boundary ports and memory and supports local subcircuit substitution.
Structured schedules are not limited to compiler outputs: under uniform clean reset,
finite queue capacity excludes cyclic dependencies among loops, so any connected, normally wired
circuit admits a covering schedule if and only if it avoids three local controller
obstructions.
In Rocq~9.1 without custom axioms, we verify multi-bank C lowering and structure-preserving
optimizations on the queue-free semantics alongside ordered memory logs, lift bank-legal runs to
deadlock-free asynchronous execution, and verify dead-PE elimination by trace projection,
eliminating 49.3\% of lowered PEs across 13 C benchmarks and
averaging within 4\% of an unverified LLVM-based baseline in synthesized FPGA LUT area.

Three extensions build directly on this framework.
First, to close the cycle gap observed in our evaluation, classical scalar optimizations (such as
common subexpression elimination and loop-invariant code motion) can be verified directly on our
source or queue-free representations, while verified loop memory pipelining leaves the queue-free
serial denotation unchanged and refines the concurrency-lifting contract from bank-level to
address-level conflict ordering.
Second, to shrink the external TCB, our compiler can be connected upstream to a verified C
frontend (such as CompCert Clight) with verified bank-partitioning analysis, and downstream to
verified SystemVerilog RTL generation and spatial-to-temporal array mapping.
Third, lifting our port-interface operators from single values to finite or infinite sequences
would extend compositional verification beyond terminating single activations to non-terminating
reactive streaming kernels.

\paragraph*{Data-Availability Statement}
The Rocq~9.1 mechanization, extracted OCaml compiler, benchmark suite, and hardware
synthesis and simulation scripts are available at
\url{https://github.com/SoftwareDefinedChipTHU/TheAriadneProject}.

\paragraph*{Disclosure of Generative AI Use}
The authors used generative AI tools only to assist with drafting routine Rocq proof
scripts, evaluation scripts, and manuscript language editing. All semantic
designs, theorem statements, proof architectures, and experimental analyses
were conceived and authored by the authors, and every mechanized theorem is
independently kernel-checked by Rocq~9.1 (\tcode{coqchk}) without axioms beyond
standard classical logic. The authors take full responsibility for the project.

\bibliographystyle{ACM-Reference-Format}
\bibliography{references}

\clearpage
\appendix
\section{Deferred Proofs for Section~\ref{sec:semantics}}
\label{app:semantics}

\begin{proof}[Proof of Proposition~\ref{thm:dcpo}]
\looseness=-1
For the first part, $\emptyset \in \Dom^{X,Y}$ is the least element under $\subseteq$.
Let $\mathcal{F} = \{R_i\}_{i \in I} \subseteq \Dom^{X,Y}$ be a directed family.
To show that $\bigcup_{i \in I} R_i$ is the least upper bound of $\mathcal{F}$ in $\Dom^{X,Y}$,
it suffices to verify single-valuedness.
If $(x, y_1), (x, y_2) \in \bigcup_{i \in I} R_i$, then $(x, y_1) \in R_{i_1}$ and
$(x, y_2) \in R_{i_2}$ for some $i_1, i_2 \in I$.
Since $\mathcal{F}$ is directed, some $u \in I$ satisfies $R_{i_1} \cup R_{i_2} \subseteq R_u$, so
single-valuedness of $R_u$ forces $y_1 = y_2$.
Hence $\bigcup_{i \in I} R_i \in \Dom^{X,Y}$.

For the second part, we first prove by structural induction on $S$ that
$\mathcal{M}_{\mathcal{E}_G}\den{S}$ is single-valued and therefore belongs to
$\Dom^{\mathsf{Frame}, \mathsf{Frame}}$.
Relational composition~$(;)$ preserves single-valuedness, and determinism of the PE firing rules
in Table~\ref{tab:pe-rules} makes every atomic step $\mathsf{atom}_{\mathcal{E}_G}(p)$,
sequential group $\mathsf{group}_{\mathcal{E}_G}(\vec p)$, and snapshot header group
$\mathsf{phi\_group}_{\mathcal{E}_G}(\vec\phi)$ single-valued.
We proceed by cases on $S$ in Definition~\ref{def:math-den}:
\begin{itemize}
  \item \emph{Empty schedule ($\nil$).}
    $\mathcal{M}_{\mathcal{E}_G}\den{\nil} = \mathrm{id}$ is single-valued.
  \item \emph{Single PE ($p\,; S'$).}
    $\mathcal{M}_{\mathcal{E}_G}\den{p\,; S'} = \mathsf{atom}_{\mathcal{E}_G}(p) ; \mathcal{M}_{\mathcal{E}_G}\den{S'}$
    composes two single-valued relations by the induction hypothesis on $S'$.
  \item \emph{Loop ($\Loop(\vec\phi, B, c, \vec{\mathit{lo}})\,; S'$).}
    By the induction hypothesis, $T = \mathcal{M}_{\mathcal{E}_G}\den{B}$ and
    $\mathcal{M}_{\mathcal{E}_G}\den{S'}$ are single-valued.
    Write $\Phi = \Phi_{\mathcal{E}_G, T, c, \vec{\mathit{lo}}, \vec\phi}$.
    We show by induction on $n \in \mathbb{N}$ that each Kleene iterate
    $\Phi^n(\emptyset)$ is single-valued.
    The base case $\Phi^0(\emptyset) = \emptyset$ is immediate.
    For $n + 1$, assume $K = \Phi^n(\emptyset)$ is single-valued and
    $\Phi(K)(\gamma, \gamma_{\mathsf{f}})$ holds.
    Single-valuedness of $T$, $\mathsf{atom}_{\mathcal{E}_G}(c)$,
    $\mathsf{group}_{\mathcal{E}_G}(\vec{\mathit{lo}})$, and
    $\mathsf{phi\_group}_{\mathcal{E}_G}(\vec\phi)$ uniquely determines the intermediate frames
    $\gamma_B, \gamma_c, \gamma_{\mathsf{lo}}, \gamma'$ and the branch decision
    $d = v_{\gamma_c}(c, 0)$ from $\gamma$.
    If $d = 0$, then $\gamma_{\mathsf{f}} = \gamma'$ is unique, and if $d \neq 0$, then
    single-valuedness of $K$ uniquely determines $\gamma_{\mathsf{f}}$ from $\gamma'$.
    Thus $\Phi^{n+1}(\emptyset) \in \Dom^{\mathsf{Frame}, \mathsf{Frame}}$.
    Since $\Phi$ is monotone and Scott-continuous, $\{\Phi^n(\emptyset)\}_{n \in \mathbb{N}}$
    forms an ascending chain in $\Dom^{\mathsf{Frame}, \mathsf{Frame}}$, so its union
    $\mathsf{loop\_sem}_{\mathcal{E}_G}(T, c, \vec{\mathit{lo}}, \vec\phi) = \lfp(\Phi) = \bigcup_{n \ge 0} \Phi^n(\emptyset)$
    belongs to $\Dom^{\mathsf{Frame}, \mathsf{Frame}}$ by the first part.
    Composing with $\mathsf{phi\_group}_{\mathcal{E}_G}(\vec\phi)$ and
    $\mathcal{M}_{\mathcal{E}_G}\den{S'}$ places
    $\mathcal{M}_{\mathcal{E}_G}\den{\Loop(\vec\phi, B, c, \vec{\mathit{lo}})\,; S'}$ in
    $\Dom^{\mathsf{Frame}, \mathsf{Frame}}$.
  \item \emph{Conditional ($\If(c, \vec{\mathit{st}}, \vec{\mathit{rv}}, S_{\mathsf{t}}, S_{\mathsf{f}}, \vec\psi)\,; S'$).}
    From any input frame $\gamma$, single-valuedness of $\mathsf{atom}_{\mathcal{E}_G}(c)$ and
    $\mathsf{group}_{\mathcal{E}_G}(\vec{\mathit{st}} \cdot \vec{\mathit{rv}})$
    uniquely determines $\gamma_c$, the decision $d = v_{\gamma_c}(c, 0)$, and
    $\gamma_{\mathsf{r}}$.
    This $d$ selects a unique arm $S^d \in \{S_{\mathsf{t}}, S_{\mathsf{f}}\}$, after which the
    induction hypothesis on $S^d$, single-valuedness of $\mathsf{group}_{\mathcal{E}_G}(\vec\psi)$,
    and the induction hypothesis on $S'$ uniquely determine $\gamma_{\mathsf{b}}$,
    $\gamma_{\mathsf{m}}$, and $\gamma'$.
\end{itemize}
Finally, Eq.~\eqref{eq:region-math} obtains $\den{S}_O$ from $\mathcal{M}_{\mathcal{E}_G}\den{S}$
by pre-composing with $(v, M) \mapsto (v|_{\bnd(S)}, M, \omega_0)$ and post-composing with
$\gamma' \mapsto (v_{\gamma'}|_O, M_{\gamma'})$.
Both maps are deterministic and preserve single-valuedness and directed unions, so
$\den{S}_O \in \Dom$.
Replacing each $\lfp(\Phi)$ in Definition~\ref{def:math-den} by $\Phi^n(\emptyset)$ yields an
ascending chain of finite approximations in $\Dom$ whose union equals $\den{S}_O$ by Scott
continuity of relational composition, conditional selection, and interface projection.
\end{proof}

\begin{proof}[Proof of Lemma~\ref{lem:ctx}]
For~(1), consider first an atomic step $\mathsf{atom}_{\mathcal{E}_G}(p)(\gamma_1, \gamma_1')$
with $p \in U$.
Since $\gamma_1 \equiv_U \gamma_2$, frame $\gamma_2$ has the same memory, control bit
$\omega(p)$, and inputs $\inp(v, p)(r)$ as $\gamma_1$.
By determinism of Table~\ref{tab:pe-rules}, a matching step
$\mathsf{atom}_{\mathcal{E}_G}(p)(\gamma_2, \gamma_2')$ produces identical memory, outputs on
$p$, and successor bit $\omega(p)$ while leaving all other PEs untouched.
Every PE in $U$ reading from $p$ sees the same updated output and all other inputs to $U$ are
unchanged, giving $\gamma_1' \equiv_U \gamma_2'$.
For a header group $\vec\phi \subseteq U$, each header $\phi_i \in \vec\phi$ reads port~$1$ from
the pre-group valuation, which agrees across $\gamma_1$ and $\gamma_2$ because $\phi_i \in U$,
and reads ports~$0$ and~$2$ from the current valuation, so repeated single-step preservation
lifts to $\mathsf{phi\_group}_{\mathcal{E}_G}(\vec\phi)$.

\looseness=-1
Structural induction on $S$ with $\own(S) \subseteq U$ then proves~(1), with the symmetric
direction following by exchanging $\gamma_1$ and $\gamma_2$.
The case $\nil$ is immediate, and $p\,; S'$ follows from single-step preservation and the
induction hypothesis on $S'$.
For $\If(c, \vec{\mathit{st}}, \vec{\mathit{rv}}, S_{\mathsf{t}}, S_{\mathsf{f}}, \vec\psi)\,; S'$,
firing $c$ and $\vec{\mathit{st}} \cdot \vec{\mathit{rv}}$ preserves $\equiv_U$ and
yields the same decision $d$, so both runs enter the same arm $S^d$, and the induction
hypothesis on $S^d$, group preservation on $\vec\psi$, and the induction hypothesis on $S'$
conclude.
For $\Loop(\vec\phi, B, c, \vec{\mathit{lo}})\,; S'$, header-group preservation matches the
entry firing of $\vec\phi$.
Writing $\Phi = \Phi_{\mathcal{E}_G, \mathcal{M}_{\mathcal{E}_G}\den{B}, c, \vec{\mathit{lo}}, \vec\phi}$,
induction on $n \in \mathbb{N}$ shows that $\Phi^n(\emptyset)$ preserves $\equiv_U$:
the case $n = 0$ is vacuous, and for $n + 1$ the structural induction hypothesis on $B$
preserves $\equiv_U$, after which $c$, $\vec{\mathit{lo}}$, and $\vec\phi$ preserve
$\equiv_U$ with identical decision $d$, either exiting when $d = 0$ or completing the remaining
iterations by the inner induction hypothesis on $\Phi^n(\emptyset)$.
Taking the union over $n$ covers $\mathsf{loop\_sem}$, and the structural induction hypothesis on
$S'$ concludes.

For~(2), take any $q \in \own(S)$ and input port $r$ with $(s, j) = \src(q, r)$.
If $s \in \own(S) \subseteq U$, then $v_{\gamma_1}(s, j) = v_{\gamma_2}(s, j)$ by agreement on
$U$.
Otherwise $s \notin \own(S)$, so $(s, j) \in \bnd(S)$ and
$v_{\gamma_1}(s, j) = v_{\gamma_2}(s, j)$ by agreement on $\bnd(S)$.
Together with equal memory and agreement on $\omega$ and $v$ over $\own(S) \subseteq U$, this
gives $\gamma_1 \equiv_{\own(S)} \gamma_2$.
\end{proof}

\begin{proof}[Proof of Theorem~\ref{thm:seq-if}]
Each step below is an equivalence, establishing both inclusions.
For~(1), structural induction on $S_1$ and associativity of relational composition give
$\mathcal{M}_{\mathcal{E}_G}\den{S_1 \cdot S_2} = \mathcal{M}_{\mathcal{E}_G}\den{S_1} ; \mathcal{M}_{\mathcal{E}_G}\den{S_2}$,
so $\mathcal{M}_{\mathcal{E}_G}\den{S_1 \cdot S_2}(\gamma_0, \gamma')$ holds iff
$\mathcal{M}_{\mathcal{E}_G}\den{S_1}(\gamma_0, \gamma_{\mathsf{m}})$ and
$\mathcal{M}_{\mathcal{E}_G}\den{S_2}(\gamma_{\mathsf{m}}, \gamma')$ hold for some
intermediate frame $\gamma_{\mathsf{m}}$.
Let $\gamma_0 = \start_{S_1 \cdot S_2}(v, M)$.
Because $\NoBack(S_1, S_2)$ ensures $I_1 \subseteq I$, restricting $v$ to $I_1$ matches
$(v|_I)|_{I_1}$.
By Lemma~\ref{lem:ctx} and single-valuedness (Proposition~\ref{thm:dcpo}),
$\gamma_{\mathsf{m}}$ exists iff there is a unique $\gamma_1$ with
$\mathcal{M}_{\mathcal{E}_G}\den{S_1}(\start_{S_1}(v|_{I_1}, M), \gamma_1)$, in which case
$\gamma_{\mathsf{m}} \equiv_{\own(S_1)} \gamma_1$.
Set $w_1 = v_{\gamma_1}|_{X_1}$, $M' = M_{\gamma_1}$, and $v_1 = v|_I \rhd_{X_1} w_1$.
By Lemma~\ref{lem:frame}, every PE in $\own(S_2)$ still has $\omega = 0$ and undefined outputs
in $\gamma_{\mathsf{m}}$.
For any port $(s, j) \in I_2$, either $s \in \own(S_1)$, so $(s, j) \in X_1$ and
$v_{\gamma_{\mathsf{m}}}(s, j) = w_1(s, j) = v_1(s, j)$, or $s \notin \own(S_1)$, so
$(s, j) \in I \setminus X_1$ and $v_{\gamma_{\mathsf{m}}}(s, j) = v(s, j) = v_1(s, j)$.
Hence $v_1|_{I_2} = v_{\gamma_{\mathsf{m}}}|_{I_2}$.
By Lemma~\ref{lem:ctx} and single-valuedness again, $\gamma'$ exists iff there is a unique
$\gamma_2$ with $\mathcal{M}_{\mathcal{E}_G}\den{S_2}(\start_{S_2}(v_1|_{I_2}, M'), \gamma_2)$,
in which case $\gamma' \equiv_{\own(S_2)} \gamma_2$.
Setting $w_2 = v_{\gamma_2}|_{X_2}$ and using $X_1 \cap X_2 = \emptyset$,
Lemma~\ref{lem:frame} equates $v_{\gamma'}(p, j)$ on every $(p, j) \in O$ with $w_2(p, j)$ on
$X_2$, with $w_1(p, j)$ on $X_1$, and with $v|_I(p, j)$ elsewhere, giving
$v_{\gamma'}|_O = (v_1 \rhd_{X_2} w_2)|_O$ as in Eq.~\eqref{eq:seq}.

For~(2), starting from $\start_{S_{\mathsf{if}}}(v, M) = (v|_{I_{\mathsf{if}}}, M, \omega_0)$,
Definition~\ref{def:math-den} evaluates $\mathsf{pre} = c\,;\vec{\mathit{st}}\,;\vec{\mathit{rv}}\,;\nil$
to obtain decision $d$, runs only $S^d$, and runs $\mathsf{join} = \vec\psi\,;\nil$, which
coincides with $\mathcal{M}_{\mathcal{E}_G}\den{\mathsf{pre} \cdot S^d \cdot \mathsf{join}}$
under that $d$.
Because $\mathsf{pre}$, $S^d$, and $\mathsf{join}$ have pairwise disjoint PE sets and no
backward wires across stages or from the untaken arm, applying part~(1) twice at input
$v|_{I_{\mathsf{if}}}$ decomposes $\den{\mathsf{pre} \cdot S^d \cdot \mathsf{join}}_O$ into
$\den{\mathsf{pre}}_{X_{\mathsf{p}}}$, $\den{S^d}_{X^d}$, and $\den{\mathsf{join}}_{X_{\psi}}$.
By Lemma~\ref{lem:frame}, $(c, 0)$ retains value $d$ across $S^d$, and all output ports of
the untaken arm remain undefined until \ins{Phibranch} ignores them in $\mathsf{join}$,
while ports in $X_{\mathsf{p}}$ outside $I^d \cup I_{\psi} \cup O$ drop out under restriction.
Since $O \subseteq \own(S_{\mathsf{if}}) \times \mathbb{N}$ makes $v|_{I_{\mathsf{if}}}$
undefined on $O$, unfolding the two sequential patches with
$v_1 = v|_{I_{\mathsf{if}}} \rhd_{X_{\mathsf{p}}} u$ and $v_2 = v_1 \rhd_{X^d} w_{\mathsf{a}}$
yields Eq.~\eqref{eq:ifop}.
\end{proof}

\section{Deferred Proof for Section~\ref{sec:adequacy}}
\label{app:adequacy}

\begin{proof}[Proof of Theorem~\ref{thm:serial}]
Before proving parts~(1)--(3), we establish stack-depth splitting for nested frames and
preservation of $\AG$ across single steps and header groups.

\emph{Stack-depth splitting.}
Suppose a serial run $C_{\mathsf{e}} \tser^* C'$ of length $K$ starts at a configuration
$C_{\mathsf{e}}$ where a child frame $F_c$ sits above $F$, so the stack depth (the
$1$-based position of a frame from the bottom of the continuation stack) satisfies
$\mathrm{depth}(F_c) > \mathrm{depth}(F)$, and $F$ finishes at $C'$ without finishing earlier.
Because a frame is finished only when it is the active top frame, $F$ cannot finish while $F_c$
remains on the stack.
The run must therefore first reach a configuration $C_{\mathsf{r}}$ where $F_c$ finishes, forming
$\Seg_{F_c}(C_{\mathsf{e}}, C_{\mathsf{r}})$ of length $N_1$.
At $C_{\mathsf{r}}$, $F_c$ is still on top of the stack, so $C_{\mathsf{r}} \neq C'$ and popping
$F_c$ takes one deterministic step $C_{\mathsf{r}} \tser C_{\mathsf{p}}$ without altering $G$ or
$D_H$.
Consequently, $N_1 < K$ and the post-pop suffix $C_{\mathsf{p}} \tser^* C'$ has length
$K - N_1 - 1 < K$.

\emph{Step and header-group preservation of $\AG$.}
Suppose $C$ is reachable, $\AG(C, U, \gamma)$ holds, and the next scheduled PE $q \in U$ lies
outside a header group.
By $\WS$, $q$ is not a \ins{Start}, so clause~(2) of Definition~\ref{def:agree} ensures that
$q$'s instruction, arities, and immediate operand in $C$ match $G$ and its loop phase $\lambda$
equals $\omega_\gamma(q)$ when $q$ is a \ins{Philoop}.
For every input port $r$ consumed by $q$ with $\src(q, r) = (s, j)$, Lemma~\ref{lem:heads}(1)
gives $s \in \fe(C)$ and a singleton queue $[x]$ with
$x = \rval_C(s, j) = v_\gamma(s, j)$ by clause~(3).
By Step~1 of Lemma~\ref{lem:heads}, every outgoing wire from $q$ is empty before $q$ fires, so
every downstream queue has room under $\kappa \ge 2$.
Thus $q$ is enabled in $C$ and reads the same inputs as $\mathsf{atom}_{\mathcal{E}_G}(q)$ on
$\gamma$.
By clause~(1) and Table~\ref{tab:pe-rules}, $C \tser C'$ and the unique frame step
$\mathsf{atom}_{\mathcal{E}_G}(q)(\gamma, \gamma')$ perform the same memory update, emit the
same outputs on $q$, and update $\lambda$ and $\omega(q)$ identically while leaving all other
PEs and histories unchanged, preserving clauses~(1) and~(2).
On each output port $j$ of $q$, a non-$\bot$ value appends to $D_H(q, j)$, equates
$v_{\gamma'}(q, j) = \rval_{C'}(q, j)$, and places $q \in \fe(C')$, whereas $\bot$ leaves
$D_H(q, j)$ and $v(q, j)$ unchanged, preserving clauses~(3) and~(4).

For a header group $\vec\phi \subseteq U$ firing from $C_0$ in phase $\lambda \in \{0, 1\}$
with $\AG(C_0, U, \gamma_0)$, phase $\lambda = 0$ reads only entry ports whose producers lie
outside $\vec\phi$ and already in $\fe(C_0)$, so repeated single-step preservation matches
$\mathsf{phi\_group}_{\mathcal{E}_G}(\vec\phi)$.
In phase $\lambda = 1$, every header in $\vec\phi$ fired once at the start of the current
iteration, so at $C_0$ every peer back edge $(\phi_a, 0) \to (\phi_b, 1)$ holds a singleton $[x]$
with $x = \rval_{C_0}(\phi_a, 0)$, while any body-sourced back edge from
$s \in \vis(B) \setminus \vec\phi$ already lies in $\fe(C_0)$ and stays untouched while
$\vec\phi$ fires.
Across any prefix of $m \le |\vec\phi|$ firings, Lemma~\ref{lem:heads}(1)--(2) keeps the
port-$1$ head of each unfired $\phi_b$ equal to the pre-group value
$\rval_{C_0}(\phi_a, 0) = v_{\gamma_0}(\phi_a, 0)$ (or $\rval_{C_0}(s, j) = v_{\gamma_0}(s, j)$),
keeps condition port~$2$ at $v_{\gamma_0}(c, 0)$, and bounds each outgoing queue of $\phi_b$ to
at most one token, which fits under $\kappa \ge 2$.
Each $\phi_b$ therefore fires in lockstep with
$\mathsf{phi\_group}_{\mathcal{E}_G}(\vec\phi)(\gamma_0, \gamma')$ and preserves
$\AG(C_{|\vec\phi|}, U, \gamma')$.

\emph{Part~(1): Denotation to serial machine.}
We proceed by structural induction on $S'$.
If $S' = \nil$, then $\gamma' = \gamma$ and $F$ is finished at $C$, yielding $\Seg_F(C, C)$.
If $S' = p\,; S''$, single-step preservation fires $p \in U$ to $C_1$ with
$\AG(C_1, U, \gamma_1)$ and advances $F$ to $S''$, so prepending $C \tser C_1$ to the induction
hypothesis on $S''$ gives $\Seg_F(C, C')$.
If $S' = \If(c, \vec{\mathit{st}}, \vec{\mathit{rv}}, S_{\mathsf{t}}, S_{\mathsf{f}}, \vec\psi)\,; S_{\mathsf{r}}$,
firing $c$, $\vec{\mathit{st}}$, and $\vec{\mathit{rv}}$ preserves $\AG$, produces the same
decision $d = v(c, 0) = \rval(c, 0)$, and pushes a child frame $F_c$ for $S^d$ above $F$.
The induction hypothesis on $S^d$ gives $\Seg_{F_c}$ ending in agreement, after which popping
$F_c$, firing $\vec\psi$ step by step, and applying the induction hypothesis to $S_{\mathsf{r}}$
concatenates into $\Seg_F(C, C')$ because $F$ stays below $F_c$ during $\Seg_{F_c}$ and
unfinished until $S_{\mathsf{r}}$ completes.

If $S' = \Loop(\vec\phi, B, c, \vec{\mathit{lo}})\,; S_{\mathsf{r}}$, firing $\vec\phi$ in
phase~$0$ preserves $\AG$ and enters the loop iteration.
Writing $T = \mathcal{M}_{\mathcal{E}_G}\den{B}$ and
$\Phi = \smash[b]{\Phi_{\mathcal{E}_G, T, c, \vec{\mathit{lo}}, \vec\phi}}$, we prove by
induction on $n \in \mathbb{N}$ that whenever $\Phi^n(\emptyset)(\gamma_0, \gamma_1)$ holds from
an active iteration satisfying $\AG(C_0, U, \gamma_0)$, the machine reaches loop exit at some
$C_1$ with $\AG(C_1, U, \gamma_1)$ without finishing $F$.
The case $n = 0$ is vacuous.
For $n + 1$, pushing a body frame $F_B$ for $B$ and applying the structural induction hypothesis
on $B$ gives $\Seg_{F_B}$ ending in agreement.
Popping $F_B$ and firing $c$, $\vec{\mathit{lo}}$, and phase-$1$ $\vec\phi$ preserves $\AG$ and
yields the same decision $d$: if $d = 0$ the loop exits in agreement, and if $d \neq 0$ the
induction hypothesis on $n$ completes the remaining iterations.
Taking the union over $n$ covers $\mathsf{loop\_sem}$, and the structural induction hypothesis on
$S_{\mathsf{r}}$ completes $\Seg_F(C, C')$ with $\AG(C', U, \gamma')$.

\emph{Part~(2): Serial machine to denotation.}
We proceed by strong induction on the length $N$ of $\Seg_F(C, C')$, simultaneously over
schedules and active loop iterations.
If $S' = \nil$, then $F$ is finished at $C$, forcing $N = 0$, $C' = C$, and
$\mathcal{M}_{\mathcal{E}_G}\den{\nil}(\gamma, \gamma)$.
If $S' = p\,; S''$, then $N \ge 1$ and determinism of $\tser$ with single-step preservation fires
$p$ to $C_1$ with $\mathsf{atom}_{\mathcal{E}_G}(p)(\gamma, \gamma_1)$, $\AG(C_1, U, \gamma_1)$,
and remaining segment $\Seg_F(C_1, C')$ of length $N - 1 < N$, so the induction hypothesis on
$S''$ concludes.
In a conditional, firing $c$, $\vec{\mathit{st}}$, and $\vec{\mathit{rv}}$ takes $m \ge 1$
deterministic steps to child entry $C_{\mathsf{e}}$ for $S^d$ with $\AG(C_{\mathsf{e}}, U, \gamma_{\mathsf{r}})$
and remaining length $K = N - m < N$.
Stack-depth splitting yields $\Seg_{F_c}(C_{\mathsf{e}}, C_{\mathsf{r}})$ of length $N_1 < K < N$
and pops $F_c$ to $C_{\mathsf{p}}$ with remaining length $K - N_1 - 1 < N$.
The induction hypothesis on $S^d$ gives
$\mathcal{M}_{\mathcal{E}_G}\den{S^d}(\gamma_{\mathsf{r}}, \gamma_{\mathsf{b}})$ with agreement
at $C_{\mathsf{r}}$ and $C_{\mathsf{p}}$, and firing $\vec\psi$ preserves $\AG$ and leaves fewer
than $N$ steps for $S_{\mathsf{r}}$, where the induction hypothesis completes
$\mathcal{M}_{\mathcal{E}_G}\den{S'}(\gamma, \gamma')$.

In a loop, firing $\vec\phi$ in phase~$0$ takes $|\vec\phi|$ steps without finishing $F$,
matching $\mathsf{phi\_group}_{\mathcal{E}_G}(\vec\phi)(\gamma, \gamma_0)$ with
$\AG(C_0, U, \gamma_0)$ and leaving length $N_{\mathsf{r}} = N - |\vec\phi| \le N$.
In each iteration of remaining length $N_{\mathsf{r}}$, pushing body frame $F_B$ and applying
stack-depth splitting cuts out $\Seg_{F_B}$ of length $N_B < N_{\mathsf{r}} \le N$ and pops $F_B$
to a suffix of length strictly below $N_{\mathsf{r}}$.
The induction hypothesis gives $\mathcal{M}_{\mathcal{E}_G}\den{B}(\gamma_0, \gamma_B)$ with
agreement after the pop, and firing $c$, $\vec{\mathit{lo}}$, and phase-$1$ $\vec\phi$ takes at
least one step (for $c$), preserves $\AG$, and reaches $\gamma_1$ with remaining length strictly
below $N_{\mathsf{r}} - N_B \le N$.
If $d = 0$, the loop exits with $\mathsf{loop\_sem}(\gamma_0, \gamma_1)$ via $\Phi(\emptyset)$,
and the induction hypothesis on $S_{\mathsf{r}}$ gives
$\mathcal{M}_{\mathcal{E}_G}\den{S_{\mathsf{r}}}(\gamma_1, \gamma')$ with $\AG(C', U, \gamma')$.
If $d \neq 0$, the induction hypothesis on the remaining iterations and continuation gives
$\mathsf{loop\_sem}(\gamma_1, \gamma_{\mathsf{exit}})$ and
$\mathcal{M}_{\mathcal{E}_G}\den{S_{\mathsf{r}}}(\gamma_{\mathsf{exit}}, \gamma')$ with
$\AG(C', U, \gamma')$, and $\mathsf{loop\_sem} = \Phi(\mathsf{loop\_sem})$ folds back
$\mathsf{loop\_sem}(\gamma_0, \gamma_{\mathsf{exit}})$.

\emph{Part~(3): Root-frame adequacy.}
Firing the bootstrap \ins{Start} PE $p_0$ deterministically reaches $C_{\mathsf{init}}$, emitting
$\out(p_0)$ with memory $M_0$, $\fe(C_{\mathsf{init}}) = \{p_0\}$, and all PEs in $\own(S)$ at
$\lambda = 0$ by $\InitOk(P, \kappa)$ (matching $\omega_0$), so
$\AG(C_{\mathsf{init}}, \own(S), \gamma_{\mathsf{start}}(P))$ holds at the root frame
$F_{\mathsf{root}}$ running $S$.
When $F_{\mathsf{root}}$ finishes at $C_1$, one deterministic pop step transitions
$C_1 \tser C_{\Done}$ to a terminal configuration $C_{\Done}$ (at stack marker $\Done$)
without altering memory or histories, so reaching $\Done$ from $C_{\mathsf{init}}$ is equivalent
to executing $\Seg_{F_{\mathsf{root}}}(C_{\mathsf{init}}, C_1)$ followed by
$C_1 \tser C_{\Done}$.
Parts~(1) and~(2) with $U = \own(S)$ therefore equate
$\mathcal{M}_{\mathcal{E}_G}\den{S}(\gamma_{\mathsf{start}}(P), \gamma')$ with terminating runs to
$C_{\Done}$ satisfying $\AG(C_1, \own(S), \gamma')$.
Because $\vis(S)$ excludes the interior of untaken branch arms, structural induction along the
execution shows that every PE in $\vis(S)$ fires and emits a non-$\bot$ value before
$F_{\mathsf{root}}$ finishes, giving $\vis(S) \subseteq \fe(C_1)$.
Clauses~(1) and~(4) of Definition~\ref{def:agree} (and Lemma~\ref{lem:frame} on $p_0 \notin \own(S)$, keeping $v_{\gamma'}(p_0, 0) = \out(p_0)(p_0, 0) = \rval_{C_1}(p_0, 0)$) then equate
$M_{\gamma'} = M_{C_1} = M_{C_{\Done}}$ and
$v_{\gamma'}(p, j) = \rval_{C_1}(p, j) = \rval_{C_{\Done}}(p, j)$ for every
$(p, j) \in O \subseteq (\{p_0\} \cup \vis(S)) \times \mathbb{N}$, proving
$(w, M') \in \den{P}_O \iff P \Dser^O (w, M')$.
\end{proof}

\end{document}